\documentclass[11pt,a4paper]{article}
\usepackage{jheppub}
\usepackage[T1]{fontenc}
\usepackage{lmodern,microtype,mathtools,mathrsfs,booktabs,array,graphicx}
\usepackage{amsthm,tikz,needspace}
\usetikzlibrary{arrows.meta}
\definecolor{ink}{HTML}{1B3E56}
\definecolor{mark}{HTML}{BB253A}
\definecolor{symblue}{HTML}{176987}
\definecolor{symteal}{HTML}{137365}
\definecolor{symgold}{HTML}{9B5825}
\definecolor{symviolet}{HTML}{65458E}
\definecolor{symfill}{HTML}{EAF3F6}
\definecolor{citeink}{HTML}{15576C}
\definecolor{tint}{HTML}{EDF3F6}

\newcommand{\transitiondiagram}[7]{%
  \vcenter{\hbox{\begin{tikzpicture}[x=3.0cm,y=1.27cm,
      variety/.style={inner sep=2.8pt,outer sep=1pt},
      arrow/.style={-{Stealth[length=1.95mm,width=1.45mm]},draw=ink,
                    line width=.65pt,shorten >=1pt,shorten <=1pt},
      operation/.style={sloped,above=2.7pt,font=\scriptsize,
                        text=ink,inner sep=.8pt}]
    \node[variety,fill=tint,rounded corners=2pt,inner xsep=7pt] (top) at (0,0) {$#1$};
    \node[variety] (lhs) at (-1,-1) {$#2$};
    \node[variety] (rhs) at ( 1,-1) {$#3$};
    \node[variety] (leftend)  at (-2,-2) {$#4$};
    \node[variety] (rightend) at ( 2,-2) {$#5$};
    \draw[arrow] (top) -- node[operation]{#6} (lhs);
    \draw[arrow] (top) -- node[operation]{#7} (rhs);
    \draw[arrow,dashed] (lhs) -- node[operation]{smoothing} (leftend);
    \draw[arrow,dashed] (rhs) -- node[operation]{smoothing} (rightend);
  \end{tikzpicture}}}}
\allowdisplaybreaks[1]
\usepackage{etoolbox}
\makeatletter
\patchcmd{\l@section}{1.0em \@plus\p@}{.53em \@plus\p@}{}{}
\makeatother
\numberwithin{equation}{section}
\newtheorem{prop}{Proposition}[section]
\newtheorem{lemma}[prop]{Lemma}
\newcommand{\Z}{\mathbb Z}\newcommand{\R}{\mathbb R}
\newcommand{\C}{\mathbb C}\newcommand{\Q}{\mathbb Q}
\newcommand{\PP}{\mathbb P}\newcommand{\cO}{\mathcal O}
\newcommand{\cF}{\mathcal F}\newcommand{\cW}{\mathcal W}
\newcommand{\YS}{\widetilde Y_S}
\newcommand{\bOm}{\overline\Omega}
\newcommand{\ch}{\operatorname{ch}}
\newcommand{\Str}{\operatorname{Str}}
\newcommand{\PT}{\mathrm{PT}}
\newcommand{\GV}{\mathrm{GV}}
\newcommand{\nt}{n_{\mathrm T}}
\newcommand{\og}[3]{\Omega_{#1,#2}[#3]}
\newcommand{\DT}{\mathrm{DT}}\newcommand{\TMF}{\mathrm{TMF}}
\newcommand{\TJF}{\mathrm{TJF}}
\newcommand{\SU}{\mathrm{SU}}
\newcommand{\SO}{\mathrm{SO}}\newcommand{\Spin}{\mathrm{Spin}}

\newcommand{\dd}{\mathrm d}
\newcommand{\one}{\mathbf1}
\newcommand{\arx}[1]{\href{https://arxiv.org/abs/#1}{arXiv:#1}}
\newcommand{\contentsgroup}[1]{\addtocontents{toc}{\protect\tocgroup{#1}}}
\newcommand{\tocgroup}[1]{\par\addvspace{.8em}\noindent{\color{ink}\small\itshape #1}\par\nobreak}
\newcommand{\guideentry}{\par\noindent\hyperref[sec:guide]{\textit{Guide to the results}}\hfill\pageref{sec:guide}\par}

\newcommand{\MSWGuide}{%
\phantomsection\label{sec:guide}
\pdfbookmark[1]{Guide to the results}{resultguide}
\hrule
\section*{Guide to the results}
\medskip
\begin{center}
\begin{tikzpicture}[x=1cm,y=1cm,
  link/.style={-{Stealth[length=1.8mm]},line width=.65pt,ink},
  pair/.style={{Stealth[length=1.6mm]}-{Stealth[length=1.6mm]},line width=.58pt,ink},
  tag/.style={font=\scriptsize,inner sep=1.3pt,align=center,text=ink,fill=white},
  entry/.style={inner sep=2pt,align=center,font=\normalsize},
  low/.style={entry,fill=tint,rounded corners=2pt,inner sep=5pt,font=\small}]
\node[entry] (jp) at (0,0) {$J^+(\tau,\boldsymbol z)$};
\node[entry] (jm) at (3.03,0) {$J_\mu$};
\node[entry] (h) at (5.30,0) {$h_{1,\mu}$};
\node[entry] (pt) at (8.53,0) {$\PT(Q,n)$};
\node[entry] (gv) at (11.47,0) {$\GV_Q^{(g)}$};
\draw[link,dashed,draw=symgold] (h.north) -- (5.30,.90)
 -- node[tag,above,text=symgold]{polar data constrain the model and insertion}
 (0,.90) -- (jp.north);
\draw[link] (jp) --node[tag,above]{branching} (jm);
\draw[link] (jm) --node[tag,above]{$\times\,\eta^{-3}$} (h);
\draw[link] (h) --node[tag,above]{wall-crossing} (pt);
\draw[link] (pt) --node[tag,above]{PT/GV} (gv);
\node[low] (msw) at (2.55,-2.0) {MSW genus\\[-1pt]$Z_{\rm MSW}$};
\node[low] (dt) at (5.3,-2.0) {Rank-zero DT\\[-1pt]$\Omega_{1,\mu}(\widehat q_0)$};
\node[low] (dtone) at (8.53,-2.0) {Rank-one DT\\[-1pt]$\DT(Q,n)$};
\node[low] (gw) at (11.47,-2.0) {Topological\\string};
\draw[link] (h.south west) --node[tag,pos=.54,sloped,above]{theta sum} (msw.north);
\draw[pair] (h) --node[tag,right]{series} (dt);
\draw[pair] (pt) --node[tag,right]{points} (dtone);
\draw[pair] (gv) --node[tag,right]{covers} (gw);
\end{tikzpicture}
\end{center}
\vspace{-.6em}
\refstepcounter{figure}\label{fig:guide}
\noindent{\small\textbf{Figure \thefigure.} The solid arrows take a protected trace to
curve counts. The dashed arrow records how the known polar terms enter the
choice of model. Section~\ref{sec:pt-application} writes the wall-crossing
formula in these variables. The diagram extends figure~1 of \cite{AFKPS}.}\par
\medskip
\begingroup
\small\renewcommand{\arraystretch}{1.16}
\noindent\begin{tabular*}{\linewidth}{@{\extracolsep{\fill}}>{\raggedright\arraybackslash}p{.206\linewidth}>{\raggedright\arraybackslash}p{.548\linewidth}l@{}}
\toprule
Topic & Result & Equations\\
\midrule
Multiplets & Local splitting and integral flux lattice. & \eqref{eq:split}, \eqref{eq:marking}\\
D2 sectors & Reconstruction from a marked trace or the full neutral branch. & \eqref{eq:glue}, \eqref{eq:one-column}\\
Curve counts & One grade for PT, grades $0$ through $j$ for GV. & \eqref{eq:onePT}, \eqref{eq:triangle}\\
$X_{18}$ and $X_{10}$ & The bisection sum at base degree one, with the abelian charge retained. & \eqref{eq:line-halves}, \eqref{eq:charge-transfer}\\
Decantic & The extra state at the base point. & \eqref{eq:basepoint}, \eqref{eq:decantic-exact}\\
Quintic & Distinct Wilson junctions with a common index and charged selection rule. & \eqref{eq:W5}, \eqref{eq:alternative}\\
Sextic & \hyperref[sec:sextic-roots]{296 and 216 untwisted gauge currents for one index.} & \eqref{eq:NIE}, \eqref{eq:D812}\\
Octic & The shifted translation and the states transmitted by the interface. & \eqref{eq:shift8}, \eqref{eq:interface-fusion}\\
Transitions & Two geometric chains and their marked lattices. & \eqref{eq:weighted-steps}, \eqref{eq:dpnarain}\\
Higher charge & Relative flux energy and the central charge of the bound state. & \eqref{eq:relative-cost}, \eqref{eq:cubicgap}\\
Anomalies & Tests of a separate $E_8$ factor and of the full quintic current. & \eqref{eq:factor}, \eqref{eq:qparity}\\
\bottomrule
\end{tabular*}
\par\medskip
\noindent\textbf{Notation}\par\smallskip
\renewcommand{\arraystretch}{1.12}
\noindent\begin{tabular*}{\linewidth}{@{\extracolsep{\fill}}ll@{}}
$H,\ h,\ \kappa$ & Hyperplane class on $X$, its restriction to $P$, and $H^3$.\\
$c,\ s,\ \nt,\ \ell$ & $e(P)$, $\chi(\cO_P)$, $s-1$ and the unpaired chiral boson count.\\
$\Gamma,\ \Gamma^+=\widehat\Gamma$ & Primitive flux lattice with reversed sign and its completion.\\
$J^+,\ J_\mu$ & Compact trace with auxiliary current and its branching functions.\\
$h_{1,\mu},\ H_\mu,\ P_\mu$ & MSW series, $q^{c/24-\delta_\mu}h_{1,\mu}$ and $\eta^c h_{1,\mu}$.\\
$\mathcal J^{(18)},\ \mathcal J^{(10)}$ & Compact indices before and after the bisection gauging.\\
$u,\ \boldsymbol z$ & Physical D2 potential and auxiliary Cartan potential.\\
$H\subset\mathcal G$ & A finite subgroup when discussing Wilson lines.\\
\end{tabular*}
\endgroup
\par\vfill%
}
\renewcommand\afterTocRuleSpace{\clearpage
\MSWGuide
\clearpage}

\title{Worldsheet constructions and multiplet splitting\\[2pt]in MSW theory}
\author[a,b]{Zhi-Zhen Wang}
\affiliation[a]{Beijing Institute of Mathematical Sciences and Applications (BIMSA), Beijing, China}
\affiliation[b]{Trinity College Dublin (TCD), Dublin, Ireland}
\emailAdd{wzzphy4869l@gmail.com}
\hypersetup{bookmarksdepth=3,bookmarksnumbered=true,
 linkcolor=ink,citecolor=citeink,urlcolor=citeink,
 pdftitle={Worldsheet constructions and multiplet splitting in MSW theory},
 pdfauthor={Zhi-Zhen Wang},pdfsubject={Primitive MSW strings on four Calabi-Yau hypersurfaces},
 pdfkeywords={MSW, worldsheet CFT, M5-branes, elliptic genus, geometric transitions, TMF}}
\abstract{An M5-brane wrapped on a four-dimensional hyperplane section of a
Calabi--Yau threefold gives a string whose modified elliptic genus counts
D4--D2--D0 bound states with signs. We construct compact $(0,4)$ worldsheet models
whose protected traces reproduce this genus for one unit of D4 charge on the
quintic, sextic, octic and decantic. Locally the harmonic fields split into a
universal multiplet, one hypermultiplet per complex deformation of the hyperplane,
and left-moving chiral bosons. An auxiliary level-one current algebra keeps track
of the integral fluxes that couple these sectors. By branching this current and
restoring the translational oscillators, we recover the components of the genus in
each D2 charge sector. The compact index of the MSW string on the decantic is
obtained from that of the F-theory string on $X_{18}$ at base degree one by a
$\mathbb{Z}_{2}$ gauging in the compact model. Retaining the abelian charge
before the bisection transition reproduces the full index-four Jacobi
numerator of the split fibration. The sextic and octic indices
arise from different finite quotients of one parent theory, while the quintic
trace contains a junction of Wilson lines. We select the finite actions and
insertions by comparison with the polar terms and then prove the character
identities by modularity. As a check of the conversion to curve counts we use
wall-crossing to recover Gopakumar--Vafa invariants through genus 111.
Geometric transitions relate the field contents of the four strings. We also
discuss the constraints from topological modular forms on a spectator $E_8$
factor.}
\begin{document}
\maketitle
\addtocontents{toc}{\protect\guideentry}
\contentsgroup{From the wrapped brane to the index}
\linespread{1.075}\selectfont

\section{Introduction}
\label{sec:intro}
\begingroup
\linespread{1.025}\selectfont
\setlength{\abovedisplayskip}{6pt plus 2pt minus 2pt}
\setlength{\belowdisplayskip}{6pt plus 2pt minus 2pt}
\setlength{\belowdisplayshortskip}{4pt plus 2pt minus 2pt}
\setlength{\intextsep}{9pt plus 2pt minus 2pt}
\setlength{\textfloatsep}{12pt plus 2pt minus 2pt}
\setlength{\jot}{2pt}

Maldacena, Strominger and Witten (MSW) derived the entropy of four-dimensional black holes with D4--D2--D0 charge by wrapping an M5-brane on a surface (a four-cycle) in a Calabi--Yau threefold and counting the excitations of the resulting string \cite{MSW}.
The massless fields fix the central charges and hence the leading entropy.
Following the surface over its
moduli space gives a local description of the worldsheet fields \cite{MMT},
and the modified elliptic genus counts BPS states with signs \cite{GSY,GY}.
For one unit of D4 charge the indices in the different charge sectors
form a modular vector. Its polar terms, the finitely many coefficients
of negative powers of $q$, determine the entire series
\cite{Farey,Modern,Space}. In four dimensions, many of the most polar states
can be described as bound states of a D6-brane and an anti-D6-brane
carrying fluxes and D2--D0 charges. Up to a sign, their index is the
electromagnetic pairing of the two constituents multiplied by their
Donaldson--Thomas (DT) invariants \cite{DM}. The dependence of multicenter
indices on the moduli has been studied at large volume for two D4
constituents \cite{Stability} and by means of attractor flow trees
\cite{Flows}. Split flows reproduce the polar terms of the quintic
\cite{Split}. On the decantic, accounting for the exceptional position
of a D0-brane changes the second polar coefficient from $-576$ to
$-575$ \cite{VH}. Multicenter configurations have been enumerated for
all four hypersurfaces studied here \cite{Multicenter}. The limitations
of the single D6--anti-D6 pair become apparent in a systematic study
of thirteen one-parameter complete intersections \cite{AGMP}.
The polar terms predicted by this ansatz are incompatible with an integral modular series for
$X_{4,2}$, $X_{3,2,2}$ and $X_{2,2,2,2}$.

Curve counting supplies the correct polar terms.
Mirror symmetry and the holomorphic anomaly equations, with boundary
conditions at the conifold and orbifold points and from Castelnuovo
theory, had made Gopakumar--Vafa (GV) invariants accessible up to
genus 51 on the quintic \cite{Candelas,BCOV,HKQ,GV}. At fixed degree,
the curves of \emph{highest} genus probe the \emph{lowest} excitations
of the string. Alexandrov, Feyzbakhsh, Klemm, Pioline and Schimannek
\cite{AFKPS} made this relation quantitative by following a stable pair
across a wall where it decays into a sheaf on a surface and a framed
remainder. Under the stated stability assumptions, wall-crossing and
modularity together determined the primitive series for eleven of the
thirteen families. The polar terms differed from the D6--anti-D6
ansatz in five cases, $X_{10}$, $X_{4,3}$, $X_{6,2}$, $X_{6,4}$ and
$X_{4,2}$. The argument also works in reverse. The completed MSW series
supply new boundary conditions for the topological string, raising the
genus accessible to direct integration from 53 to 69 on the quintic and
from 60 to 84 on the octic \cite[table~1]{AFKPS}. The method has since
been extended to free quotients such as the $\Z_5$ quotient of the
quintic \cite{McGov}, to a determinantal threefold \cite{MS}, to two
D4-branes on the octic and decantic \cite{AFKP}, and to two D4-branes
on the quintic and three on the decantic \cite{Cyclops}.

These results determine the index without identifying the worldsheet states
that it counts. Consider the 2875 lines on a general quintic \cite{KatzLines}.
The hyperplanes containing a
given line form a projective plane, whose Euler number is three.
The product $3\cdot2875=8625$ is a polar coefficient of the modified
elliptic genus in the D2 sector of a line \cite{GSY,GY}. A worldsheet
derivation must identify the fields that carry the charge of the line
and a trace over their states that gives $8625$. For strings in
six-dimensional theories, $(0,4)$ quiver gauge theories and current
algebras on their interfaces provide both ingredients
\cite{Mstrings,Minimal,CL}. In this paper we construct compact worldsheet
models and specify observables that reproduce the primitive modular
vectors of the four hypersurfaces. We use the polar terms to select
the models and insertions. Once the modular transformation law is
fixed, agreement of the polar terms implies agreement at every
grade. To check the conversion to curve counts we apply wall-crossing in reverse and recover
290 tabulated GV invariants through genus 111. Section~\ref{sec:intro-curves}
specifies the inputs shared by the two calculations.
Our first construction starts from a
string whose elliptic genus is known independently, a D3-brane wrapped
on a line in the base of an elliptic threefold in F-theory \cite{HMVV}.
The refined BPS multiplicities of this threefold, $X_{18}$, can also be
computed from Wilson-loop expectation values in the local $\mathbb P^2$
limit \cite{HKKW}.

\subsection{The MSW string}
\label{sec:intro-msw}

An M5-brane wrapped on a 4D smooth ample divisor $P$ in a Calabi--Yau threefold
$X$ leaves a string in five-dimensional spacetime. The twist on $P$ gives the MSW conformal field theory (CFT)
\cite{MSW,MMT} four right-moving supercharges and hence $(0,4)$ supersymmetry. Left-moving
excitations can carry momentum while preserving these supercharges.

Let $H=[P]$, $\kappa=H^3$ and $c_2=c_2(X)\cdot H$. The central charges are
\begin{equation}
 c_L=\kappa+c_2,\qquad c_R=\kappa+\tfrac12c_2 .
 \label{eq:intro-c}
\end{equation}
Three of the five M5-brane scalars $\varphi$ translate the string.
The other two describe motion normal to $P$. By adjunction
$N_{P/X}=K_P$, so holomorphic two-forms parametrize these deformations.
The scalar zero modes take values in
\begin{equation}
 \R^3_\varphi\times |H|=\R^3_\varphi\times\PP^{\nt}_\varphi,
 \qquad \nt=h^{2,0}(P)=\frac{2\kappa+c_2}{12}-1 .
 \label{eq:positions}
\end{equation}
On the quintic a hyperplane has five coefficients up to scale, so $\nt=4$.
Integrating the two-form over two-cycles gives periodic scalars. Self-duality
fixes their chirality. For $b_1(P)=0$ we obtain
\begin{align}
 \text{Left-moving:}\quad & b_2^-(P)=h^{1,1}(P)-1=\tfrac23\kappa+\tfrac56c_2-1,\label{eq:minus-intro}\\
 \text{Right-moving:}\quad & b_2^+(P)=2\nt+1=\tfrac13\kappa+\tfrac16c_2-1.\label{eq:plus-intro}
\end{align}
We write $d_X=h^{1,1}(X)$. The periods inherited from $X$ give one right-moving
boson along the K\"ahler class and $d_X-1$ left-moving bosons orthogonal
to it. Together with the translations they form the universal sector.

The remaining fields form the internal, or entropic, sector. Locally its
$2\nt$ right-moving tensor modes pair with as many left-moving modes
\cite{MMT}. Together with the deformations they give $\nt$
hypermultiplets. Writing $\widetilde{\mathcal M}$ for their local target, we find
\begin{equation}
 \dim_{\R}\widetilde{\mathcal M}=4\nt,\qquad
 (c_L^{\rm int},c_R^{\rm int})=(4\nt+\ell,6\nt).
 \label{eq:intro-internal}
\end{equation}
The unpaired left-moving bosons form a chiral system $\mathcal V^{(\ell)}$ of central charge
\begin{equation}
 \ell=b_2^-(P)-(d_X-1)-2\nt
      =|\sigma(P)|-d_X+2,\qquad
 |\sigma(P)|=\tfrac13(\kappa+2c_2).
 \label{eq:intro-excess}
\end{equation}

\Needspace{13\baselineskip}
\begin{table}[!htbp]
\centering
\renewcommand{\arraystretch}{1.23}
\begin{tabular*}{\linewidth}{@{\extracolsep{\fill}}lccc@{}}
\toprule
 & Universal & Entropic & Central charge\\
\midrule
Left-moving & $\R_\varphi^3\times T^{d_X-1}$
 & $\mathcal V^{(\ell)}\longrightarrow
    \widetilde{\mathcal M}^{\mathcal V}\longrightarrow\widetilde{\mathcal M}$
 & $d_X+2+4\nt+\ell$\\
Right-moving & $\R_\varphi^3\times S^1$
 & $\widetilde{\mathcal M}$ & $(4+4\nt)\times\tfrac32$\\
\bottomrule
\end{tabular*}
\caption{Local MSW fields for $b_1(P)=0$. The subscript $\varphi$
denotes scalar zero modes. The torus notation describes the periods
in a chosen polarization. Integral fluxes can couple the two sectors.
When $d_X=1$ the universal circle is purely right-moving.}
\label{tab:field-content}
\end{table}

The entropic column of table~\ref{tab:field-content} describes the following $(0,4)$ sigma model,
\begin{equation}
 \vcenter{\hbox{\begin{tikzpicture}[x=1cm,y=.94cm,
   field/.style={inner sep=2.2pt},
   map/.style={-{Stealth[length=1.8mm]},draw=ink,line width=.55pt}]
 \node[field] (V) at (-2.8,0) {$\mathcal V^{(\ell)}$};
 \node[field] (MV) at (0,0) {$\widetilde{\mathcal M}^{\mathcal V}$};
 \node[field] (T) at (-2.8,-1.03) {$\R^{2\nt}$};
 \node[field] (M) at (0,-1.03) {$\widetilde{\mathcal M}$};
 \node[field] (P) at (0,-2.06) {$\PP_\varphi^{\,h^{2,0}(P)}$};
 \draw[map] (V) -- (MV);
 \draw[map] (MV) -- (M);
 \draw[map] (T) -- (M);
 \draw[map] (M) -- (P);
 \node[anchor=west,text=ink,font=\footnotesize] at (.95,0) {left-moving chiral fields};
 \node[anchor=west,text=ink,font=\footnotesize] at (.95,-1.03) {local tensor coordinates};
 \node[anchor=west,text=ink,font=\footnotesize] at (.95,-2.06) {choice of surface};
 \end{tikzpicture}}}
 \label{eq:target-tower}
\end{equation}
The base of \eqref{eq:target-tower} parametrizes surfaces. The fiber
shows the real coordinates paired with the deformations on the smooth
locus. A torus fiber requires a compatible period lattice, as discussed
in section~\ref{sec:integral-mark}. A primitive flux preserves supersymmetry
where it has Hodge type $(1,1)$. For a line on the quintic the hyperplanes containing it form a
$\PP^2$. On the smooth locus the line class, with its component
along $h$ removed, is of this type. A geometric approach
to the index counts such loci, including singular supports
\cite{Cyclops,Shesh,FeyzRankOne}. A related twist of six-dimensional
$(1,0)$ theories yields $(0,2)$ theories on the string \cite{MSWtwist}.
For the $(2,0)$ theory, boundary conditions of a three-dimensional symmetry
theory specify the global form and duality defects \cite{Sym4} and recover
modular transformations on Hirzebruch and del Pezzo surfaces \cite{VWSym}.

From here on $d_X=1$ and the brane wraps the generating class $H$ once, so
that $\ell=c_L-3-4n_{\mathrm T}$.

\subsection{The modified elliptic genus and its charge sectors}
\label{sec:intro-genus}

When the string wraps the M-theory circle it becomes a particle in four dimensions.
In type IIA the divisor carries D4 charge, flux induces D2 charge $q_1$,
and momentum contributes to D0 charge $q_0$.

The modification is necessary because the ordinary elliptic genus vanishes.
Inserting the squared fermion number $F^2$ absorbs the four universal
fermionic zero modes in the Ramond sector \cite{GSY,GY}. With
$q=e^{2\pi i\tau}$, $\bar q=e^{-2\pi i\bar\tau}$ and D2 potential $u$, we use
\begin{equation}
 Z_{\rm MSW}(\tau,\bar\tau,u)=
 \frac12\operatorname{Tr}_{\rm R}
 \left[(-1)^F F^2\,
 q^{L_0-c_L/24}\bar q^{\bar L_0-c_R/24}
 e^{2\pi i u q_1}\right].
 \label{eq:helicity}
\end{equation}
We have removed the integral over noncompact momenta. The factor $1/2$
gives a short quartet unit weight up to sign. The genus has weight
$(-3/2,1/2)$, with $\bar\tau$ dependence from the right-moving charge.

Adding one unit of hyperplane flux, an operation called spectral flow, sends
$(q_1,q_0)$ to $(q_1-\kappa,q_0-q_1+\kappa/2)$. It preserves the labels
\[
 \mu=q_1-\kappa/2\pmod\kappa,\qquad
 \widehat q_0=q_0-\frac{q_1^2}{2\kappa}.
\]
There are thus $\kappa$ charge sectors, and summing over the fluxes in one
of them gives a theta function $\Theta^{\mathrm{amb}}_\mu$. In the conventions
of \cite{AFKPS} the genus decomposes as
\begin{equation}
 Z_{\rm MSW}=\sum_{\mu\bmod\kappa}
       h_{1,\mu}(\tau)\Theta^{\rm amb}_\mu(\tau,\bar\tau,u),
 \qquad
 h_{1,\mu}(\tau)=\sum_{\widehat q_0}
        \Omega_{1,\mu}(\widehat q_0)\,q^{-\widehat q_0}.
 \label{eq:three}
\end{equation}
The first subscript is the D4 charge and the second the D2 residue. Flux
carried by a curve of degree $d$ has $\mu=-d\bmod\kappa$, so the line on
the quintic appears at $\mu=-1$. In the MSW chamber the signed degeneracies
$\Omega_{1,\mu}$ are rank-zero DT invariants, the indices of sheaves supported
on surfaces. The rank is the D6 charge, which vanishes for these states.

\begin{table}[htbp]
\centering\small
\renewcommand{\arraystretch}{1.07}
\begin{tabular*}{\linewidth}{@{\extracolsep{\fill}}lccclc@{}}
\toprule
$X$ & $\kappa$ & $(c_L,c_R)$ & $\mu$ &
$q^{c_L/24}h_{1,\mu}(\tau)$ & Exact form\\
\midrule
$X_5$ &5&$(55,30)$&$0$&$5-800q+58500q^2+\cdots$ & \eqref{eq:five-op}\\
 &&&$\pm1$&$q^{8/5}(8625-1138500q+\cdots)$&\\
 &&&$\pm2$&$q^{12/5}(-1218500+441969250q+\cdots)$&\\
\addlinespace[3pt]
$X_6$ &3&$(45,24)$&$0$&$-4+612q-40392q^2+\cdots$ & \eqref{eq:sextic-op}\\
 &&&$\pm1$&$q^{5/3}(-15768+7621020q+\cdots)$&\\
\addlinespace[3pt]
$X_8$ &2&$(46,24)$&$0$&$-4+888q-86140q^2+\cdots$ & \eqref{eq:octic-op}\\
 &&&$1$&$q^{7/4}(-59008+8615168q+\cdots)$&\\
\addlinespace[3pt]
$X_{10}$ &1&$(35,18)$&$0$&$3-575q+271955q^2+\cdots$ & \eqref{eq:decantic-exact}\\
\bottomrule
\end{tabular*}
\caption{The known weight $-3/2$ modular vectors of the four primitive modified
elliptic genera \cite{AFKPS,GSY,GY,AGMP}. The subscript of $X$ is the degree
of the hypersurface. The common factor $q^{-c_L/24}$ is removed in each row,
and charge conjugation gives $h_{1,\mu}=h_{1,-\mu}$. The last column refers
to the exact form of each vector.}
\label{tab:known-forms}
\end{table}

The modular vectors that we reproduce are listed in table~\ref{tab:known-forms}.
Polar terms have negative powers of $q$ after restoring the vacuum factor.
On the quintic the line term is polar since $8/5<55/24$. The conic at $12/5$
is non-polar and will serve as a check.

\subsection{Worldsheet construction and main results}
\label{sec:intro-results}

In section~\ref{sec:charges} we split the harmonic fields locally into the
universal multiplet, $n_{\mathrm T}$ hypermultiplets and $c_L-3-4n_{\mathrm T}$
left-moving bosons.
To compensate the modular mixing of the D2 sectors we pair them with dual
level-one $A_{\kappa-1}$ characters, trivial for $\kappa=1$.

The current algebra has to be specified because the character alone does
not determine it. At central charge 16, the $E_8^2$ and $D_{16}^+$
lattice theories have the same unrefined character and different
current algebras \cite{DongMason}.

The possible chiral theories are organized by the classification of chiral
spin CFTs through $c=16$ \cite{BLSZ} and by that of self-dual vertex operator
superalgebras through $c=24$, under the hypotheses of \cite{HM24}. On the quintic even the charge-resolved trace can agree for Wilson
junctions whose weights differ on individual flat bundles.

All four constructions start from a free theory that contains one four-torus
per hypermultiplet and $n_{\mathrm T}+1$ copies of the level-one $E_8$ current
algebra.
We gauge a finite symmetry and, for the quintic, insert a Wilson network.
The resulting trace branches as
\begin{equation}
 J^+(\tau,\boldsymbol z)
 =\sum_{\mu\bmod\kappa}J_\mu(\tau)\,
       \chi^{A_{\kappa-1},1}_\mu(\tau,\boldsymbol z),
 \qquad h_{1,\mu}=\eta^{-3}J_\mu .
 \label{eq:intro-branch}
\end{equation}
The factor $\eta^{-3}$ restores the three translational oscillators.
The auxiliary potential $\boldsymbol z$ separates the branches. The
physical potential $u$ enters through \eqref{eq:three}.

\subsection{From string states to curves}
\label{sec:intro-curves}

Section~\ref{sec:PT} shows how a worldsheet trace at genus one determines
curve counts at much higher genus.
A stable pair is a sheaf on a curve with a section generating it away
from finitely many points \cite{PTpairs}. Its index $\PT(Q,n)$ records
degree $Q$ and Euler characteristic $n$.

A stable pair, like an ideal sheaf, carries a D6 framing \cite{Thomas,DTideal,Bridgeland}.
Near the upper genus bound, wall-crossing splits off a D4 constituent
with a degree-zero remainder \cite{KS,JS,BMT,FT,FT1,Feyz}.
Then $\PT(Q,n)$ is proportional to one MSW coefficient \cite{AFKPS}.

The grade of this coefficient follows from
\[
 L=\left\lfloor \frac{Q^2}{2\kappa}+\frac Q2\right\rfloor,
 \qquad \mu=Q\bmod\kappa,\qquad n=-L+j,\qquad g=L+1-j.
\]
Charge conjugation identifies $\mu$ with $-Q\bmod\kappa$ in
section~\ref{sec:intro-genus}. We count $j$ from the first allowed
exponent of $h_{1,\mu}$, even if its coefficient vanishes. In
section~\ref{sec:pt-application}, grade $j$ fixes $\PT(Q,n)$, while
$\GV_Q^{(g)}$ uses grades zero through $j$.

For example, the charged sextic series in table~\ref{tab:known-forms} has
the coefficients $-15768$ and $7621020$ at grades one and two.

At degree eleven, $L=25$ and the grade-zero term vanishes. The next two grades give
\begin{align}
 \GV_{11}^{(25)}&=\PT(11,-24)=17(-15768)=-268056,\nonumber\\
 \GV_{11}^{(24)}&=\PT(11,-23)-48\GV_{11}^{(25)}\nonumber\\
 &=-16(7621020)-48(-268056)=-109069632 .
 \label{eq:intro-gv}
\end{align}
The subtraction has weight $2\cdot25-2=48$. The coefficient $7621020$
lies beyond the polar input.

\begin{table}[!htbp]
\centering\small
\renewcommand{\arraystretch}{1.03}
\begin{tabular*}{\linewidth}{@{\extracolsep{\fill}}lcccrrrrr@{}}
\toprule
 $X$ & $Q$ & $\mu$ & $j$ & $\og{1}{\mu}{j}$ & $n$ & $\PT(Q,n)$ & $g$ & $\GV_Q^{(g)}$\\
\midrule
$X_{5}$ & 15 & 0 & $2$ & $58\,500$ & $-28$ & $-1\,053\,000$ & 29 & $-342\,400$\\
 & 16 & 1 & $1$ & $8\,625$ & $-32$ & $181\,125$ & 33 & $181\,125$\\
 & 17 & 2 & $2^{\dagger}$ & $-1\,218\,500$ & $-35$ & $-28\,025\,500$ & 36 & $-28\,025\,500$\\
 & 29 & 1 & $2^{\dagger}$ & $-1\,138\,500$ & $-96$ & $81\,972\,000$ & 97 & $-40\,175\,250$\\
\addlinespace[4pt]
$X_{6}$ & 10 & 1 & $1$ & $-15\,768$ & $-20$ & $220\,752$ & 21 & $220\,752$\\
 & 11 & 1 & $1$ & $-15\,768$ & $-24$ & $-268\,056$ & 25 & $-268\,056$\\
 & 11 & 1 & $2^{\dagger}$ & $7\,621\,020$ & $-23$ & $-121\,936\,320$ & 24 & $-109\,069\,632$\\
 & 23 & 1 & $2^{\dagger}$ & $7\,621\,020$ & $-97$ & $-594\,439\,560$ & 98 & $-350\,287\,848$\\
\addlinespace[4pt]
$X_{8}$ & 7 & 1 & $1$ & $-59\,008$ & $-14$ & $-649\,088$ & 15 & $-649\,088$\\
 & 9 & 1 & $2^{\dagger}$ & $8\,615\,168$ & $-22$ & $146\,457\,856$ & 23 & $97\,599\,232$\\
 & 20 & 0 & $0$ & $-4$ & $-110$ & $376$ & 111 & $376$\\
 & 20 & 0 & $2^{\dagger}$ & $-86\,140$ & $-108$ & $7\,924\,880$ & 109 & $-1\,103\,312$\\
\addlinespace[4pt]
$X_{10}$ & 5 & 0 & $2^{\dagger}$ & $271\,955$ & $-13$ & $2\,991\,505$ & 14 & $2\,814\,100$\\
 & 6 & 0 & $3^{\dagger}$ & $206\,406\,410$ & $-18$ & $3\,096\,096\,150$ & 19 & $3\,254\,742\,758$\\
 & 14 & 0 & $1$ & $-575$ & $-104$ & $-53\,475$ & 105 & $5\,745$\\
 & 14 & 0 & $2^{\dagger}$ & $271\,955$ & $-103$ & $-25\,019\,860$ & 104 & $-20\,026\,330$\\
\bottomrule
\end{tabular*}
\smallskip\par
\begin{tabular*}{\linewidth}{@{\extracolsep{\fill}}lrrrrr@{}}
\toprule
Comparison with \cite{Cyclops} & $X_5$ & $X_6$ & $X_8$ & $X_{10}$ & Total\\
\midrule
GV values & 57 & 70 & 86 & 77 & 290\\
Distinct final grades $(\{\pm\mu\},j)$ & 15 & 14 & 18 & 12 & 59\\
GV values reaching a non-polar grade & 24 & 40 & 56 & 55 & 175\\
Distinct non-polar final grades & 8 & 10 & 14 & 10 & 42\\
\bottomrule
\end{tabular*}
\caption{From MSW coefficients to stable pairs and GV invariants.
A dagger marks a non-polar final grade. The lower panel counts the full
comparison, identifying conjugate residues within each model. Several
degrees can probe the same coefficient.}
\label{tab:gv-check}
\end{table}

Expanding the four worldsheet traces and applying the two steps above gives
290 GV invariants that we can compare with the tables of \cite{Cyclops}.
All agree (table~\ref{tab:gv-check}). For $X_8$ at $Q=20$, genus 111 uses
only the vacuum, $(-94)(-4)=376$. Genus 109 uses the non-polar coefficient
$-86140$ and gives $-1103312$ after subtracting the two higher genera.
The octic reference values come from direct integration. On the quintic,
some boundary conditions already use MSW modularity and wall-crossing.
The 290 comparisons use 59 distinct MSW coefficients. They check the
expansion, wall-crossing signs and genus subtraction for any realization
of the same vector.

\subsection{A gauging from the geometry}
\label{sec:intro-gauging}

Section~\ref{sec:vertical} obtains the compact index of the decantic by gauging a half-translation.
A D3-brane on a line in the base of $X_{18}$ gives an F-theory string
\cite{HMVV} with the same compact central charges $(32,12)$ as the decantic string.

The two strings share the states that are even under a $\mathbb Z_2$ parity.
In the compact models these are the untwisted even states. The genus-one
fibration connecting the threefolds has a bisection. Where it splits, the
difference of the sections defines the charge measured by $W_*$
(section~\ref{sec:quartic-route}) \cite{SchTors,PSfiber}. Interchanging
the sections preserves its parity.

A state of tensor momentum $p$ therefore carries the sign $(-1)^{(p,W_*)}$.
This is a half-translation, as for $e^{in\phi}$ under $\phi\mapsto\phi+\pi$,
even if the points of the bisection differ by a nontorsion point.

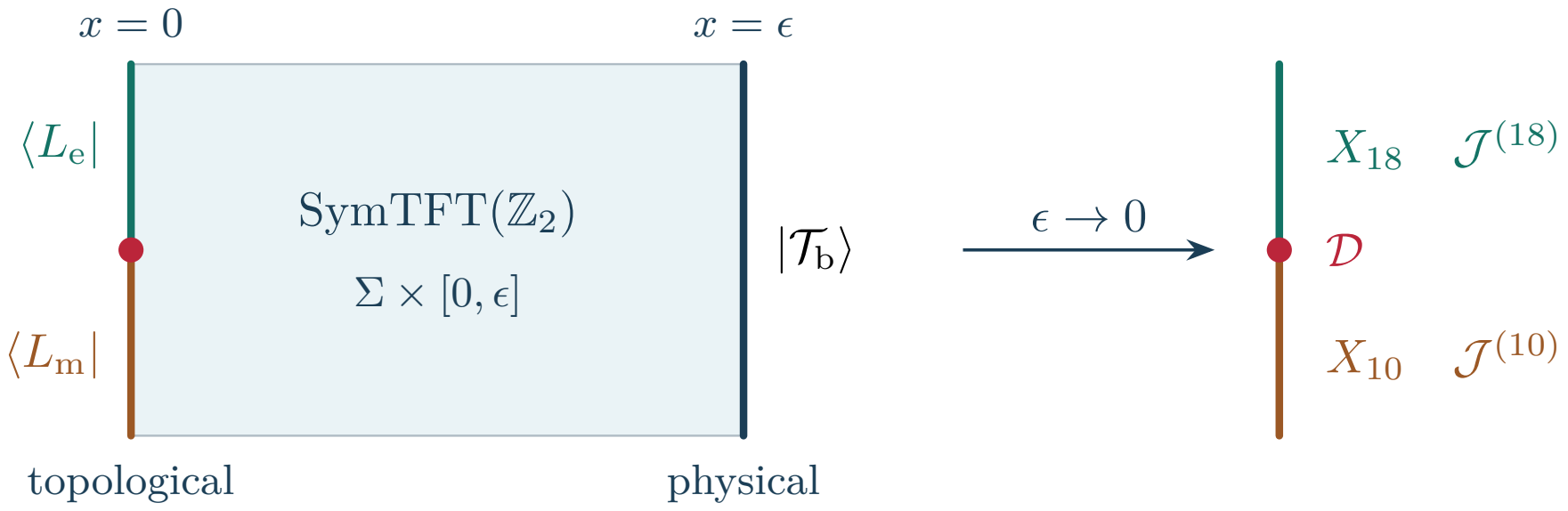
\begin{figure}[!htbp]
\centering
\begin{tikzpicture}[x=1cm,y=1cm,font=\small,
   mswcap/.style={text=ink,font=\footnotesize},
   mswstate/.style={inner sep=2.2pt},
   mswedge/.style={line width=1.6pt,line cap=round}]
\fill[symfill] (0,0) rectangle (4.55,2.76);
\draw[draw=ink!35,line width=.45pt] (0,0)--(4.55,0) (0,2.76)--(4.55,2.76);
\draw[mswedge,symteal] (0,2.76)--(0,1.38);
\draw[mswedge,symgold] (0,1.38)--(0,0);
\draw[mswedge,ink] (4.55,0)--(4.55,2.76);
\fill[fill=mark] (0,1.38) circle (2.65pt);
\node[mswcap,above] at (0,2.83) {$x=0$};
\node[mswcap,above] at (4.55,2.83) {$x=\epsilon$};
\node[mswstate,anchor=east,text=symteal] at (-.14,2.16) {$\langle L_{\rm e}|$};
\node[mswstate,anchor=east,text=symgold] at (-.14,.60) {$\langle L_{\rm m}|$};
\node[mswstate,anchor=west] at (4.70,1.38) {$|\mathcal T_{\rm b}\rangle$};
\node[ink] at (2.28,1.65) {$\mathrm{SymTFT}(\Z_2)$};
\node[mswcap] at (2.28,1.04) {$\Sigma\times[0,\epsilon]$};
\node[mswcap,below] at (0,-.08) {topological};
\node[mswcap,below] at (4.55,-.08) {physical};
\draw[-{Stealth[length=2.1mm]},line width=.68pt,ink] (6.18,1.38)
   -- node[above,font=\small] {$\epsilon\to0$} (8.05,1.38);
\draw[mswedge,symteal] (8.53,1.38)--(8.53,2.76);
\draw[mswedge,symgold] (8.53,0)--(8.53,1.38);
\fill[fill=mark] (8.53,1.38) circle (2.65pt);
\node[anchor=west,text=symteal] at (8.74,2.16) {$X_{18}\quad\mathcal J^{(18)}$};
\node[anchor=west,text=mark] at (8.74,1.38) {$\mathcal D$};
\node[anchor=west,text=symgold] at (8.74,.6) {$X_{10}\quad\mathcal J^{(10)}$};
\end{tikzpicture}
\caption{Bisection gauging in the slab description of \cite[fig.~2]{Sym4}.
Changing the topological boundary at $x=0$ with the physical boundary
fixed produces the interface $\mathcal D$ between the two compact models.}
\label{fig:bis-slab}
\end{figure}

Gauging the translation removes the states of odd momentum and adds a twisted
sector, in which the string closes up to a half-period. In the symmetry topological field theory (SymTFT)
\cite{Sym4,OrbGroup}, the relative partition vector
$|\mathcal T_{\rm b}\rangle$ has components labelled by spatial twist
and electric parity. The boundaries in figure~\ref{fig:bis-slab} select
\begin{equation}
 \begin{aligned}
 \langle L_{\rm e}|&=\langle0,0|+\langle0,1|,&
 \mathcal J^{(18)}&=\langle L_{\rm e}|\mathcal T_{\rm b}\rangle,\\
 \langle L_{\rm m}|&=\langle0,0|+\langle1,0|,&
 \mathcal J^{(10)}&=\langle L_{\rm m}|\mathcal T_{\rm b}\rangle .
 \end{aligned}
 \label{eq:bis-bra}
\end{equation}
The electric line of the bulk theory can end on $L_{\mathrm e}$ and the magnetic
line on $L_{\mathrm m}$. The sums run over parities at zero twist and twists at even parity,
respectively. Fusing the interface with its reverse gives the identity
plus the translation, so it is non-invertible. The Hecke sum \eqref{eq:line-halves} relates the
indices at base degree one. A charge-two count fixes the coefficient of
the split Jacobi form \cite{SchTors} invisible in the four backgrounds.
Section~\ref{sec:dihedral} checks $-575$ by counting hyperplanes through a point.

\subsection{Three charged examples}
\label{sec:intro-charged}

On the other three hypersurfaces the charged sectors give a more sensitive
test. On the quintic, Wilson lines on the two cycles meet at a junction
requiring both holonomies to fix the same coset.

Section~\ref{sec:quintic-worldsheet} specifies the finite group $\mathcal G$,
nine subgroups $H$ and a sign $\epsilon_H$ for each of them.
Four signed differences give the line coefficient $-9250+125-3750+21500=8625$.
Two junctions differ on individual flat bundles yet give identical
charge-resolved indices.

The dashed Wilson loop $\mathsf W_4$ in figure~\ref{fig:quintic-slab} probes
the charged states. It reverses the sign of each charged branch.
Its fusion rule \eqref{eq:five-fusion} follows from the finite group
\cite{BTgauging,KTZ}.

\subsubsection{The sextic and octic}
Both of these threefolds project finitely to $\mathbb P^3$, and a curve of
degree one maps isomorphically to a line. The $\PP^1$ of planes through it gives $-2\cdot7884=-15768$ and
$-2\cdot29504=-59008$. Section~\ref{sec:X6} gives two sextic models with
different untwisted currents. The interface in section~\ref{sec:X8}
transmits states invariant under both gaugings of a common parent.
\Needspace{9\baselineskip}
\subsubsection{Geometric transitions and higher charges}
Section~\ref{sec:family} derives the difference $888-608=280$ from the 48
nodes in the geometric transition between the sextic and the octic.
To compare the indices across the interface, we restrict the sextic trace
from $A_2$ to the $A_1$ current algebra of the octic \eqref{eq:restrict}.
The neutral coefficient at grade one is $608$ in the restricted trace
and $888$ in the octic. On both threefolds the hyperplanes through a
point form a $\PP^2$ of Euler number three. The change in the Euler
number of the threefold thus contributes $3(2\cdot48-4)=276$ to the
difference \eqref{eq:node-test}. The oscillator in \eqref{eq:restrict}
lowers the sextic coefficient from $612$ to $608$, accounting for the
remaining four units. The number of hypermultiplets stays fixed at three.
For the decantic, gauging the half-translation of the $X_{18}$ string
gives the index of $X_{10}$. Along the chain from $X_{10}$ through
$X_6$ to $X_5$ in figure~\ref{fig:chain}, each step adds one hypermultiplet
and eight left-moving chiral bosons to the completed model.

Section~\ref{sec:higher} isolates the relative flux energy used in the companion calculation for several D4-branes \cite{WangD4} and identifies the degrees of freedom that are missing from a product of MSW strings \cite{ABMP,ABmock}.
Their contribution to the central charge is $\kappa(r^3-r)$ at D4 charge $r$.

Section~\ref{sec:tmf} uses anomaly inflow and topological modular forms (TMF)
to test when a current can be separated. On the quintic the neutral coefficients at grades one and two above
$q^{-55/24}$ have equal parity. Together with a fivefold symmetry this
gives \eqref{eq:900}. The polar data guide our choice of finite actions
and quintic insertion.

A dynamical derivation would explain how the interacting M5-brane theory
selects these actions and the Wilson junction.
\subsection*{Outline}
Section~\ref{sec:charges} derives the local multiplets and shows how the flux
lattice organizes the protected trace by D2 charge. Section~\ref{sec:PT} gives the curve-counting formulas.
Sections~\ref{sec:vertical} and~\ref{sec:dihedral} treat the bisection
and the decantic base point. Section~\ref{sec:quintic-worldsheet} constructs
the quintic junctions. Sections~\ref{sec:X6} and~\ref{sec:X8} describe the
sextic, octic and their interface. Section~\ref{sec:family} relates the
geometries. Sections~\ref{sec:higher} and~\ref{sec:tmf} address higher
D4 charge and anomaly constraints, including topological modular forms
(TMF). Section~\ref{sec:outlook} concludes. Appendices~\ref{app:unary}--\ref{app:transition-checks}
give the period, fibration, orbifold and transition calculations.
Appendix~\ref{app:refinement} treats equivariant TMF.\par
\endgroup

\section{From the M5 multiplet to a charge-resolved trace}
\label{sec:charges}

\subsection{Harmonic fields on the surface}
We consider one M5-brane wrapped on a smooth hyperplane section $P$ of a
Calabi--Yau threefold $X$. For the four hypersurfaces in table~\ref{tab:models},
the polarization $H$ generates the Picard group. We write $h=H|_P$ and
\begin{equation}
 \kappa=H^3,\quad c_2=c_2(X)\cdot H,\quad
 c=e(P)=\kappa+c_2,\quad s=\chi(\cO_P)=\frac{2\kappa+c_2}{12},
 \quad \nt=s-1 .
 \label{eq:budget}
\end{equation}
Here $e$ denotes the topological Euler number. Adjunction gives $N_{P/X}=K_P$.
Since $h^{0,1}(P)=0$, the brane moves in $|H|=\mathbb P^{n_{\mathrm T}}$
and has $p_g(P)=n_{\mathrm T}$ complex normal zero modes. For a hypersurface
of degree $d$ in weights $w_i$ the intersection number is $\kappa=d/\prod_iw_i$,
and expanding $\prod_i(1+w_iH)/(1+dH)$ gives the Chern numbers used below.

\begin{table}[htbp]
\centering\small
\begin{tabular*}{\linewidth}{@{\extracolsep{\fill}}lcrrrrrccl@{}}
\toprule
$X$ & Weights & $\kappa$ & $c_2$ & $\nt$ & $b_2^-$ & $\ell$ & Full & Internal & $L_\kappa$\\
\midrule
$X_{10}$ & $1^3,2,5$ &1&34&2&28&24& $(35,18)$ & $(32,12)$ & $E_8^3$\\
$X_5$    & $1^5$ &5&50&4&44&36& $(55,30)$ & $(52,24)$ & $E_8^4\oplus A_4$\\
$X_6$    & $1^4,2$ &3&42&3&36&30& $(45,24)$ & $(42,18)$ & $E_8^3\oplus E_6$\\
$X_8$    & $1^4,4$ &2&44&3&37&31& $(46,24)$ & $(43,18)$ & $E_8^3\oplus E_7$\\
\bottomrule
\end{tabular*}
\caption{The four MSW strings. The subscript is the hypersurface degree.
The two pairs are $(c_L,c_R)$ before and after removing the universal multiplet.
The last column gives a possible lattice of $\ell$ chiral bosons at enhanced symmetry.}
\label{tab:models}
\end{table}

At a smooth point of the family the worldsheet fields can be read off from
the harmonic forms on $P$ \cite{MSW,MMT}. Three scalars translate
the string in five dimensions, and the complex normal modes supply $2n_{\mathrm T}$
more real scalars. Expanding the chiral two-form in harmonic two-forms of
$P$ gives one boson of definite chirality for each of them. With the K\"ahler class on $P$ proportional to the restriction of the hyperplane class of $X$, self-duality assigns the following spaces to the right-moving and left-moving bosons,
\begin{equation}
 H^2_+=\R h\oplus(H^{2,0}\oplus H^{0,2})_{\R}
   \quad\text{(right-moving)},\quad
 H^2_-=(H^{1,1}_{\rm prim})_{\R}\quad\text{(left-moving)}.
 \label{eq:dual}
\end{equation}
These spaces have dimensions $1+2n_{\mathrm T}$ and $c-3-2n_{\mathrm T}$.
After the twist, each complex even mode in $H^{0,0}\oplus H^{0,2}$ gives
four real right-moving fermions. The odd group $H^{0,1}$ vanishes.

To form hypermultiplets we choose a real $2n_{\mathrm T}$-plane among the
left-moving tensor modes and pair it isometrically, with the sign reversed,
with the right-moving tensor modes orthogonal to $h$. Each complex deformation
then comes with two real position fields, two real tensor fields and their
four right-moving superpartners. Counting left-moving bosons, right-moving
bosons and right-moving fermions in that order, the local on-shell splitting
is
\begin{equation}
 \boxed{\ (3,4,4)_{\rm cm}+\nt(4,4,4)_{\rm hyp}
  +\ell(1,0,0)_{\rm ch}\ },\qquad
 \ell=c-3-4\nt=8\nt+9-\kappa .
 \label{eq:split}
\end{equation}
The fourth right-moving boson of the universal multiplet comes from the tensor
along $h$. Each real fermion contributes $1/2$ to $c_R$, giving $(c_L,c_R)=(c,6s)$.
The remaining $\ell$ left-moving bosons are supersymmetry singlets on shell.
The splitting in \eqref{eq:split} is local. Compactification also
uses the integral structure of the tensor periods. In $V/\Lambda$,
a plane $W\subset V$ gives a closed subtorus precisely when
$W\cap\Lambda$ has rank $\dim W$. Monodromy around singular
members of $|H|$ can carry such a plane to another one.

\subsection{Flux, spectral flow and the modified genus}
We use the charge conventions of \cite[sections~2 and~5]{AFKPS}. A state
with D4 multiplicity $r$, D6 charge zero and large-volume representative
$E$ has the curvature-corrected charge
\begin{equation}
 \ch(E)\sqrt{\mathrm{Td}(X)}
 = rH-\frac{q_1}{\kappa}H^2+\frac{q_0}{\kappa}H^3.
 \label{eq:charge}
\end{equation}
The combinations invariant under spectral flow are
\begin{equation}
 \mu=q_1-\frac{\kappa r^2}{2}\pmod{\kappa r},\qquad
 \widehat q_0=q_0-\frac{q_1^2}{2\kappa r}.
 \label{eq:mu}
\end{equation}
Shifting the flux by $kH$ changes $q_1$ by $-k\kappa r$ and leaves $\mu,\widehat q_0$
invariant. In particular, a line bundle of degree $d=\int_Ph\,c_1$ on a primitive
surface has $q_1=\kappa/2-d$ and $\mu=-d\bmod\kappa$. Charge conjugation
identifies the indices at $\mu$ and $-\mu$.

For the MSW string we set $r=1$, $q=e^{2\pi i\tau}$
and $\delta_\mu=\{\mu^2/(2\kappa)+\mu/2\}$, where braces denote the fractional
part. The integer grade $j$ measures the distance from the first allowed
exponent in each sector. We write
\begin{align}
 \og{1}{\mu}{j}&=\Omega_{1,\mu}(c/24-\delta_\mu-j),&
 H_\mu(q)&=\sum_{j\ge0}\og{1}{\mu}{j}q^j,\nonumber\\
 h_{1,\mu}&=q^{-c/24+\delta_\mu}H_\mu(q),&
 J_\mu&=\eta^3 h_{1,\mu},\qquad P_\mu=\eta^c h_{1,\mu}.
 \label{eq:h}
\end{align}
The coefficient at grade zero may vanish, and a term is polar if $j+\delta_\mu<c/24$.
The Eisenstein series $E_2,E_4,E_6$ are normalized to constant term one,
and $\Delta=\eta^{24}$. The relation $h_{1,\mu}=\eta^{-3}J_\mu$ accounts
for the three translational oscillators. Up to a common constant phase, the
ambient theta function in \eqref{eq:three} is
\begin{equation}
 \Theta^{\rm amb}_\mu(\tau,\bar\tau,u)=
 \sum_{k\in\Z}(-1)^{\mu+\kappa k}\,
 \bar q^{Q_k^2/(2\kappa)}e^{2\pi i u Q_k},\qquad
 Q_k=\mu+\kappa k+\tfrac{\kappa}{2}.
 \label{eq:physical-theta}
\end{equation}
The sign implements the characteristic of the tensor flux \cite{GSY,GY}.
On the octic, for example, the sums for $\mu=0$ and $\mu=1$ run over odd
and even $Q_k$, respectively, and the second carries a minus sign. The right-moving
energy of the D2 charge is contained in $\Theta^{\mathrm{amb}}_\mu$. Once
these universal modes are separated, the compact trace $J_\mu$ counts right-moving
Ramond ground states.

\subsection{The integral lattice and the marked current}
\label{sec:integral-mark}
The primitive tensor flux takes values in $\Gamma=(h^\perp)(-1)$, the orthogonal
complement of $h$ in the free part of $H^2(P,\mathbb Z)$ with the sign of
the intersection form reversed. The vector $h$ is primitive because its square is square-free, and it is characteristic because
$K_P=h$. Unimodularity gives
\begin{equation}
 \operatorname{sig}\Gamma=(c-3-2\nt,2\nt),\qquad
 \Gamma^\vee/\Gamma\simeq\Z/\kappa,\qquad
 q_\Gamma(\mu)=\delta_\mu\pmod1 .
 \label{eq:gamma}
\end{equation}
Indeed, for $x\cdot h=d$ the reversed half-square of $x-dh/\kappa$ is $d^2/(2\kappa)-x^2/2$,
and $x^2\equiv d\bmod2$ because $h$ is characteristic. This accounts for
the term $\mu/2$ in $\delta_\mu$.

The auxiliary $A_{\kappa-1}$ current algebra cancels this discriminant form. We write $U$ for an integral hyperbolic plane and normalize each root $\alpha$ to have squared length $(\alpha,\alpha)=2$.
The lattice $A_{\kappa-1}$ has cosets $\lambda_\mu$ of half-square $\mu(\kappa-\mu)/(2\kappa)$,
which is opposite to $q_\Gamma(\mu)$ modulo one. Gluing the cosets of the
two lattices therefore gives a unimodular lattice. Explicitly, with $A_0=0$,
\begin{align}
 \Gamma&\simeq U^{2\nt}\oplus L_\kappa,\qquad
 L_\kappa=E_8^{s-1}\oplus (A_{\kappa-1}^{\perp}\subset E_8),
 \label{eq:marking}\\
 \Gamma^+&=\bigcup_{\mu\bmod\kappa}\Gamma_\mu\oplus
 (A_{\kappa-1}+\lambda_\mu)
 \simeq U^{2\nt}\oplus E_8^{s} .\label{eq:plus}
\end{align}
Here $\Gamma_\mu$ is the coset with the indicated charge. We write $\widehat\Gamma$
for the completed lattice $\Gamma^+$ when comparing two models. The first
isomorphism follows from the signature and the discriminant form, which determine
an indefinite lattice of this kind uniquely \cite{Nikulin}. On the quintic
the glue pairs a generator on one side of $A_4\oplus A_4\subset E_8$ with
twice a generator on the other, up to sign.

The isomorphisms \eqref{eq:marking} and \eqref{eq:plus} concern abstract
lattices. Specifying the momentum lattice of a torus model also requires
an integral polarization and a real plane for the right-moving momenta.
In a basis for $U^{2\nt}$ one can take complementary primitive isotropic
sublattices as momentum and winding. The metric and antisymmetric tensor
then determine the real plane. We model the remaining $2\nt$ real
coordinates, which describe deformations of the surface, by compact
bosons with a separate choice of periods. Together these choices
specify a free-field point of the compact theory.

At this point the hypermultiplet coordinates take values in a flat
hyper-K\"ahler torus. The four supercurrents involve right-moving fields
only. Pairing momentum cosets with purely left-moving currents as in
\eqref{eq:plus} preserves their local operator products. Each finite
quotient must also preserve the supercurrents. We call the auxiliary
$A_{\kappa-1}$ current \emph{marked} because we specify its embedding
and retain its charges, measured by $\boldsymbol z$, through the projection.
One presentation of the completed model is
\begin{equation}
 \mathcal P_{\nt}=(T^4)^{\otimes\nt}\otimes V_{E_8}^{\otimes(\nt+1)},
 \qquad (c_L^+,c_R^+)=(12\nt+8,6\nt).
 \label{eq:commonfree}
\end{equation}
Each torus carries four right-moving fermions. In orthonormal frames the
supercurrents are $\bar G^a={:}\psi^i(I^a)_{ij}\bar\partial X^j{:}$, where
$I^0=1$ and $I^{1,2,3}$ act by the three imaginary quaternions. The finite
actions below preserve these currents. On the unprojected tori
fermionic zero modes make the ordinary genus vanish. We therefore
compute the trace separately for each pair of boundary conditions.

For $X_{10},X_6,X_8$, $J^+$ is the ordinary compact orbifold supertrace.
For $X_5$ it denotes the torus correlator $J_{\mathcal C}[\mathcal W_5]$
of \eqref{eq:W5}. Both observables branch into level-one characters,
\begin{align}
 \Theta_\mu(\tau,\boldsymbol z)
 &=\sum_{v\in A_{\kappa-1}+\lambda_\mu}q^{v^2/2}
          e^{2\pi i(v,\boldsymbol z)},\nonumber\\
 J^+(\tau,\boldsymbol z)&=\sum_\mu J_\mu
          \frac{\Theta_\mu}{\eta^{\kappa-1}}
   =\frac{\cF(\tau,\boldsymbol z)}{\eta^{12s-4}},\qquad
 \cF=\sum_\mu P_\mu\Theta_\mu .
 \label{eq:glue}
\end{align}
The auxiliary potential $\boldsymbol z$ distinguishes the charge sectors,
whereas the physical potential $u$ in \eqref{eq:three} is conjugate to the
D2 charge. One weight in each coset suffices to recover the physical coefficient,
\begin{equation}
 P_\mu=q^{-\lambda_\mu^2/2}
 \bigl[e^{2\pi i(\lambda_\mu,\boldsymbol z)}\bigr]\cF(\tau,\boldsymbol z).
 \label{eq:single-weight}
\end{equation}
The coefficient of a single weight already has the normalization of $P_\mu$.
In the $\mathbf 5$ of the quintic, for example, one specified weight returns
one copy of the branching coefficient, whereas summing over the weights at
$\boldsymbol z=0$ would give five copies at the same lowest energy.

\subsection{Recovering the charge sectors}
\label{sec:neutral}
The modular comparison has two inputs. On the worldsheet side the
marked current, the anomaly and the covariance of the sum over flat
bundles determine the multiplier. Branching \eqref{eq:glue} uses the
Fourier representation dual to that of $\Theta_\mu$. On the geometric
side the target is the known vector of weight $-3/2$
\cite{GSY,AFKPS,Cyclops}. In both descriptions the required law for
$P_\mu$ at $w=(c-3)/2$ is
\begin{align}
 P_\mu(\tau+1)&=e^{2\pi i\delta_\mu}P_\mu(\tau),\nonumber\\
 P_\mu(-1/\tau)&=\frac{(-1)^{\nt}(-i\tau)^w}{\sqrt{\kappa}}
 \sum_{\nu\bmod\kappa}e^{-2\pi i\mu\nu/\kappa}P_\nu(\tau).
 \label{eq:P-law}
\end{align}
Multiplication by the dual theta representation gives a holomorphic
lattice Jacobi form $\mathcal F$ of weight $6s-2$ and index one, whose coefficients
$P_\mu$ start at $q^{\delta_\mu}$ or later. Two tests of a compact construction
follow from this.

\subsubsection{A neutral measurement}
For the four hypersurfaces the full function $J_0(\tau)$ determines
all the branches. Here $J_0$ is the coefficient of the vacuum affine
character. The scalar specialization $J^+(\tau,0)$ sums all the branches
with their characters and generally loses charge information.
We define $P^S_0(\tau)=(-i\tau)^{-w}P_0(-1/\tau)$. The zero row
of the finite Fourier matrix has constant entries, so translating the argument
projects onto an eigenvalue of $T$,
\begin{equation}
 \sum_{\nu:\,\delta_\nu=\delta_\mu}P_\nu(\tau)
  =\frac{(-1)^{\nt}\sqrt\kappa}{N}
      \sum_{j=0}^{N-1}e^{-2\pi i j\delta_\mu}P_0^S(\tau+j),
 \qquad
 N=\begin{cases}\kappa&\kappa\ \mathrm{odd},\\
                  2\kappa&\kappa\ \mathrm{even}.
    \end{cases}
 \label{eq:one-column}
\end{equation}
The sign is $i^{6s-2}$. The left side is $P_\mu$ for a self-conjugate label
and $2P_\mu$ otherwise, because on each of the four hypersurfaces the phases
distinguish the residues up to conjugation. Section~\ref{sec:variants}
computes the kernel of this reconstruction for $X_{3,2,2}$.

\subsubsection{A finite polar test}
Two weakly holomorphic vectors of weight $-3/2$ with the same finite
multiplier coincide if their principal parts at infinity agree in
every component, including all prescribed zero coefficients. Indeed,
their difference is regular at every cusp of the finite cover
trivializing the multiplier. Negative weight forces the difference to
vanish. We apply this argument to the constructed traces and the
modular vectors in table~\ref{tab:known-forms}. The comparison with
table~\ref{tab:msw} includes the poles used to choose the finite actions.

Identifying the period series with the sheaf index also requires the
extension and singular-support hypotheses of appendix~\ref{sec:periods}.
A preliminary argument for very general members of ten families, including
these four, appears in \cite{FeyzRankOne}. The polar comparison uses only
the modular vectors.

\subsection{Dependence on the supporting surface}
\label{sec:fluxcomplex}
An integral flux is transported along the smooth family of hyperplanes, and
its projection onto $H^{2,0}\oplus H^{0,2}$ gives right-moving momentum.
A flux $v$ can therefore contribute to a right-moving ground state only where
$v^{2,0}=v^{0,2}=0$. Equivalently, $v$ has Hodge type $(1,1)$ on that surface.
In local complex coordinates its harmonic representative has only mixed components
$v_{i\bar\jmath}\,\dd z^i\wedge\dd\bar z^{\bar\jmath}$. In local coordinates
on $B=|H|$, this condition is the critical-point equation of a superpotential
\cite{MMT,DM},
\begin{equation}
 W_v=\int_{\Xi_v}\Omega_X,\qquad
 \dd W_v(\delta P)=\int_P v\wedge
              (\delta P\mathbin{\lrcorner}\Omega_X).
 \label{eq:fluxW}
\end{equation}
Here $\Omega_X$ is a holomorphic volume form, and $\Xi_v$ is the chain swept
out from a reference surface by the cycle dual to the primitive flux $v$.
The period ambiguity of $W_v$ drops out of the differential. The potential
is proportional to $\|\mathrm dW_v\|^2$, and a nondegenerate normal Hessian
pairs the transverse fluctuations with fermions. If the remaining critical
manifold $Z$ is smooth and compact, and this description extends over it,
the index is $(-1)^{\dim_{\mathbb C}Z}e(Z)$. For zero flux $Z$ is the whole
family, and the index $(-1)^{n_{\mathrm T}}(n_{\mathrm T}+1)$ explains the
signs in table~\ref{tab:msw}. For flux carried by a line, $Z$ consists of
the hyperplanes containing the line. Appendix~\ref{app:unary} gives the zero-mode
calculation and the modular reconstruction used to compare the examples.

\section{From a protected trace to curve counts}
\label{sec:PT}
The stable pairs of section~\ref{sec:intro-curves} carry a D6 framing.
For degree $Q$ and Euler characteristic $n$, their index differs from the
ideal-sheaf index by the degree-zero contribution \cite{PTpairs,DTideal,Bridgeland}.
In the signed variable $x$,
\begin{equation}
 \sum_n\DT(Q,n)(-x)^n=M(x)^{e(X)}
 \sum_n\PT(Q,n)(-x)^n,\qquad
 M(x)=\prod_{m\ge1}(1-x^m)^{-m}.
 \label{eq:dtpt}
\end{equation}
At a stability wall the framed state can emit a D4 constituent. Its
index is a rank-zero DT invariant, and the electromagnetic pairing
fixes the multiplicity.

\subsection{The primitive wall}
For degree $Q=H\cdot\beta>0$ and Euler characteristic $n$ we set
\begin{align}
 b(Q)&=\frac{Q^2}{2\kappa}+\frac Q2,\quad
 L=\lfloor b(Q)\rfloor,\quad A=n+b(Q),\quad K=s+L-Q,\label{eq:b}\\
 C(Q)&=\left\lfloor\min\left\{b(Q),\frac{2Q^2}{3\kappa}+\frac Q3\right\}
 \right\rfloor,\quad x=Q/\kappa,\quad \alpha=-3n/(2Q).
\end{align}
We use $\mathrm{PT}(0,n)=\delta_{n,0}$ and $\mathrm{PT}(Q,n)=0$ for $n<-C(Q)$.
The corresponding upper bound on the genus is $1+C(Q)$. We use three inputs
to relate the worldsheet trace to curve counts. The wall formula
assumes the Picard and torsion hypotheses of \cite[sec.~4]{AFKPS}, the stated
stable-pair bounds, and the tilt-stability inequalities used there. The conversion
to GV invariants uses the weighted PT/GV correspondence in the conventions
of \cite[sec.~3]{AFKPS}. The MSW identification of section~\ref{sec:neutral}
relates the worldsheet coefficients to the D4 indices in the wall formula.

For $\alpha>f(x)$, the wall formula in the rank-minus-one convention of
\cite[sec.~4.2]{AFKPS} reads
\begin{align}
 \PT(Q,n)&=\sum_{e,l}(-1)^\gamma\gamma\,
   \PT(e,l)\,\og{1}{Q-e}{\lfloor A'\rfloor},\label{eq:wall}\\
 A'&=n-l+b(Q-e)+e,\qquad
 \gamma=n-l+Q+e-s,\nonumber\\
 0&\le e\le Q+\kappa(1/2-\alpha),\qquad
 -C(e)\le l\le n+b(Q-e)+e.\nonumber
\end{align}
Residues are reduced modulo $\kappa$ and then by charge conjugation, and
the vanishing of PT invariants has been used to tighten the lower bound on
$l$. The function $f$ is $x/2+1$ for $x\ge3$. For smaller $x$ its successive
pieces, separated at $1,15/8,9/4,3$, are $x+1/2$, $\sqrt{2x+1/4}$, $2x/3+3/4$
and $x/3+3/2$. For $\alpha\le f(x)$ further walls can contribute.

\subsection{The wall formula in worldsheet variables}\label{sec:pt-application}

We rewrite the optimal wall-crossing formula of
\cite[eq.~(4.26) and appendix~A, corollary~1]{AFKPS} in the grading of \eqref{eq:h}.
Set $m=n=-L+j$, $\chi_D=s$ and $\mu=Q\bmod\kappa$.
For table~\ref{tab:gv-check} we use the following sufficient range
for $Q\ge3\kappa$ and integer $j\ge0$,
\begin{equation}
 A=j+\delta_\mu<
 \min\left\{\frac{Q(Q-\kappa)}{6\kappa},B_\kappa(Q)\right\},\qquad
 B_\kappa(Q)=
 \begin{cases}
 Q-2,&\kappa=1,\\
 (2Q-\kappa-1)/(2\kappa),&\kappa>1 .
 \end{cases}
 \label{eq:band}
\end{equation}
By \cite[eqs.~(4.12)--(4.15)]{AFKPS}, the first bound gives $\alpha>x/2+1$ and $e<(Q-\kappa)/2$.
For $e>0$ the interval for $l$ in \eqref{eq:wall} requires
$A\ge e(Q-\kappa-e)/\kappa$. This lower bound increases with $e$.
At $e=1$ the sharper bound $C(1)=0$ for $\kappa>1$
\cite[eq.~(4.20)]{AFKPS} raises the threshold to $B_\kappa(Q)$.
At $e\ge2$ the threshold is at least $2(Q-\kappa-2)/\kappa
\ge B_\kappa(Q)$ whenever $e=2$ is allowed. Only $e=l=0$ remains.
The pairing is $j-K$, so the formula of \cite{AFKPS} reads
\begin{equation}
 \PT(Q,-L+j)=(-1)^{K+1+j}(K-j)\og{1}{\mu}{j}.
 \label{eq:onePT}
\end{equation}
For a proper partition $Q=\sum Q_i$ one has
$\sum_i C(Q_i)\le b(Q)-(Q-1)/\kappa$.
Since $B_\kappa(Q)\le(Q-1)/\kappa$, disconnected contributions and
multiple covers are absent. Setting $g=L+1-a$ in the linear PT/GV
relation of \cite[eq.~(3.10)]{AFKPS} gives
\begin{equation}
 \PT(Q,-L+j)=\sum_{a=0}^j
 \binom{2(L-a)}{j-a}\GV^{(L+1-a)}_Q .
 \label{eq:triangle}
\end{equation}
Successive subtraction of the higher genera yields the entries in
table~\ref{tab:gv-check} directly from the grades $0,\ldots,j$.

On the decantic at $Q=5$, \eqref{eq:band} ends at $j=2$. At $j=3$
the term $(e,l)=(1,-1)$ enters with $\gamma=-8$ and
$\PT(1,-1)=3$ \cite{AFKPS}. With $\og{1}{0}{0}=3$, this adds
$(-8)\cdot3\cdot3=-72$ to the leading wall contribution in \eqref{eq:wall}, so
\begin{equation}
 \PT(5,-12)=-10\,\og{1}{0}{3}-72 .
 \label{eq:firstwall}
\end{equation}
\contentsgroup{The F-theory string and four compact constructions}

\section{The F-theory string of \texorpdfstring{$X_{18}$}{X18} and the decantic}
\label{sec:vertical}

The unrefined genus of the F-theory string on a line in the base of
$X_{18}$ is known \cite{HMVV}. We construct a compact model with this
index. The split fibration supplies extra data, the parity of the
curve charge, which selects the action relevant for the decantic.

\subsection{The two strings and the common trace}
\label{sec:line-normalization}

The string of \cite[section~5.1]{HMVV} is a D3-brane wrapped on a line $\ell$
in the compact $\mathbb P^2$ base of the resolved degree-eighteen hypersurface
$X_{18}\subset\mathbb P(1,1,1,6,9)$. Upon circle reduction it is an M5-brane
on the elliptic surface over $\ell$. On $X_{10}$ the M5-brane wraps a member of $|H|$. In
both cases the divisors vary in a $\mathbb P^2$.

With $v=e^{2\pi i\lambda}$ and $\vartheta_1$ the odd theta function, we use
$\varphi_{-2,1}=-\vartheta_1^2/\eta^6=v+v^{-1}-2+O(q)$.
With the universal fields restored the two genera are
\begin{align}
 Z^{18}_{d_B=1}(\tau,\lambda)
 &= -\frac{\eta^2 \mathcal J^{(18)}}{\vartheta_1(\tau,\lambda)^2}
 =\frac{E_4(31E_4^3+113E_6^2)}
 {48\eta^{36}\varphi_{-2,1}(\tau,\lambda)},\label{eq:hmvv}\\
 h^{X_{10}}_{1,0}(\tau)&=\eta^{-3}\mathcal J^{(10)}(\tau).
 \label{eq:two-completions}
\end{align}
The numerator in \cite[sec.~5.1]{HMVV} has a minus sign and its
denominator form is $+\vartheta_1^2/\eta^6$ by (A.14) there.
Both signs reverse in \eqref{eq:hmvv}, leaving the full genus unchanged.
At fiber degrees one and two, the genus-zero invariants extracted from
\eqref{eq:hmvv} are $-1080$ and $143370$, respectively, in agreement
with the unrefined limit of the Wilson-loop calculation
\cite[tables~1 and~2]{HKKW}.
The first theory has $(c_L,c_R)=(36,18)$
and four translations, with a fugacity $\lambda$ for spacetime rotations.
The second has $(35,18)$ and uses the modified elliptic genus of section~\ref{sec:charges},
with three translations and a separate theta sum. Both compact parts have
$(32,12)$. Superscripts on $\mathcal J^{(18)}$ and
$\mathcal J^{(10)}$ specify the geometry. Subscripts on $J_\mu$
always label D2 residues.

\Needspace{5\baselineskip}
\subsection{The geometric origin of the shift}
\label{sec:quartic-route}
The two threefolds are connected through a genus-one fibration $Y\to\mathbb P^2$
with a bisection $E$ \cite{SchTors,PSfiber,Asp}. On the left of the following
diagram we pass to the Jacobian, which parametrizes degree-zero line bundles
on the fibers and has a section. On the right we contract $E$ to obtain the
singular decantic $X_{10}(0)$. Each branch then admits a smoothing.
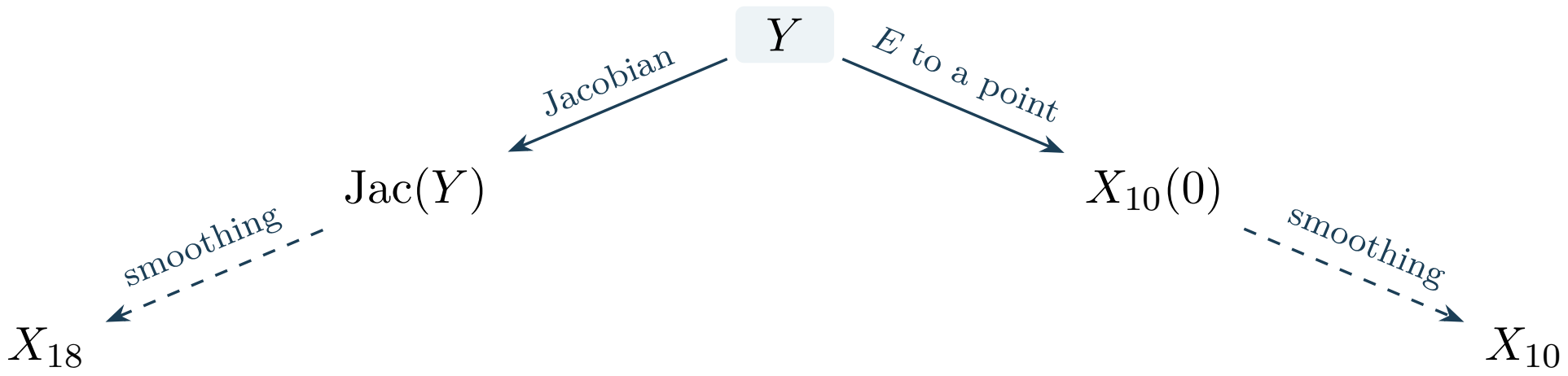
\begin{equation}
 \transitiondiagram{Y}{\operatorname{Jac}(Y)}{X_{10}(0)}
                   {X_{18}}{X_{10}}{Jacobian}{$E$ to a point}
 \label{eq:quartic-route}
\end{equation}

Passing to the Jacobian forgets the torsor and need not be a birational map.
The dashed arrows smooth 128 nodes on the left and one quotient singularity
on the right. Appendix~\ref{sec:line-lattice} gives the quartic model of
$Y$ and the calculation of the integral lattice on the surface over a line.

On the elliptic surface, the classes orthogonal to the section and the fiber
form a lattice $L_*\simeq II_{4,28}$ in surface signature. The bisection
singles out a class $W_*$ in a marking of this lattice. Its self-intersection on the elliptic
surface $S$ is $W_*^2=(W_*,W_*)=\int_S W_*\wedge W_*=-8$, as computed in
\eqref{eq:Wstar}. The minus sign reflects the intersection form on $S$. With
the opposite sign used for left-moving momenta, the half-shift $W_*/2$ has
squared length $2$. After the contraction and smoothing, the primitive lattice
of the decantic surface is
\begin{equation}
 K_P^\perp\simeq
 \{x\in L_*:(x,W_*)\in 2\Z\}+\Z W_*/2 .
 \label{eq:line-neighbour}
\end{equation}
The transition therefore keeps the even charges and adds a shifted sector.
The two unimodular lattices are abstractly isometric. It is their relative
position that specifies the projection to be tested on the string.

\subsection{Gauging the \texorpdfstring{$\Z_2$}{Z2} selected by the bisection}
\label{sec:two-targets}
At base degree one the bisection specifies an order-two action on
tensor fluxes. A momentum $p\in L_*$ acquires the phase
$U_W(p)=(-1)^{(p,W_*)}$. We set $I=\ker U_W$
and $\beta=W_*/2$. Since $W_*$ is non-zero modulo two, invariance removes
half the momenta. The gauged theory also contains strings that close only
up to the shift, and their invariant momenta lie in $I+\beta$. Level matching
is satisfied because $\beta^2/2=-1\in\mathbb Z$. The lattice \eqref{eq:line-neighbour}
therefore realizes the shift orbifold \cite{Shift}.

\subsubsection{The two compact theories}\label{sec:phase-lift}
The following dihedral model realizes the index of \cite{HMVV}.
A microscopic identification with the D3 sigma model remains open.
On a flat hyper-K\"ahler four-torus $T^4$ choose a point $k$ of order two and set
$\mathsf t(x,y)=(x+k,y+k)$. On $Y_0=(T^4)^2$
and $Y_1=(T^4)^2/\langle \mathsf t\rangle$ we take the order-eight group
generated by $a(x,y)=(-x,y)$ and $b(x,y)=(y,x)$, and set $u=ab$, $z=u^2$.
Its action on the right-moving coordinates and fermions preserves the four
supercurrents. On the left-moving lattice theory $V_{E_8}^{\otimes3}$ the
generators act by
\begin{equation}
 a\longmapsto (1,B_0,C),\qquad b\longmapsto P_{12}D,\qquad
 C=e_1e_2e_3e_4,\qquad D=e_1e_5e_6e_7 .
 \label{eq:D8}
\end{equation}
Here $e_i^2=-1$ in the Clifford realization of the third $\mathrm{Spin}(16)/\langle\omega\rangle\subset E_8$,
$P_{12}$ exchanges the first two current factors and $B_0$ is the torus shift
by $(1,1,1,1,0,0,0,0)/2$. The lift acts on the spinor glue, and in particular
$CD=-DC$. The cyclic anomaly residues $(1,1,2)$ agree with those
of the right-moving fermions. Appendix~\ref{app:line} derives the
residues, shows that they detect the full finite anomaly for this lift
and gives a compatible centralizer projection.

The parent coefficient $-1092$ fixes $\epsilon(z,a)=\epsilon(z,b)=-1$.
The half-translation acts trivially on fermions and currents. A lift
through the $D_8$ quotient can still multiply a $g$-twisted sector by
a character $\epsilon(g,\mathsf t)$. Write $\sigma_b=\epsilon(b,\mathsf t)$.
The sign on $a$ drops out at grade one since $\mathsf t$ exchanges the
fixed surfaces. The decantic coefficient is $-571-4\sigma_b$, hence either
$-575$ or $-567$ (appendix~\ref{app:sign-scan}).

The split geometry distinguishes them before the decantic comparison.
With $\mathsf t$ inserted along time, the diagonal $b$ surface contributes
$-4\sigma_b$ in addition to the untwisted $-64$.
The odd-charge coefficient in \eqref{eq:line-GV} is therefore
\[
 [q]G_-=\tfrac12[-1092-(-64-4\sigma_b)]=-514+2\sigma_b .
\]
The oscillator correction cancels because the vacua agree.
At fiber degree one the odd charges $r=\pm1$ give
$n^{(0)}_{2,1,1}=n^{(0)}_{4,3,1}=-256$ each
\cite[tables~3 and~7]{SchTors}, also obtained by the period calculation
in appendix~\ref{app:enhanced}. Here $r$ labels the split charge in
\eqref{eq:charge-transfer}. For $r\le-3$ the second degree $2+r$
is negative, and charge conjugation excludes $r\ge3$. Thus matching
$\mathsf t$ to charge parity fixes $\sigma_b=+1$. We take the trivial
mixed sign on $a$ as well. This last choice is invisible to this test.

With this pullback of discrete torsion, the free quotient by $\mathsf t$
can be taken first. Writing $\mathcal C_i$ for the model on $[Y_i/D_8]$,
we have $\mathcal C_1=\mathcal C_0/\langle\mathsf t\rangle$.
The trace $T_{ij}$ has boundary condition
$\mathsf t^i$ around space and insertion $\mathsf t^j$ around time, after
the $D_8$ sum. The two compact indices are
\begin{equation}
 \mathcal J^{(18)}=T_{00},\qquad
 \mathcal J^{(10)}=\underbrace{\tfrac12(T_{00}+T_{01})}_{\text{untwisted invariants}}
             +\underbrace{\tfrac12(T_{10}+T_{11})}_{\text{twisted invariants}} .
 \label{eq:translation-sum}
\end{equation}
The factor $1/2$ implements the projector $(1+\mathsf t)/2$ in \emph{each}
spatial sector. The twisted sector supplies the coset that arises
from smoothing the contracted bisection.

\subsubsection{The non-invertible interface}
Gauging on one side of a line on the worldsheet gives a topological interface
$\mathcal D:\mathcal C_0\to\mathcal C_1$, which preserves the four right-moving
supercharges. Shrinking a gauged strip leaves the sum over its two possible
holonomies. In the reverse order the two lines are the characters of the
gauge group \cite{BTgauging,DLWW}. Thus
\[
 \mathcal D^\dagger\mathcal D=\one+\mathsf t,\qquad
 \mathcal D\mathcal D^\dagger=\one+\widehat{\mathsf t},\qquad
 \dim\mathcal D=\sqrt2 .
\]
Here $\widehat{\mathsf t}$ is the quantum symmetry, with eigenvalue $(-1)^i$
in sector $i$. On the tensor lattice the same calculation transmits $I$ with
amplitude $\sqrt2$ and annihilates the odd momenta \cite{BBR}. The
shift $\mathsf t$ and the quantum symmetry $\widehat{\mathsf t}$ are both
invertible. The interface $\mathcal D$ is non-invertible because it annihilates
$\mathsf t$-odd states. It connects two distinct CFTs,
$\mathcal C_0$ and $\mathcal C_1$, as their compact indices below show.

Each compact model also has a non-invertible symmetry of its own. A Wilson
line for the two-dimensional irreducible representation $\rho$ of $D_8$ obeys
$\mathsf W_\rho^2=\sum_{\chi:D_8\to U(1)}\mathsf W_\chi$, since $\rho\otimes\rho$
contains each of the four characters once \cite{BTgauging}. This line survives
the translation gauging because $\mathsf t$ commutes with $D_8$.

\subsubsection{The relative partition function}
The four traces form a torus vector for three-dimensional $\Z_2$ gauge
theory \cite{Sym4,OrbGroup,RelativeQFT}. For $\alpha\in L_*\setminus I$
the discriminant group of $I$ is
\[
 I^\vee/I=\{0,\alpha,\beta,\alpha+\beta\},\qquad
 \tfrac12(e\alpha+i\beta)^2=\tfrac{ei}{2}\pmod1 .
\]
Indeed $[L_*:I]=2$, both generators have integral half-square, and $(\alpha,\beta)$
is half-integral. A Fourier transform of the temporal holonomy gives the
components of electric charge $e$ at fixed twist $i$,
\[
 Z_{i,e}=\tfrac12\bigl(T_{i0}+(-1)^e T_{i1}\bigr),\qquad
 \mathcal J^{(18)}=Z_{0,0}+Z_{0,1},\qquad
 \mathcal J^{(10)}=Z_{0,0}+Z_{1,0}.
\]
The two sums are the boundary pairings in \eqref{eq:bis-bra}. The first extends
$I$ by $\alpha$, the second by $\beta$. The individual components mix under
exchange of the cycles. For $\mathcal Z_{i,e}=\eta^{32}Z_{i,e}$ the transformations
are
\[
 \mathcal Z_{i,e}(\tau+1)=(-1)^{ie}\mathcal Z_{i,e}(\tau),\qquad
 \tau^{-16}\mathcal Z_{i,e}(-1/\tau)
 =\tfrac12\sum_{i',e'=0}^1(-1)^{ie'+ei'}\mathcal Z_{i',e'}(\tau).
\]
The two invariant sums specify two topological boundary conditions
for the same bulk. Gauging the quantum symmetry $\widehat{\mathsf t}$
in $\mathcal C_1$ reverses the operation. In background $(a,b)$,
\[
 \widehat T_{ab}=\tfrac12\sum_{i,j=0}^1(-1)^{aj+bi}T_{ij},
 \qquad \widehat T_{00}=\mathcal J^{(10)},\qquad
 \tfrac12\sum_{a,b=0}^1\widehat T_{ab}=\mathcal J^{(18)}.
\]
The sum pairs all finite $\mathbb Z_2$ labels, and $\kappa=1$ makes
the physical D2 discriminant of the decantic trivial. The resulting
compact $(0,4)$ theory has gravitational anomaly $c_L-c_R=20$,
as discussed in section~\ref{sec:tmf}.

\subsubsection{The change in the compact index}
Multiplication by $\eta^{32}$ gives holomorphic forms of weight sixteen,
fixed by two coefficients. The untwisted sector gives $3-64q$ after
removing the vacuum power. At grade one each reflection surface contributes
$-2$ times its current multiplicity. The two normal half-twists shift
fermion number by one, giving a minus sign for both even Dolbeault
degrees. The translation pairs the $a$ surfaces and separates the
$b$ diagonals $y=x,x+k$. Using \eqref{eq:two-reflections} and
$\chi_{E_8}=E_4/\eta^8$, we obtain
\begin{equation}
 \mathcal J^{(10)}=3\chi_{E_8}^4-3560\chi_{E_8},\qquad \mathcal J^{(18)}=3\chi_{E_8}^4-4068\chi_{E_8} .
 \label{eq:two-J}
\end{equation}

Thus the target change contributes $508\chi_{E_8}$, distinct from the
single base-point correction in section~\ref{sec:dihedral}.

For the three non-zero holonomies it suffices to compute one function, since
the modular group permutes the three traces as weight-sixteen forms after
multiplication by $\eta^{32}$. The trace with a temporal insertion is invariant
under $\Gamma_0(2)$ in this weight. With $x=E_4(\tau)$ it is
\begin{equation}
 \begin{aligned}
 \eta^{32}T_{01}(\tau)&=\mathcal B_\tau\bigl(16E_4(2\tau)\bigr),\\
 \mathcal B_\tau(v)&=
 \frac{(v-x)^2(184v^2-233xv-176x^2)}{3\,240\,000}.
 \end{aligned}
 \label{eq:twining}
\end{equation}
The temporal insertion removes the $a$-fixed surfaces. In the spatial twist
only $\mathsf t b$ contributes a reflection surface, up to conjugacy. These
counts fix the first two coefficients at infinity and the first three in
$q^{1/2}$ at the other cusp. Since the valence bound is four, they determine
\eqref{eq:twining}, as detailed in appendix~\ref{app:line}.
Fractional powers of $q$ and modularity under a congruence subgroup also
arise when an outer automorphism of the gauge algebra twists the $(0,4)$
worldsheet theory of a six-dimensional BPS string \cite{LSW}.

With $B_{\mathrm{tw}}=\eta^{32}T_{01}$ the four numerators are listed below.
The two projections in \eqref{eq:translation-sum} combine the first two rows
and the last two rows, respectively.
\begin{center}
\small
\renewcommand{\arraystretch}{1.15}
\begin{tabular*}{.96\linewidth}{@{\extracolsep{\fill}}ccll@{}}
\toprule
$(i,j)$ & Shifted cycle & $\eta^{32}T_{ij}$ & First terms\\
\midrule
$(0,0)$ & neither & $3E_4^4-4068E_4\Delta$ & $3-1188q+O(q^2)$\\
$(0,1)$ & time & $B_{\rm tw}(\tau)$ & $3-164q+O(q^2)$\\
$(1,0)$ & space & $\tau^{-16}B_{\rm tw}(-1/\tau)$ & $-4q+512q^{3/2}+O(q^2)$\\
$(1,1)$ & both & $(\tau+1)^{-16}B_{\rm tw}(-1/(\tau+1))$ & $-4q-512q^{3/2}+O(q^2)$\\
\bottomrule
\end{tabular*}
\end{center}

\Needspace{5\baselineskip}
\subsection{The four holonomies as a Hecke sum}
\label{sec:line-abelian}

The four backgrounds of the $\mathbb Z_2$ gauging reproduce a degree-two
Hecke correspondence. When the bisection splits, the difference of the two
sections defines an abelian charge. Its chemical potential $m$ takes values
on the elliptic curve $\mathbb C/(\mathbb Z+\tau\mathbb Z)$. The three non-zero
points of order two are $1/2,\tau/2,(\tau+1)/2$. Each generates the kernel
of a degree-two isogeny, and the corresponding quotient curves have moduli
$2\tau,\tau/2,(\tau+1)/2$, respectively. For this reason \emph{all three}
terms of the Hecke correspondence enter a single gauging.

\Needspace{4\baselineskip}
Here $F(\tau,m)$ is the weight-sixteen, index-four Jacobi
numerator of \cite[eqs.~(6.17),(6.18)]{SchTors}, with sign
fixed by $F(\tau,0)=3+O(q)$. The polynomial is given in
\eqref{eq:line-poly}. Evaluating the four backgrounds at half-periods and then
in terms of the quotient curves gives
\begin{equation}
 \boxed{\begin{aligned}
 \eta^{35}h^{X_{10}}_{1,0}
 &=\eta^{32}\mathcal J^{(10)}\\
 &=\tfrac12\Bigl[F(\tau,0)+F(\tau,\tfrac12)
       +q F(\tau,\tfrac{\tau}{2})+q F(\tau,\tfrac{\tau+1}{2})\Bigr]\\
 &=\tfrac12\Bigl[F(\tau,0)+\mathcal B_\tau\bigl(16E_4(2\tau)\bigr)\\[-2pt]
 &\hspace{3.7em}+\mathcal B_\tau\bigl(E_4(\tfrac{\tau}{2})\bigr)
       +\mathcal B_\tau\bigl(E_4(\tfrac{\tau+1}{2})\bigr)\Bigr].
 \end{aligned}}
 \label{eq:line-halves}
\end{equation}
The trivial bundle supplies the first term. The other three give
the degree-two isogenies, with $m$ retaining charge parity.

\subsubsection{Equality of the two sums}
The specialization at $m=0$ gives $\eta^{32}\mathcal J^{(18)}$.
There is a relative sign issue in \cite[eq.~(6.19)]{SchTors}.
In the notation of \eqref{eq:line-poly} the numerator in (6.18) there
starts with $-3(A+B)^4/12^4$. At $m=0$ and $1/2$ the constant pairs
$(A,B)$ are $(12,0)$ and $(8,4)$. Both give $-3$, while the last
line of (6.19) gives $+3$. A common change of convention preserves their
ratio. We use direct specialization of (6.18), with the common sign
chosen to give $+3$ in both sectors, as required by the neutral vacuum.

Put $e=2E_2(2\tau)-E_2(\tau)$ and $d'=(4e^2-E_4)/192$. The theta
products at $m=1/2$ give $(A,B)=(e,1/2)/\sqrt{d'}$, hence
\begin{equation}
 F(\tau,\tfrac12)=
 \tfrac{256}9(d')^2(736e^4-341e^2E_4+37E_4^2).
 \label{eq:line-half}
\end{equation}
With $5e^2=E_4+4E_4(2\tau)$ and $E_6=4e^3-3eE_4$ this reproduces \eqref{eq:twining}.
Interchanging the two cycles sends the left side to $\tau^{-16}F(-1/\tau,1/2)=qF(\tau,\tau/2)$.
On the right, $16\tau^{-4}E_4(-2/\tau)=E_4(\tau/2)$, whereas $x$ is unchanged
under the weight-four action. Replacing $\tau$ by $\tau+1$ then gives the
last term. The factor $q$ in each spatial twist is fixed by Jacobi index
four and sets the origin of the fiber degree.

The untwisted projection starts with $3-676q$. The terms $\pm512q^{3/2}$
cancel in the twisted projection, leaving $-4q+O(q^2)$. Together these give
$3-680q+O(q^2)$, hence $q^{-35/24}(3-575q+\cdots)$ after division by $\eta^{35}$.
Appendix~\ref{app:hecke} rewrites the sum in terms of ordinary Hecke operators.

\subsubsection{The information in the four backgrounds}
Equation~\eqref{eq:line-halves} compares the proposed numerator
of \cite{SchTors} with the decantic series of \cite{AFKPS} independently
of the compact model. Since $\dim M_{16}=2$, the sum tests just $-680$
once the vacuum is fixed. The separate backgrounds carry more information.

At the enhanced point of appendix~\ref{app:enhanced} let
$\Phi(\tau,m)=\eta^{32}\mathcal J^{(18)}(\tau,m)$ and $y=e^{2\pi im}$.
The half-turn of the current is $\mathsf t$, so
$q^{i^2}\Phi(\tau,(i\tau+j)/2)=\eta^{32}T_{ij}$ by modular covariance.
The preceding calculation gives the same four values for $F$.
For weak Jacobi forms of weight 16 and index four with the same
charge-independent vacuum $3$, this leaves just one ambiguity,
\begin{equation}
 \Phi(\tau,m)-F(\tau,m)=C\,\Delta E_6\,\varphi_{-2,1}(\tau,2m).
 \label{eq:half-kernel}
\end{equation}
Indeed, evenness and the elliptic law make each zero at a half-period
at least double. Dividing by $\varphi_{-2,1}(\tau,2m)$ removes precisely
this divisor. The quotient is holomorphic and elliptic in $m$, hence
constant in $m$. Its constant term in $q$ vanishes, so it lies in
$S_{18}=\Delta M_6$. The generator on the right has $[qy^2]=1$.
The four charge-two roots are odd under the central inversion $z$ and
each has weight $16/8$ in its trace. Thus $[qy^2]\Phi=-8$, in agreement
with $[qy^2]F$ and the curve count $n^{(0)}_{5,4,1}$ in
\cite[table~3]{SchTors}. Hence $C=0$ at all grades and charges.

\subsubsection{The spacetime interpretation}
The trivial background gives the $X_{18}$ count. The temporal insertion
is a discrete $B$ field on the singular Jacobian. The two spatially
twisted traces count bisection states in half-units of fiber degree,
without and with parity \cite[secs.~6.1--6.3]{SchTors}, \cite[sec.~5.2]{DOS}.

\subsection{Extracting the decantic MSW series}
\label{sec:line-extraction}

The decantic series can be written in terms of genus-zero multiplicities
$\mathrm{GV}^{(0)}$. At primitive base degree one no base multicover contributes.
We write $G_+$ and $G_-$ for the genus-zero series at even and odd discrete charge
on the Jacobian and $b_j$ for the genus-zero multiplicity of degree $(j,1)$
on $Y$. In the fiber coordinate of \cite{SchTors} the center-of-mass pole
gives
\begin{equation}
 G_\pm(q)=\frac{q^{3/2}}{2\eta^4}(T_{00}\pm T_{01}),\qquad
 \frac{T_{10}}{\eta^4}=q^{-1/2}\sum_{j\geq0} b_j q^{j/2}.
 \label{eq:line-GV}
\end{equation}
After removal of the common factor $q^{-1/2}$, the temporal insertion
in $T_{11}$ sends $b_j$ to $(-1)^j b_j$. The twisted projection retains
$b_{2j}$. Applying \eqref{eq:translation-sum} gives
\begin{equation}
 \boxed{\quad q^{35/24}h^{X_{10}}_{1,0}(\tau)=
 \prod_{n\ge1}(1-q^n)
 \left[G_+(q)+q\sum_{j\ge0}b_{2j}q^j\right].\quad}
 \label{eq:line-extract}
\end{equation}
The Euler product removes one translational oscillator, and the shift of
the second series comes from the different fiber origins in \eqref{eq:line-GV}.
At base degree one, the two genus-zero series thus determine the
entire primitive decantic index. This relation between protected
traces connects threefolds with different Hodge numbers.

\subsubsection{Keeping the abelian charge}
At the enhanced point one can retain $m$ through the projection.
Halving the surviving even charges gives the index-one numerator
\begin{equation}
 \begin{aligned}
 F_{\rm g}(\tau,m)&=\tfrac12\sum_{i,j=0}^1
 q^{i^2}y^{2i}F\left(\tau,\frac{m+i\tau+j}{2}\right)\\
 &=(3E_4^3-3560\Delta)E_{4,1}-184\Delta E_6\varphi_{-2,1}.
 \end{aligned}
 \label{eq:line-gauged}
\end{equation}
Let $D(q)=\prod_{k\ge1}(1-q^k)$ and let $N(n,r)$ and $\widehat N(n,r)$
denote $[q^ny^r]$ of $F/D^{36}$ and $F_{\rm g}/D^{36}$, respectively.
In the split geometry of \cite[sec.~6.1]{SchTors},
$N(n,r)=n^{(0)}_{3n+r,\,2n+r,\,1}$, with ineffective degrees set to zero.
The temporal sum projects onto even charges. The two spatial sectors
then take $q^ay^{2k}$ to $q^ay^k+q^{a+k+1}y^{k+2}$. Consequently
\begin{equation}
 \boxed{\begin{aligned}
 \widehat N(n,\ell)&=N(n,2\ell)+N(n-\ell+1,2\ell-4),\\
 q^{35/24}h^{X_{10}}_{1,0}&=D(q)\sum_{n,\ell}\widehat N(n,\ell)q^n .
 \end{aligned}}
 \label{eq:charge-transfer}
\end{equation}
For example, $\widehat N(1,0)=n^{(0)}_{3,2,1}+n^{(0)}_{2,0,1}=-552+6$.
The entries at $\ell=0,1,2$ are $(-546,-16,3)$ at $n=1$ and
$(235614,18432,-546)$ at $n=2$. Including the negative charges
and the Euler factor gives $-575$ and $271955$. The charge $\ell$
labels the enhanced current. Only the sum over $\ell$ is identified
with the generic decantic MSW series.

\section{The decantic and the extra state at the base point}
\label{sec:dihedral}

For the decantic $\kappa=1$, so the marked algebra is trivial.
The compact trace after gauging is its sole branch,
$\mathcal J^{(10)}=J^{X_{10}}_{0}$. We can therefore compare that
trace directly with the count of states on the brane.

\subsection{The hyperplane family over the base point}

A single D0 excitation on a hyperplane corresponds to a point of the threefold
together with a hyperplane containing it. At a general point $p$ the equation
$a_1x_1(p)+a_2x_2(p)+a_3x_3(p)=0$ is one condition on $[a_1:a_2:a_3]$, and
the allowed hyperplanes form a $\mathbb P^1$. At the common base point $p_*$
all three coordinates vanish, and the fiber is the entire $\mathbb P^2$.
In the Fermat presentation this point is unique, because $w^2+z^5=0$ has
just one weighted orbit there, with both $z$ and $w$ non-zero. The incidence
has even complex dimension four, and the signed index is \cite{AFKPS,VH}
\begin{equation}
 \og{1}{0}{1}=2\bigl(e(X_{10})-1\bigr)+3
              =2(-288-1)+3=-575 .
 \label{eq:basepoint}
\end{equation}
A constant fiber $\mathbb P^1$ would instead give $-576$. The discrepancy
of one is the additional cohomology class of the projective plane over $p_*$
compared with a projective line. This discrepancy has been illustrated in
\cite{AFKPS,VH,AGMP}.

\subsection{The corresponding character}

The numerator $\eta^{35}h_{1,0}$ has weight sixteen, with basis $E_4^4,E_4\Delta$,
where $\Delta=\eta^{24}=(E_4^3-E_6^2)/1728$. In terms of $\chi_{E_8}=E_4/\eta^8=q^{-1/3}(1+248q+\cdots)$
we may therefore write
\begin{equation}
 J^{X_{10}}_0=3\chi_{E_8}^4+B\chi_{E_8},\quad
 q^{4/3}J^{X_{10}}_0=3+(2976+B)q+\cdots,\quad
 q^{35/24}h_{1,0}=3+(2985+B)q+\cdots .
 \label{eq:dec-basis}
\end{equation}
The difference of nine between the last two expansions comes from the three
translations acting on three vacua. The incidence calculation \eqref{eq:basepoint}
fixes $B=-3560$, in agreement with the twisted trace \eqref{eq:two-J}. Thus
\begin{align}
 h_{1,0}^{X_{10}}
 &=\frac{3E_4^4-3560E_4\Delta}{\eta^{35}}
   =\frac{203E_4^4+445E_4E_6^2}{216\eta^{35}}\nonumber\\
 &=q^{-35/24}(3-575q+271955q^2+206406410q^3+\cdots).
 \label{eq:decantic-exact}
\end{align}
The base point adds one $\chi_{E_8}$ to the earlier polar prescription
\cite{AFKPS,AGMP}. In the gauging, removing the odd-charge sector adds
$512$ at grade one and the two exceptional rulings give $-4$, accounting
for the shift by 508. Appendix~\ref{app:line} checks the next grades.

\section{The quintic and a Wilson junction}
\label{sec:quintic-worldsheet}

At grade one the primitive vector of the quintic has three independent coefficients.
They are $8625$ in the charged sector of the line discussed in the introduction,
zero in the other charged sector, and $-800$ in the neutral sector. We realize
all three numbers as traces in a single compact model. The relative signs
come from a junction of two Wilson lines.

\subsection{Charged fields on the moving quintic surface}
\label{sec:quintic-fields}
A smooth member $P$ of $B=|H|\simeq\mathbb P^4$ has Euler number
$55$, $b_2=53$ and $p_g=4$. We set $h=H|_P$. With the sign convention of
\eqref{eq:gamma}, a flux $c_1$ of degree $d$ determines
\begin{equation}
 v=c_1-\frac{d}{5}h,\quad
 t=\frac{d^2/5-c_1^2}{2},\quad
 \mu=-d\bmod5,\quad
 L=\bigcup_{\mu\bmod5}(\Gamma_\mu\oplus(A_4+\lambda_\mu)).
 \label{eq:quintic-lev}
\end{equation}
Here $\Gamma_\mu$ is the indicated coset in $\Gamma^\vee$, and the norm of
$v$ in the reversed pairing is $2t$. The graph of the discriminant pairing
makes $L$ even unimodular of signature $(48,8)$. The right-moving eight-plane
is the real part of $H^{2,0}(P)\oplus H^{0,2}(P)$, and the mark $A_4$ is
purely left-moving. For $u=(v,x)\in L$ we write $(p_L,p_R)$ for the two projections,
measuring lengths positively in either summand. In units in which a root
has weight one, the fields include
\begin{align}
 V_u&=\epsilon_u:\!\exp\bigl(i p_L\cdot X_L+i p_R\cdot X_R\bigr)\!:,
 & (h_u,\bar h_u)&=\tfrac12(p_L^2,p_R^2),\nonumber\\
 V_u(z,\bar z)V_w(0)&\sim
 \epsilon(u,w)z^{p_L(u)\cdot p_L(w)}
     \bar z^{p_R(u)\cdot p_R(w)} V_{u+w}(0)+\cdots ,
 &\frac{\epsilon(u,w)}{\epsilon(w,u)}&=(-1)^{(u,w)}.
 \label{eq:field5}
\end{align}
The cocycle and the integer spin $(u,u)/2$ give locality. The right-moving
momentum of the two-form is the self-dual primitive part of the flux, so
a flux vertex becomes holomorphic exactly when the surface supports the corresponding
line bundle. The energy of this vertex is the D0 charge that the flux costs,
after spectral flow and completion by the mark.

For a line $C$ on $P$, adjunction gives $C^2=-3$, hence $t=8/5$ and $\mu=-1$.
Removing the auxiliary current gives $\delta_1=3/5$ and grade one, as required.
For a conic $C^2=-4$, $t=12/5$ and $\delta_2=2/5$, so conics first contribute
at grade two. The hyperplanes supporting a given conic form a $\mathbb P^1$.
Each of the 609250 conics on a general quintic \cite[sec.~3]{KatzLines} therefore
contributes $-2$, which gives the non-polar coefficient $-1218500$ in table~\ref{tab:msw}.

At a generic point of the divisor space the only algebraic class is generated
by $h$. The positive lattice of purely left-moving momenta in the completed
flux sector then consists of the mark alone. On the locus of hyperplanes
that contain a line, there is an additional charged holomorphic field. Equivalently,
the section in \eqref{eq:fluxW} vanishes there. The surfaces thus carry a
family of local operator algebras. To compare this family with a compact
theory, we first identify a symmetry that acts on the family itself.

\subsection{An order-five test from geometry}
\label{sec:free-five}
We specialize to the Fermat threefold $\sum_{i\bmod5}x_i^5=0$. With $\zeta=\exp(2\pi i/5)$,
the two generators act on the coordinates by
\begin{equation}
 \sigma x_i=\zeta^i x_i,\qquad \rho x_i=x_{i+1}.
 \label{eq:heis5}
\end{equation}
Their commutator is scalar, and the projective group $A=\langle\sigma,\rho\rangle\simeq\mathbb F_5^2$
preserves $\Omega_X$. It acts freely on $X$ for the following reason. An
eigenpoint of $\sigma$ is a coordinate point, which does not lie on $X$.
Every monomial matrix $\sigma^a\rho^b$, $b\ne0$, is conjugate by diagonal
fifth roots and a permutation to a cyclic shift, and at its eigenpoints all
five fifth powers are equal and non-zero.

Each $1\ne g\in A$ fixes five members of $B$. For $\sigma$ they are the coordinate
sections. For a shift they are equivalent to $\sum x_i=0$, where a hyperplane containing every tangent vector to the quintic at an intersection point would require five fourth roots of unity to sum to zero. Consequently all these sections
are smooth. The two generators in \eqref{eq:heis5} have no common fixed hyperplane.
On any of the five sections $P$, the quotient $\pi:P\to Q=P/\langle g\rangle$
is an \'etale cover of a numerical Godeaux surface, with
\begin{equation}
 e(Q)=11,\qquad K_Q^2=1,\qquad q(Q)=p_g(Q)=0.
\end{equation}
Here $q(Q)=0$ follows by pullback and $\chi(\cO_Q)=1$ by the
degree of the cover. The Cartan--Leray sequence, using
$H^1(P,\Z)=0$ and $H^3(C_5,\Z)=0$, gives
\begin{equation}
 H^2(P,\Z)^g=\pi^* H^2(Q,\Z)_{\rm free},\qquad
 \Gamma^g=E_8(5).
 \label{eq:godeaux}
\end{equation}
In fact $K_Q$ is characteristic in the unimodular free intersection form
of signature $(1,8)$. Its orthogonal complement is even negative unimodular,
and the covering multiplies intersections by five. If a projected class is
fixed, then so is its integral representative at fixed degree. That degree
is divisible by five since $\pi^*K_Q=h$. The fixed trace therefore receives
no contribution from the other four residues.

\subsubsection{Insertion in the family index}
We first compute an equivariant period index on the family, denoted
$h_{1,\mu;g}$ with the translations restored. We use the natural
pullbacks on tangent and flux data and the lift trivial on fixed
momenta. The fixed supports of each nonidentity element are smooth,
so we can evaluate the local terms on the smooth family. Under the
equivariant geometric identification in appendix~\ref{sec:periods},
the resulting index gives the twined MSW trace. We define
\begin{equation}
 f(\tau)=\frac{E_4(\tau)}{\eta(\tau)^{11}}
       =q^{-11/24}\sum_{n\ge0}a_nq^n .
 \label{eq:godeauxf}
\end{equation}
On the smooth fixed neighborhoods the alternating exterior character of $T_B$
cancels the cotangent denominator in the holomorphic Lefschetz formula. All
the classes in \eqref{eq:godeaux} are Hodge. The rational representation
of $C_5$ on $\Gamma$ has eight trivial directions and eleven copies of each
nontrivial complex eigencharacter. For an oscillator of frequency $n$ this
gives
\begin{equation}
 \det(1-q^ng\mid\Gamma_\C)=(1-q^n)^{-3}(1-q^{5n})^{11}.
\end{equation}
The five fixed hyperplanes therefore give
\begin{equation}
 \boxed{\quad h_{1,\mu;g}=\one_{\mu=0}\,5 f(5\tau),\qquad
 J_{\mu;g}=\eta^3 h_{1,\mu;g}.\quad}
 \label{eq:twined5}
\end{equation}

The factor of five in this trace counts the fixed supports. It should be
distinguished from the five choices of a lift of the symmetry to a line bundle
on each support. Counting all descents would give a factor of 25 at the vacuum
\cite{GSY,McGov}.

\subsection{A compact parent with a marked \texorpdfstring{$A_4$}{A4}}
\label{sec:quintic-compact}
We now construct a compact theory with this symmetry. We set $V=\{(x_i)\in\mathbb R^5:\sum_ix_i=0\}$.
Three tori $V/A_4$ give twelve nonchiral bosons. On a fourth torus we take
the lattice
\begin{equation}
 C_{4,4}=\{(x,y)\in(A_4^\vee)^2:x-y\in A_4\},\qquad
 (x,y)^2=x^2-y^2 .
 \label{eq:torusC}
\end{equation}
At the enhanced point $x$ is purely left-moving and $y$ purely right-moving.
The left-moving $\mathrm{SU}(5)_1$ current is the mark, and the right-moving
Cartan completes the four copies of $V$ to $V\otimes\mathbb H$. With sixteen
right-moving fermions and five left-moving $E_8$ factors, the central charges
are
\begin{equation}
 (56,24)\xrightarrow{\ A_{4,1}\text{ branching}\ }(52,24)
       \xrightarrow{\ \text{universal fields}\ }(55,30).
 \label{eq:central5}
\end{equation}
The periods of the four tori specify our compact free-field point.

The affine group
\begin{equation}
 F=\mathbb F_5\rtimes\mathbb F_5^\times,\qquad
 (a,b):i\mapsto ai+b
 \label{eq:f20}
\end{equation}
acts on the three geometric tori and on the four right-moving copies of $V$.
On the right-moving $\mathrm{SU}(5)$ currents we use the determinant-one
matrix $\mathrm{sgn}(g)P_g$ for the permutation $P_g$. The action commutes
with the three quaternionic structures. A commuting pair can have a non-zero
index only if it is transitive on the five letters, since otherwise it fixes
a vector of $V$ and leaves a fermionic zero mode unsaturated. A transitive
abelian subgroup is the group of translations $C_5$. Thus only 24 pairs in
$C_5^2$ contribute to the sum over $F$.

The factor $f(5\tau)$ suggests that $g$ permutes the five $E_8$'s. The integral
lattice tests this suggestion. We equip $U_V=A_4\oplus A_4^\vee$ with the hyperbolic
pairing. A five-cycle acts on both summands of $U_V$ and on $y$ alone in
$C_{4,4}$. The latter action preserves the glue since the Weyl group acts
trivially on the discriminant.

\begin{prop}\label{prop:cyclicpath}
On a smooth fixed hyperplane the geometric order-five action
on $L$ is integrally conjugate, up to labeling the mark, to
the action on
\begin{equation}
 E_8^{\oplus5}\oplus U_V\oplus C_{4,4}
 \label{eq:perm5}
\end{equation}
that cycles the five $E_8$ factors and acts as above. A
continuous deformation of the negative plane preserves both
the symmetry and the mark.
\end{prop}
\begin{proof}
Both fixed lattices are $E_8(5)\oplus A_4$, by \eqref{eq:godeaux}
and by the diagonal embedding. The roots span exactly the mark.
The four nontrivial characters occur once each on
$H^{2,0}(P)\simeq T_P B$. The real negative plane is therefore
$2V$ on both sides. The orthogonal complement of the fixed
lattice has signature $(36,8)$ with Hermitian signature $(9,2)$
at each real place of $\Q(\sqrt5)$. The prime-order conjugacy
criterion \cite[thm.~1.2]{BC} applies. Its relative class number
is one, since the ideal class bound for $\Q(\zeta)$ is
$(4!/4^4)(4/\pi)^2 5^{3/2}<2$ and every totally positive
unit of the real subfield is a square. The two negative complex
planes vary in a product of connected spaces
$U(9,2)/(U(9)\times U(2))$. This gives the deformation.
\end{proof}

We use the order-five lift that is trivial on fixed momenta \cite{HMlift}.
The two remaining copies of $U_V$ compactify the eight real deformation coordinates.
The path in proposition~\ref{prop:cyclicpath} compares the flux
theories at a fixed surface.

\subsubsection{The reference trace}
The four nontrivial temporal insertions each have fermion factor $\det(1-g|_V)^2=25$.
The current trace is $E_4(5\tau)/\eta(5\tau)^8$, and the three geometric
left-moving copies give $\eta^3/\eta(5\tau)^3$. After the factor $4/20$ and
the restoration of translations, this is exactly \eqref{eq:twined5}. The
spatial twists follow by modular transformations. Together they give
\begin{equation}
 R_\mu=\one_{\mu=0}\,5f(5\tau)
   +125\!\!\sum_{\substack{n\ge0\\n+11\equiv5\delta_\mu\ (5)}}
                a_n q^{(n-11/24)/5}.
 \label{eq:vac5}
\end{equation}
Indeed $S$ gives $25f(\tau/5)$ in each branch, and the five $T$ images select
the indicated powers. Their first grades are $3,2,2$ for $\mu=0,1,2$, so
only the neutral vacuum is polar. The action and its order-four lift are
detailed in appendix~\ref{app:quintic-index}.

\subsection{Changing the current action with a Wilson network}
\label{sec:quintic-network}
We now keep the geometric action and change the action on the
left-moving currents. The reference five-cycle permutes five $E_8$
factors. It fixes eight of their forty Cartan directions. In
\eqref{eq:common-group} the generator $\gamma$ acts trivially on those
currents, and the fivefold action on them is a Cartan shift. Such a
shift fixes all forty Cartan oscillators before the other projections.

The difference persists on the entire weight-one current space.
A five-cycle has trace zero on $\mathfrak e_8^{\oplus5}$. For a
shift with one or two active quartets in one factor, the root
multiplicities at phases $\zeta^r$, $r=0,\ldots,4$, are
$(60,45,45,45,45)$ and $(40,50,50,50,50)$, respectively.
Adding the eight Cartan currents gives traces $23$ and $-2$ by
\eqref{eq:quartettest}. The eight shifts used below act on successive
factors with multiplicities $(1,2,2,2,1)$, giving trace
$2\cdot23-3\cdot2=40$ before the spinor-sign projection.
Thus proposition~\ref{prop:cyclicpath} supplies a reference calculation.
The two actions on the parent currents are inequivalent.

We write $E_8=D_8^+$ for the spinor extension of $D_8$. We partition the
five factors into consecutive blocks of sizes $\mathbf m=(m_i)$.
Gauging even products of spinor signs within block $i$ gives
$D_{8m_i}^+$. We activate the first $b_i$ available sets of four Cartan
coordinates in that block, using the shifts in \eqref{eq:quartet5}.
For the resulting subgroup $H=H_{\mathcal P,I}$ of \eqref{eq:HPI},
we define $h[\mathbf m,\mathbf b]_\mu=h^H_{1,\mu}=\eta^{-3}J_\mu^H$.
Here $J_\mu^H$ is the coefficient of the $\mu$-th $A_{4,1}$ character
of the compact trace on $\mathcal T/H$. We concatenate the entries
of each list. For example $h[122,013]$ uses blocks of sizes $1,2,2$
with $0,1,3$ active shifts.

Geometry supplies the target for the comparison. The point incidence,
length-two subschemes and lines of appendix~\ref{sec:bridge} give
$4e(X_5)=-800$, $3[\binom{e(X_5)}2+3e(X_5)]=58500$ and
$3L_{X_5}=8625$. The conic first contributes one grade later.
With the lift specified above, the permutation in
proposition~\ref{prop:cyclicpath} gives the reference trace
\eqref{eq:vac5}, whose only pole is the vacuum. We use the
remaining polar data to choose the four differences in
table~\ref{tab:fourpairs}, giving
\begin{align}
 h^{X_5}_{1,\mu}={}&h[5,8]_\mu+
       \big(h[5,4]-h[5,3]\big)_\mu\nonumber\\
 &+\big(h[11111,11111]-h[11111,12222]\big)_\mu\nonumber\\
 &+\big(h[122,013]-h[122,012]\big)_\mu
   +\big(h[113,011]-h[113,111]\big)_\mu .
 \label{eq:fourpairs}
\end{align}
The polar test gives $h[5,8]=R$ as an identity of branched indices.
The line terms $-9250,125,-3750,21500$ sum to
$8625$, and the next residue gives $-2125+0-1125+3250=0$.
With the common multiplier, the full polar part determines the equality
at every grade. The conic coefficient $-1218500$ checks the expansion.
A further consequence is divisibility by $125$ in every non-zero residue.
On the worldsheet this is the multiplicity of the spatial sum in \eqref{eq:projrule5}.
Appendix~\ref{sec:five-orbits} derives the same divisibility for primitive
sheaves and for stable pairs from the geometry of the quintic.

The signed insertion also enters the comparison of primitive strings
in \cite[sec.~9.1]{WangD4}. We give its construction here. All
nine subgroups $H$ embed into one finite group $\mathcal G$ acting on the
parent $\mathcal T$, as specified in \eqref{eq:common-group} and \eqref{eq:HPI},
and each $H$ has a sign $\epsilon_H$ in \eqref{eq:fourpairs}. In $\mathcal C=\mathcal T/\mathcal G$
we put the permutation representation $\bigoplus_H\mathbb C[\mathcal G/H]$
on each of two Wilson lines, one on each cycle. At their crossing we require
the same coset on both lines and multiply by its sign. For commuting holonomies
$x,y$ the junction inserts
\begin{equation}
 w(x,y)=\sum_H\epsilon_H|(\mathcal G/H)^{\langle x,y\rangle}|.
 \label{eq:cosetw}
\end{equation}

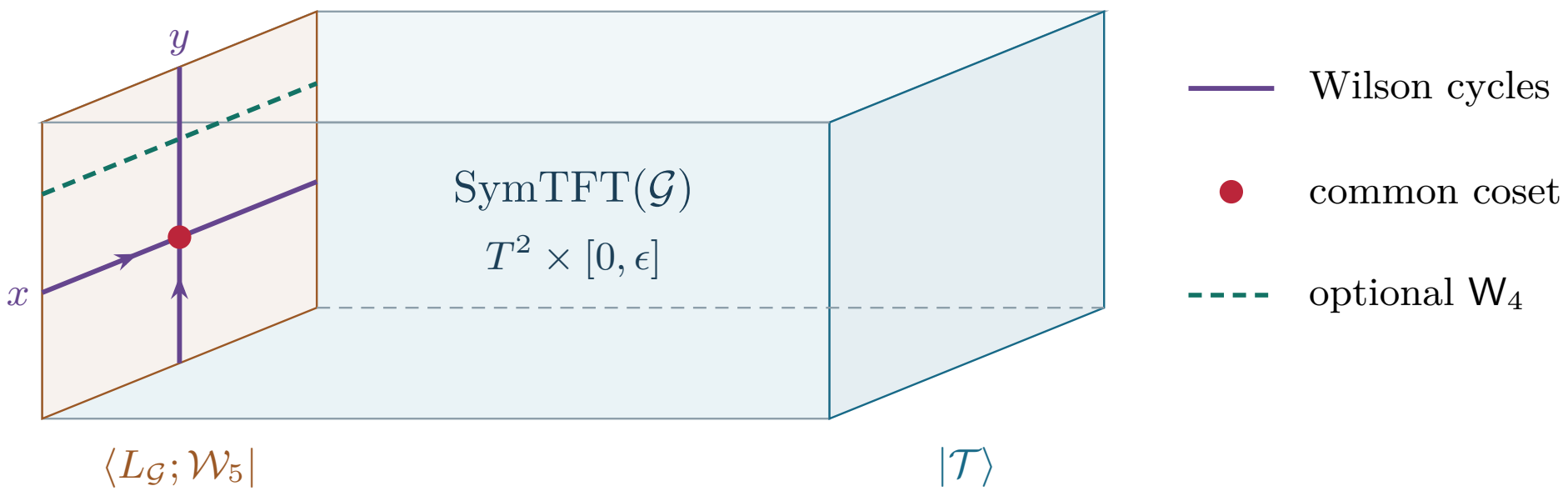
\begin{figure}[!htbp]
\centering
\begin{tikzpicture}[x=1cm,y=1cm,font=\small,
     mswslab/.style={draw=ink!50,line width=.45pt},
     mswloop/.style={draw=symviolet,line width=1.1pt},
     mswprobe/.style={draw=symteal,line width=1.05pt,densely dashed},
     mswtick/.style={-{Stealth[length=1.8mm]},draw=symviolet,line width=.85pt},
     mswlab/.style={anchor=west,font=\footnotesize,inner sep=2pt}]
\draw[mswslab,fill=symfill] (0,0) rectangle (6.25,2.35);
\draw[mswslab,fill=symfill!68] (0,2.35)--(2.18,3.23)--(8.43,3.23)--(6.25,2.35)--cycle;
\draw[mswslab,draw=symblue,fill=symblue!11] (6.25,0)--(8.43,.88)--(8.43,3.23)--(6.25,2.35)--cycle;
\draw[mswslab,draw=symgold,fill=symgold!8] (0,0)--(2.18,.88)--(2.18,3.23)--(0,2.35)--cycle;
\draw[mswslab] (0,2.35)--(6.25,2.35);
\draw[mswslab,densely dashed] (2.18,.88)--(8.43,.88);
\draw[mswloop] (0,1.00)--(2.18,1.88);
\draw[mswloop] (1.09,.44)--(1.09,2.79);
\draw[mswtick] (.31,1.125)--(.76,1.307);
\draw[mswtick] (1.09,.72)--(1.09,1.13);
\draw[mswprobe] (0,1.78)--(2.18,2.66);
\node[anchor=east,font=\footnotesize,text=symviolet,inner sep=1.5pt] at (-.04,.97) {$x$};
\node[anchor=south,font=\footnotesize,text=symviolet,inner sep=1.5pt] at (1.09,2.82) {$y$};
\fill[fill=mark] (1.09,1.44) circle (2.65pt);
\node[ink] at (4.22,1.81) {$\mathrm{SymTFT}(\mathcal G)$};
\node[font=\footnotesize,text=ink] at (4.22,1.28) {$T^2\times[0,\epsilon]$};
\node[font=\footnotesize,text=symgold] at (1.09,-.39) {$\langle L_{\mathcal G};\mathcal W_5|$};
\node[font=\footnotesize,text=symblue] at (7.34,-.38) {$|\mathcal T\rangle$};
\draw[mswloop] (9.10,2.62)--(9.78,2.62);
\node[mswlab] at (9.98,2.62) {Wilson cycles};
\fill[fill=mark] (9.44,1.80) circle (2.65pt);
\node[mswlab] at (9.98,1.80) {common coset};
\draw[mswprobe] (9.10,.98)--(9.78,.98);
\node[mswlab] at (9.98,.98) {optional $\mathsf W_4$};
\end{tikzpicture}
\caption{The quintic Wilson insertion. The left face represents a
torus with opposite edges identified. The solid lines carry the
same permutation representation along its cycles, with spatial
holonomy $x$ and temporal holonomy $y$. The red
junction requires a common coset and supplies its sign. The
dashed green line is the separate probe in \eqref{eq:five-line}.
The finite gauge group $\mathcal G$ acts on the parent CFT.
The five D2 residues are read from the marked current.}
\label{fig:quintic-slab}
\end{figure}

The junction correlates the two Wilson lines by requiring \emph{both}
holonomies to fix the same coset. A coset $aH$ is fixed precisely
when $a^{-1}xa,a^{-1}ya\in H$. Conjugating the pair and counting the cosets
gives, for the marked background trace $Z[x,y]$,
\begin{align}
 \frac1{|\mathcal G|}\sum_{xy=yx}w(x,y) Z[x,y]
 &=\sum_H\frac{\epsilon_H}{|H|}\!
      \sum_{\substack{x,y\in H\\xy=yx}}Z[x,y] ,
 \label{eq:induction5}\\
 J_{\mathcal C}[\mathcal W_5](\tau,\boldsymbol z)
 &=\eta^3\sum_{\mu\bmod5} h^{X_5}_{1,\mu}(\tau)
                    \frac{\Theta_\mu(\tau,\boldsymbol z)}{\eta^4}.
 \label{eq:W5}
\end{align}
Connectedness concerns the undecorated bulk $\mathcal C$. Its
untwisted identity is unique, geometric twists have positive vacuum
energy and pure shifts give non-zero momentum cosets. Cutting the decorated
torus gives a Hilbert space with a Wilson defect and a nonidentity
operator from the other line and the crossing. The coset labels are
defect degrees of freedom. The rank-24 projector of
appendix~\ref{sec:sign-projector} realizes the signs on the contributing
holonomies. It does not turn \eqref{eq:W5} into an ordinary elliptic
genus of $\mathcal C$ or establish a single vacuum in the defect sector.

\subsection{Fusion and a charged selection rule}
\label{sec:five-fusion}
A further Wilson line probes the charged sectors \cite{BTgauging,KTZ}.
In addition to the junction we insert the Wilson loop $\mathsf W_4$ in the
zero-sum representation of the affine group $F$, pulled back along $\mathcal G\to F$.
Its character is $4$ at the identity, $-1$ on a non-zero translation and zero
on elements with nontrivial dilation. If $\psi$ generates the characters
of $\mathbb F_5^\times$, squaring these values gives the fusion rule
\begin{equation}
 \mathsf W_4^2=\one+\psi+\psi^2+\psi^3+3\mathsf W_4 .
 \label{eq:five-fusion}
\end{equation}
Here $\mathcal W_5$ denotes the network, while $\mathsf W_4$ is a single
line of dimension four. The factor $4$ requires trivial spatial holonomy
in $F$, which contributes only to the neutral branch. All charged terms come
from non-zero spatial translations, so
\begin{equation}
 h^{[\mathsf W_4]}_{1,\mu}=-h^{X_5}_{1,\mu}
           \qquad(\mu\ne0).
 \label{eq:five-line}
\end{equation}
A modular transformation carries the inserted line to the transformed
cycle. The fusion rule \eqref{eq:five-fusion} acts within the quintic model.
Summing flat connections along a strip in the same way gives the interface
fusion $\mathcal D_{86}^\dagger\mathcal D_{86}=16\mathcal P_6$ in \eqref{eq:interface-fusion},
which relates two different theories.

The order-three Wilson phase of the geometric trisection in
appendix~\ref{app:tri5} acts on the combined surface flux. The five
D2 labels here come from the marked $A_4$ current. A Wilson line
preserves both central charges, whereas the transition from the
decantic to the quintic changes the field content.

\subsection{Distinct Wilson junctions with the same index}
\label{sec:junction-ambiguity}

Two explicit junctions agree in every D2 sector.
We keep the reference $h[5,8]$ and the second and third differences in
\eqref{eq:fourpairs} fixed. The sum $A$ of the first and fourth
differences admits a second realization $B$,
\begin{align}
 A & = h[5,4]-h[5,3]+h[113,011]-h[113,111],\nonumber\\
 B & = h[23,11]-h[23,21]+h[41,32]-h[41,22],
 \qquad A=B .
 \label{eq:alternative}
\end{align}
Here the equality holds for the projected vectors. Indeed the polar
coefficients of both sides, ordered by residue and then grade as in
appendix~\ref{sec:quintic-parity}, are
\[
 (0,-975,249075\,;\,0,12250\,;\,0,1125).
\]
Equation \eqref{eq:projrule5} gives these seven integers from finite
lattice sums. All terms use the same anomaly-free action of
\eqref{eq:common-group} restricted to subgroups preserving the mark.
Their differences obey the modular law of section~\ref{sec:neutral},
so the equality follows from the finite polar test.

The distinction between the junctions appears before the sum over
bundles. We write $T_A,T_B$ for the same signed combinations of
the temporal lattice sums in \eqref{eq:pairtheta}. Then
\[
 T_A=-220q+36365q^2+O(q^3),\qquad
 T_B=-220q+44490q^2+O(q^3).
\]
In the neutral branch at grade two, the temporal and spatial terms
of \eqref{eq:projrule5} give
\[
 A_0[2]=137825+111250,\qquad
 B_0[2]=178450+70625.
\]
The change of $40625$ in the first term cancels exactly in the sum.

For a direct probe, we choose spatial holonomy $g_I$ with the first four
quartets active and trivial temporal holonomy. Of the eight displayed
terms, only $h[5,4]$ has this active set. Its whole coset space is
fixed, since conjugation only raises $g_I$ to a non-zero power. Thus
the two functions $w(g_I,1)$ differ by $5^9$ in
\eqref{eq:cosetw}. The charged selection rule \eqref{eq:five-line}
survives the replacement. Its proof uses only the image of the
holonomy in $F$.

With the other two differences fixed, these are the only two choices
of distinct polar vectors in the search of appendix~\ref{sec:junction-count}.
Varying all four differences gives 219 signed decompositions.
The chosen representatives assign distinct weights to flat bundles
in a single model. A geometric calculation in a fixed background
could distinguish these weights directly.

The count measures the ambiguity of the insertion. Fix all poles
except the line coefficient. Four terms of each sign, with no
cancellation, realize 428 different values. Even requiring a positive
multiple of three leaves 74. For instance, $8250$ admits 622
decompositions. The incidence calculation \eqref{eq:lines} selects
$3\cdot2875=8625$. The coset construction realizes this choice in a
single theory. Appendix~\ref{sec:junction-count} gives the congruences
for unrestricted integer combinations.

The conics give a way to check the chosen target. With the vacuum
and the two charged ground terms fixed at $(5,0,0)$, write
$(a,b,c,d)$ for the remaining four poles in the order of
table~\ref{tab:fourpairs}. Elimination in \eqref{eq:serre} gives
\[
 \og{1}{2}{2}=31375+645a+5b-119c+95d .
\]
The nine coefficients in \eqref{eq:serre} are fixed by the vanishing of
the two forbidden grades and by the seven polar entries. Reading
grade two in residue two at $(a,b,d)=(-800,58500,0)$ gives
$-192125-119c$. The conic count of \cite[theorem~3.1]{KatzLines}
with the incidence factor in section~\ref{sec:quintic-fields}
gives $-2\cdot609250$ independently,
fixing $c=8625$ without using the line count. This checks the polar
vector and is common to all 219 junctions.

\section{The sextic and its three charge sectors}
\label{sec:X6}

The sextic and octic have three hypermultiplets each and admit
completed models of central charges $(44,18)$. The sextic has three
D2 sectors and the octic two. We first realize the sextic vector in
two ways and distinguish their untwisted currents. For the interface
in section~\ref{sec:shared} we use a third presentation in which the
sextic $A_2$ contains the octic $A_1$ in a common lattice with
compatible lifts of the two finite actions.
\subsection{The sextic surface and local fields}
\label{sec:sextic-fields}

The sextic is a cubic cover of $\PP^3$. After a shift of the
weight-two coordinate it has equation
\begin{equation}
 z^3+f_4(x)z+f_6(x)=0,\qquad x\in\PP^3 .
 \label{eq:cubic6}
\end{equation}
The M5 surface $P$ is the inverse image of a plane, so $B=|H|=(\mathbb P^3)^\vee$
and $H^0(P,K_P)$ has dimension three. The parameter $z$ in this equation
is a covering coordinate. The generic cubic cover has nontrivial branch
monodromy. The cyclic symmetry used in our construction acts on the
worldsheet by permuting three four-tori.

On a smooth
surface the sign-reversed primitive M5 flux lattice is
\begin{equation}
 \Gamma(X_6)\simeq U^6\oplus E_8^3\oplus E_6,\qquad
 \widehat\Gamma(X_6)=\bigcup_{\mu\bmod3}
  (\Gamma(X_6)_\mu\oplus(A_2+\lambda_\mu))
 \simeq U^6\oplus E_8^4 .
 \label{eq:6flux}
\end{equation}
The $E_6$ and $A_2$ representations are glued at their common center. Their
nontrivial modules have ground weights $2/3$ and $1/3$. The auxiliary
worldsheet $A_2$ currents distinguish the three flux cosets.
A line on $P$ has square $-3$ by adjunction,
so its projected vertex has left-moving energy $(1/3+3)/2=1+2/3$. The choice
of flux sign exchanges the two nontrivial modules.

The twelve right-moving bosons are the six real deformations and six periods.
They are accompanied by twelve real fermions, and their free currents give
a right-moving current algebra at level $k_R=3$. At a compact point a lattice
shift $v$ acts on the vertex operators of \eqref{eq:field5} by
\begin{equation}
 S(v)V_p S(v)^{-1}=e^{2\pi i(p,v)}V_p,\qquad
 p_{\rm twisted}\in\Lambda+v .
 \label{eq:shift-operator6}
\end{equation}
The shifts used below are orthogonal to the mark, so its currents are mutually
local with all twist sectors. The compact quotient is an ordinary spin CFT
once the finite anomaly cancels as specified below. Its protected trace has
the decomposition
\begin{equation}
 \mathcal H_{\rm orb}=
 \bigoplus_{\mu\bmod3}\mathcal V_{A_2+\lambda_\mu}
                  \otimes\mathcal K_\mu,\qquad
 \Str_{\mathcal K_\mu,\bar L_0=c_R/24}
        q^{L_0-42/24}=\eta^3h^{X_6}_{1,\mu}.
 \label{eq:Hilbert6}
\end{equation}
Here and below the Ramond grading includes the sign of the chosen spin theory.
The right equation is the character identity to be proved. The central charges
change as $(44,18)\to(42,18)\to(45,24)$ upon branching and adding the universal
sector, respectively. Modular transformations mix the branching spaces.

\subsection{Two compact realizations}
\label{sec:cyclic}
We give two compact realizations of the sextic vector, which differ in the
choice of even unimodular lattice. Both use three identical flat four-tori
with right-moving tangent fermions and a chiral lattice $\Lambda$ of rank
32. The three torus inversions use the same current shift, which preserves
the mark even after the cyclic permutation of the three tori. We write $0,v,s,c$
for the four classes of an even-rank $D_n$, with $v$ the odd integral coset
and $s$ the half-integral coset with even sum of integer parts, and we specify
$\Lambda$ by the glue subgroup added to the indicated root lattice.
In the following formulas an exponent on an entry denotes repetition. Our
first choice is
\begin{align}
 \Lambda_{\rm I}&=(D_{12}\oplus D_{12}\oplus D_8)
      +\langle(v,s,0),(s,v,0),(0,0,s)\rangle,\nonumber\\
 2\lambda_{\rm I}&=(0^7,2^3,4,-8\,;\,
          1^6,3^4,5,-7\,;\,0^6,6,6).
 \label{eq:NIE}
\end{align}
The entries of each triple in the first line of \eqref{eq:NIE} are coset
labels for $D_{12}$, $D_{12}$ and $D_8$, in that order. Angle brackets denote
the subgroup generated by the three triples. For example, $(v,s,0)$ shifts
the first block by a vector weight and the second by a spinor weight, and
leaves the third in its root lattice. The lattice $\Lambda_{\rm I}$ is the
union of the eight cosets obtained by adding these generators. In the second
line the three groups of coordinates of $2\lambda_{\rm I}$ follow the same
block order. Thus $(0^7,2^3,4,-8)$ means seven zeros, three twos, a four
and a minus eight.

The first two blocks give the Niemeier lattice with roots $D_{12}^2$, and the last is $E_8$. The second choice is
\begin{align}
 \Lambda_{\rm II}&=(D_8\oplus D_{12}\oplus D_{12})
    +\langle(0,s,s),(v,0,s),(s,v,v)\rangle,\nonumber\\
 2\lambda_{\rm II}&=(0^6,4,6\,;\,0^6,2^4,4,4\,;\,1^5,3^6,5).
 \label{eq:D812}
\end{align}
All three generators in each row are isotropic and mutually orthogonal modulo
one for the discriminant pairing, with quadratic form $p^2/2$, and the index
eight gives unimodularity. Both vectors $\lambda$ lie in the stated lattices,
with squared lengths 70 and 46. The mark $A_2$ occupies the first three positions
of the half-integral $D_{12}$ block of $\lambda$, so that both of its simple
roots are orthogonal to the shift.

The generators $e_i$ now invert the individual tori and $\omega$
cycles them. We set $H=\langle e_1,e_2,e_3\rangle$ and
$z_0=e_1e_2e_3$. We take the quotient
by
\begin{equation}
 G=H\rtimes\langle\omega\rangle,\qquad
 e_i:\lambda/2,\qquad \omega:-\lambda/3 ,
 \label{eq:G3}
\end{equation}
where the entries specify shifts on $\Lambda$. Gauging the common non-zero
half-period of the three tori with trivial mixed torsion gives the factor
$\tfrac12$ in \eqref{eq:cyc3}. We tabulate oscillator traces with positive
Ramond vacuum coefficient before fixing the overall parity.

\subsubsection{Finite anomaly}
The anomaly of the right-moving fermions must cancel that of the current
shift. The torus rotations preserve the three complex structures and lift
through $\mathrm{Sp}(3)$, so the right-moving fermion anomaly comes from
the integral degree-four spin class. For the chiral shift it is the ordinary
current anomaly $(\lambda^2/2)c_1^2$. Restriction to the subgroups $H$ and $\langle\omega\rangle$ of $G$ detects the difference, by transfer with coprime indices. On $H$, we write $x_i$ for the three integral
order-two classes of degree two. Two complex right-moving fermions of sign
$i$ contribute $x_i^2$. The left-moving class is $(\lambda^2/2)(\sum x_i)^2=\sum x_i^2$,
since $\lambda^2/2$ is odd. On the $\mathbb{Z}_{3}$ the right-moving
charges are two copies of $0,1,-1$. Half their sum of squares is two, equal
to $\lambda^2/2$ modulo three. The half-period can be gauged first as a change
of the torus lattice, and its derivative and its gauge shift are trivial.
These arguments use the geometric lifts on the fermions and a shift on a
bosonic even lattice.

\subsection{The projected trace}

Two types of commuting holonomies give non-zero terms in the trace. The first
type consists of pairs of sign changes, which act on each torus separately.
We call their sum $E$ when all three local pairs agree, and $M$ when exactly
two agree. The remaining cases vanish, because a trivial local pair leaves
a fermionic zero mode and three distinct nontrivial pairs give no integral
power. The diagonal half-translation leaves the first sum intact and halves
the second. The second type comes from four conjugate cyclic subgroups of
order six. We write $C$ for the contribution from the pairs that generate
one such subgroup. Appendix~\ref{app:comparisons} gives the oscillator products
with the phases and multiplicities. The numerator before the overall Ramond
sign is
\begin{equation}
 F_{\rm cyc}=\frac{E+\tfrac12 M+4C}{24}.
 \label{eq:cyc3}
\end{equation}
For the zero-flux family $\PP^\nt$, the geometric sign is
$(-1)^\nt$ by \eqref{eq:three-simple}. Equivalently, for two complex
fermionic zero modes per hypermultiplet, centering the total occupation $p$
at half filling changes $(-1)^p$ to $(-1)^{p-\nt}$. The helicity
insertion in \eqref{eq:helicity} saturates the universal quartet.
To implement this relative grading on the compact model we stack
$\mathrm{Arf}^{\nt}$, which contributes $(-1)^\nt$ on the periodic-periodic
torus and $+1$ on the other spin structures. This changes the spin theory
for odd $\nt$. An intrinsic origin of this choice in the interacting
M5 theory is unknown.

Thus $\mathcal F=-F_{\rm cyc}$ for $\nt=3$. Both lattices give scalar
coefficients $-4,768$ at grades zero and one. With $y$ measuring the first simple root, the
coefficients of $qy,q^2y$ are $-8,-29952$. Branching gives
\begin{equation}
 (\og{1}{0}{0},\og{1}{0}{1}\,;\,\og{1}{1}{0},\og{1}{1}{1})
       =(-4,612\,;\,0,-15768).
 \label{eq:six-poles}
\end{equation}
The line coefficient agrees with the geometric count $-2\cdot7884$. The shifts
were selected using these four polar coefficients. Their unbroken current
and vanishing finite anomaly give the multiplier, so the polar test proves
equality with the primitive vector of \cite{AFKPS}.

In the derivative basis of appendix~\ref{app:unary} this result reads
\begin{align}
 \eta^{54}h^{X_6}_{1,\mu}
 &=\frac{7E_4^6+58E_4^3E_6^2+7E_6^4}{216}\,\theta_\mu
  +\frac{5E_4^4 E_6+3E_4 E_6^3}{2}\,D_{3/2}\theta_\mu .
 \label{eq:sextic-op}
\end{align}
The four polar coefficients and the absence of one forbidden power determine
the five coefficients of this expression.

\subsubsection{Untwisted gauge currents}
\label{sec:sextic-roots}
The two presentations of the vector \eqref{eq:Hilbert6} can be distinguished
by their untwisted gauge currents. A norm-two lattice
vector $p$ survives both shifts of \eqref{eq:G3} precisely when
$(p,\lambda)\in6\Z$. All 32 Cartan currents survive. The first three columns of counts
below follow the block order of \eqref{eq:NIE} and \eqref{eq:D812}.
\begin{center}
\small
\begin{tabular*}{.92\linewidth}{@{\extracolsep{\fill}}lrrrrr@{}}
\toprule
Lattice & Block 1 & Block 2 & Block 3 & Total roots & Gauge currents\\
\midrule
$\Lambda_{\rm I}$  &92&44&128&264&296\\
$\Lambda_{\rm II}$ &60&74&50 &184&216\\
\bottomrule
\end{tabular*}
\end{center}
\noindent
In each $D_n$ block we put $v=2\lambda$. For each $i<j$ we count the sign
choices satisfying $\pm v_i\pm v_j\equiv0\pmod{12}$. The only additional norm-two
vectors occur in the last block of $\Lambda_{\rm I}$. Of its spinors
$p=\tfrac12(\epsilon_i)$ with an even number of minus signs, 64 obey
$\sum_i\epsilon_i v_i=0\bmod24$, in addition to 64 integral roots.
Every other nontrivial glue coset has minimum squared norm at least four.

\section{The octic \texorpdfstring{$X_8$}{X8} and its shifted translation}
\label{sec:X8}
The octic has two primitive residues. The marked root has level one, and
the numerator $P_\mu=\eta^{46}h_{1,\mu}$ has weight $43/2$. In contrast to
the sextic construction, the translation now includes a nontrivial action
on the gauge lattice.
\subsection{The double plane and its current}
\label{sec:octic-fields}

For $X_8$ the equation $w^2=f_8(x)$ makes the surface over a plane in $\mathbb P^3$
a double cover of $\mathbb P^2$ branched on an octic. Its periods and deformations
again give two real six-planes and twelve right-moving fermions. The flux
lattice changes to
\begin{equation}
 \Gamma(X_8)\simeq U^6\oplus E_8^3\oplus E_7,\qquad
 \widehat\Gamma(X_8)=
 \bigcup_{\mu\bmod2}(\Gamma(X_8)_\mu\oplus(A_1+\lambda_\mu))
 \simeq U^6\oplus E_8^4.
 \label{eq:8flux}
\end{equation}
The discriminant pairing now glues the $\mathbf{56}$ of $E_{7,1}$ to the
doublet of $A_{1,1}$, of lowest weights $3/4$ and $1/4$. In the geometry,
the charged states come from lines on the base plane over which $f_8$ becomes
a square. The preimage of such a line splits into two rational curves exchanged
by the deck involution. Their sum is the hyperplane class, so their primitive
projections have opposite sign. Each has square $-3$ in the surface and projected
left-moving energy $(1/2+3)/2=1+3/4$. Both belong to the same nontrivial
residue.

The free-field supercharges are those of section~\ref{sec:sextic-fields}.
At the compact point we take the mark $\alpha=e_1-e_2$ on the $D_8$ block
in \eqref{eq:D812}. The Cartan current $i\alpha\cdot\partial X$ and the two
opposite root vertices generate $A_{1,1}$. With the shifts in \eqref{eq:shift8}
the Ramond state space decomposes into
\begin{equation}
 (\mathcal V_{A_1}\otimes\mathcal K_0)
 \oplus(\mathcal V_{A_1+\alpha/2}\otimes\mathcal K_1),\qquad
 \Str_{\mathcal K_\mu,\bar L_0=c_R/24}
        q^{L_0-43/24}=\eta^3h^{X_8}_{1,\mu}.
 \label{eq:Hilbert8}
\end{equation}
The central charges change as $(44,18)\to(43,18)\to(46,24)$. From the sextic
to the octic, both the action on the states and the marked current change.
The Wilson line accompanying the translation changes both the
projection on charged states and the momenta in twisted sectors.

For the two individual quotients $G'$ denotes the group generated by $G$ of
\eqref{eq:G3} and this lifted translation, with a trivial current lift of
the translation in the individual sextic model. For the pair with a common
parent one instead uses both lifts of \eqref{eq:common6}. For every $[g]\subset G'$
the geometric eigenvalues specify the fractional boson and right-moving fermion
modes, the lattice is shifted according to \eqref{eq:shift-operator6}, and
the states are projected by the centralizer $C(g)$. In state-space notation
the construction is
\begin{equation}
 \mathcal H_{\rm orb}=\bigoplus_{[g]}
 \left(\frac{1}{|C(g)|}\sum_{h\in C(g)}
             \epsilon(g,h)\widehat h\right)\mathcal H_g .
 \label{eq:centralizer8}
\end{equation}
The total lifts include the vacuum phases fixed below and in \eqref{eq:DG}.
Gauging the free translation thus combines a projection with a sum
over twisted sectors.
\subsection{The octic from a translation acting on the currents}
\label{sec:cyclic8}

The permutation of section~\ref{sec:cyclic} and the second lattice also give
an individual parent for $X_8$, with the $A_1$ on the first two coordinates
of $D_8$. The inversion and permutation shift vector is changed to $\lambda$,
and the common half-period is accompanied by a gauge shift $\delta/2$, with
\begin{align}
 2\lambda&=(0^3,2^2,6^3\,;\,0^6,2^5,-10\,;\,1^5,3^4,5^2,-7),
 \nonumber\\
 \delta&=(0^5,(-1)^3\,;\,0^3,1^3,0^3,(-1)^2,1\,;\,
 \tfrac12(1^3,(-1)^4,1^2,(-1)^2,1)).
 \label{eq:shift8}
\end{align}
Both vectors have glue word $(v,0,s)$. Their Gram matrix is
\begin{equation}
 \begin{pmatrix}94&-20\\-20&12\end{pmatrix},
 \qquad \lambda'=\lambda+3\delta,\qquad (\lambda')^2=82 .
\end{equation}
The translation has trivial self anomaly since $\delta^2/2=6$ is even. The
mixed degree-four class vanishes because the pairing of $\lambda$ and $\delta$
is even. Both roots of the marked $A_1$ survive.

We define $D(\lambda)=E(\lambda)+4C(\lambda)$ with the same multiplicities as before.
The new numerator with positive vacuum is
\begin{equation}
 \boxed{\quad F_8^{\rm cyc}=
 \frac{D(\lambda)+M(\lambda)+D(\lambda')}{48} .\quad}
 \label{eq:octquot}
\end{equation}
The first two terms come from trivial translation holonomies, for which the
allowed pairs are precisely those of $G$. The last term collects the nontrivial
translation holonomies. For a nontrivial translation pair in the sign subgroup,
the common fixed point condition on all three tori requires all three sign
pairs to equal the translation pair. Thus only the order-two subgroup generated
by $z_0$ contributes. For a primitive cyclic pair $(a,b)$ in a centralizer
$C_6$, the translation pair must be proportional to $(a,b)$ modulo two. Otherwise
the two transformations generate a pure nontrivial translation and have no
common fixed point. If the proportional pair is non-zero, the generator becomes
the affine transformation $z_0\omega$ followed by the translation. It still
has sixteen fixed points since $1-z_0\omega$ is an isogeny. Its gauge shift
is now $\lambda'/6$, and the order-two generator also has the correct shift
$\lambda'/2$ modulo the lattice. The surviving pairs therefore give exactly
$D(\lambda')$. All these pairs generate cyclic groups, so no mixed discrete
torsion can change their contribution. For $\delta=0$, \eqref{eq:octquot}
reduces to \eqref{eq:cyc3}.

The octic also has $\nt=3$, so we branch $-F_8^{\rm cyc}$ on $A_{1,1}$
with the same Arf choice as the sextic. The charge-one
vacuum cancels between the two terms with different lifts of the translation.
The other polar coefficients in \eqref{eq:8solve} then determine the entire
vector. As for the sextic, the shifts were found by a search that used the
polar data. The two orbifolds can be related at the level of states, before
taking a supertrace, as shown in section~\ref{sec:shared}.

\subsection{The octic modular vector}
\label{sec:octic-modular}
On the octic the unary theta function has weight one half. After this change
of current, the reconstruction used for the sextic gives
\begin{align}
 \eta^{52} h^{X_8}_{1,\mu}
 &=\frac{103E_4^6+1472E_4^3E_6^2+153E_6^4}{5184}\,\theta_\mu
    \nonumber\\
 &\quad+\frac{503 E_4^4 E_6+361 E_4 E_6^3}{108}
                              \,D_{1/2}\theta_\mu .
 \label{eq:octic-op}
\end{align}

\subsection{A common parent and two projections}
\label{sec:shared}
To compare states with the octic, we use a third presentation of
the sextic vector on $\Lambda_{\rm II}$. We place the $A_2$ mark in
the first three coordinates of its $D_8$ block, so it contains the octic root
$e_1-e_2$. The lift below shares the order-three action and all even
sign changes with the octic. This makes both quotients available on
one Hilbert space. We first gauge
\begin{equation}
 K=\langle e_1e_2,e_2e_3\rangle\rtimes\langle\omega\rangle
       \simeq\mathfrak A_4,\qquad G=\langle z_0\rangle\times K,
 \qquad z_0=e_1e_2e_3 .
 \label{eq:commonK}
\end{equation}
The resulting theory $\mathcal B$ has four commuting involutions. We write
$S_v$ for a gauge shift by $v/2$ and $\mathsf t$ for the geometric half-period.
With $\lambda,\delta$ from \eqref{eq:shift8} and $\rho,\sigma$ given in appendix~\ref{app:interface-count},
they are
\begin{equation}
 Z=z_0 S_\lambda,\qquad T=\mathsf t S_\delta,\qquad
 R=S_\rho,\qquad W=S_{\sigma-\rho-\delta}.
 \label{eq:fourinvol}
\end{equation}
We keep the same Ramond sign and form $\mathcal C_i=\mathcal B/H_i$ with the following two order-four groups $H_i$,
\begin{equation}
 \begin{array}{c|c|c|c}
  &\text{generators}&\text{inversion vector}&
                      \text{translation vector}\\ \hline
 X_8& Z,T &\lambda&\delta\\
 X_6& ZR,TW &\lambda+3\rho&\sigma-\rho
 \end{array}
 \label{eq:common6}
\end{equation}
The replacement $\lambda\mapsto\lambda+3\rho$ changes the order-three shift
only by a lattice vector, and half the change is equivalent to $\rho/2$.
For the sextic the two vectors in \eqref{eq:octquot} are thus $\lambda+3\rho$
and $\lambda+3\sigma$, of squares 82 and 70.

The corresponding polar sums are \eqref{eq:8table} and \eqref{eq:shared6}.
Either projection can be undone by gauging its dual group, since the two
sums over dual holonomies impose trivial original holonomies on both cycles
by character orthogonality. The inverse gauging uses the full set
of twisted sectors.

\subsection{The charge transmitted by the interface}
\label{sec:interface68}

The sextic states carry $A_2$ charges and the octic states $A_1$ charges,
so we first relate the two measurements. For a mark $A_{k-1}$ we use the
block inclusion $\mathrm{SU}(k-1)\subset\mathrm{SU}(k)$. In the root lattice
the perpendicular line has generator $(1,\ldots,1,1-k)$ of norm $k(k-1)$.
We define
\begin{align}
 (\mathcal R_k h)_\nu
  &=\frac{1}{\eta}\sum_{\mu\bmod k} h_{1,\mu}
   \sum_{\substack{\ell\equiv\mu\ (k)\\
                   \ell\equiv\nu\ (k-1)}}
              q^{\ell^2/(2k(k-1))} .
 \label{eq:restrict}
\end{align}
For a coset vector $x_i-\mu/k$ with $\sum x_i=\mu$, the last coordinate determines
$\ell=\mu-kx_k$, and the first $k-1$ coordinates project to residue $\nu=\mu-x_k$.
By the theta decomposition, $\mathcal R_kh$ is thus the vector measured by
the smaller mark. The denominator accounts for one less current boson removed
from the parent and increases the effective $c$ of the MSW vector by one.
Equivalently, the map on the numerators $P_\mu$ is the same theta matrix
without $\eta^{-1}$. In particular, $\mathcal R_3$ is the restriction of
an $A_2$ measurement to an $A_1$ root. We apply it only to states for which
the background is held fixed.

The groups $H_6,H_8$ commute, have trivial intersection and generate $H_6\times H_8$.
Each fixes the marked $A_{2,1}$ in $\mathcal B$, so we can postpone the restriction
to $A_{1,1}$ until after the operation on the states.

The interface $\mathcal I_i$ gauges $H_i$ on one side of a line
and maps states of $\mathcal B$ to states of $\mathcal C_i$. Such a line
can be moved without changing the stress tensor, and here it preserves the
four supercurrents. The interface and its reverse have the usual fusion rules
for a finite gauging \cite{DLWW}, which follow in this example from a short
argument. In the product of two opposite interfaces the flat bundle on the
intermediate strip can have any holonomy $h\in H_i$, and shrinking the strip
gives a symmetry line $U_h$ for each choice. In the reverse order, summing
over the dual characters projects out nontrivial spatial twists. With $W_\xi$
the quantum symmetry line associated to a character $\xi$, this gives
\begin{equation}
 \mathcal I_i^\dagger\mathcal I_i=\sum_{h\in H_i}U_h,
 \qquad
 \mathcal I_i\mathcal I_i^\dagger
       =\sum_{\xi\in\widehat H_i}W_\xi .
 \label{eq:interface-elementary}
\end{equation}
Each side is an operator on the circle. We choose the ordinary gauging interfaces,
with no extra line inserted in the strip.

Composing the two operations gives the interface
\begin{equation}
  \mathcal D_{86}=\mathcal I_8\mathcal I_6^\dagger:
                    \mathcal C_6\longrightarrow\mathcal C_8 .
 \label{eq:interface-68}
\end{equation}
For $i\ne j$ the operator $U_g^{(i)}$ implements the symmetry of
$\mathcal C_i$ descending from $g\in H_j$ in the
simultaneous lift. With the mixed torsion set to
zero it commutes with the quantum symmetry. Hence
\begin{align}
  \mathcal D_{86}^{\dagger}\mathcal D_{86}
     &=\sum_{g\in H_8}\ \sum_{\xi\in\widehat H_6}
                U_g^{(6)}W_\xi=16\mathcal P_6,\nonumber\\
  \mathcal D_{86}\mathcal D_{86}^{\dagger}
     &=\sum_{h\in H_6}\ \sum_{\xi\in\widehat H_8}
                U_h^{(8)}W_\xi=16\mathcal P_8 .
 \label{eq:interface-fusion}
\end{align}
The interface has quantum dimension four, and dividing its circle operator
by four gives a partial isometry. Indeed $\mathcal P_i$ projects first onto
the $H_i$-untwisted sector and then onto invariants of the other subgroup.
Both images are canonically the same subspace
\begin{equation}
 \mathcal H_\cap=\mathcal H_{\mathcal B}^{\,H_6\times H_8}.
 \label{eq:interface-image}
\end{equation}
Here \emph{untwisted} refers to the final gauging. The transmitted
states have trivial spatial $H_6$ holonomy and include the $K$ twists
already present in $\mathcal B$. Gauging on the octic side supplies the
$H_8$-twisted sectors.

The restricted trace obeys
\begin{equation}
 h_\cap^{(2)}=\mathcal R_3 h_\cap^{(3)} ,
 \label{eq:interface-restrict}
\end{equation}
where the superscript is the number of branches. For instance, the common
states contribute $-4$ to each sextic charged ground term and $-16$ to the
octic one, and the complementary untwisted states cancel both contributions.
Adding the twisted sectors on each side recovers the full spectra
in \eqref{eq:interface-numbers}.
\contentsgroup{Relations and applications}

\section{Geometric transitions and the change of current}
\label{sec:transitions}
\label{sec:family}

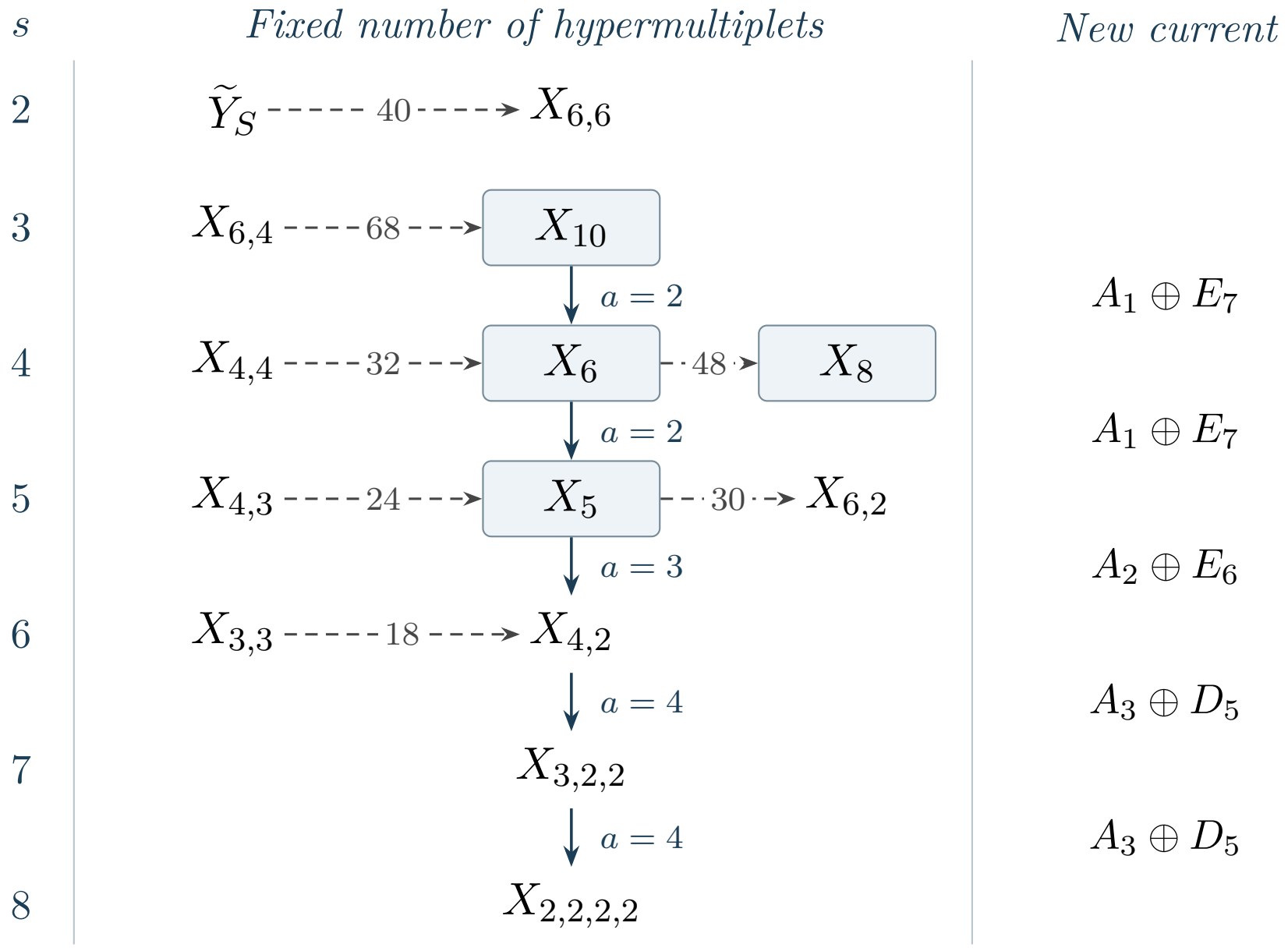
\begin{figure}[!htbp]
\centering
\begin{tikzpicture}[x=1cm,y=1cm,
 model/.style={inner sep=2pt,minimum height=6.4mm,font=\normalsize},
 main/.style={model,draw=ink!60,fill=tint,rounded corners=2pt,minimum width=15mm},
 vertedge/.style={-{Stealth[length=1.8mm]},line width=.67pt,ink},
 fixed/.style={-{Stealth[length=1.6mm]},line width=.58pt,densely dashed,black!73},
 count/.style={font=\scriptsize,fill=white,inner sep=1.5pt},
 head/.style={font=\small\itshape,text=ink}]
\node[head] at (-5.35,.7) {$s$};
\node[head] at (-1.0,.7) {Fixed number of hypermultiplets};
\node[head] at (4.36,.7) {New current};
\foreach \val/\yy in {2/0,3/-1,4/-2.15,5/-3.3,6/-4.45,7/-5.6,8/-6.75}
  \node[font=\small,text=ink] at (-5.35,\yy) {\val};
\draw[ink!30] (-4.9,.42) -- (-4.9,-7.08);
\draw[ink!30] (2.72,.42) -- (2.72,-7.08);
\node[model] (ys) at (-3.55,0) {$\YS$};
\node[model] (x66) at (-.68,0) {$X_{6,6}$};
\node[model] (x64) at (-3.55,-1) {$X_{6,4}$};
\node[main] (x10) at (-.68,-1) {$X_{10}$};
\node[model] (x44) at (-3.55,-2.15) {$X_{4,4}$};
\node[main] (x6) at (-.68,-2.15) {$X_6$};
\node[main] (x8) at (1.66,-2.15) {$X_8$};
\node[model] (x43) at (-3.55,-3.3) {$X_{4,3}$};
\node[main] (x5) at (-.68,-3.3) {$X_5$};
\node[model] (x62) at (1.66,-3.3) {$X_{6,2}$};
\node[model] (x33) at (-3.55,-4.45) {$X_{3,3}$};
\node[model] (x42) at (-.68,-4.45) {$X_{4,2}$};
\node[model] (x322) at (-.68,-5.6) {$X_{3,2,2}$};
\node[model] (x2222) at (-.68,-6.75) {$X_{2,2,2,2}$};
\foreach \start/\finish/\N in {ys/x66/40,x64/x10/68,x44/x6/32,x6/x8/48,x43/x5/24,x5/x62/30,x33/x42/18}
 \draw[fixed] (\start) --node[count]{\N} (\finish);
\foreach \start/\finish/\degree/\yy/\roots in {x10/x6/2/-1.575/{A_1\oplus E_7},x6/x5/2/-2.725/{A_1\oplus E_7},x5/x42/3/-3.875/{A_2\oplus E_6},x42/x322/4/-5.025/{A_3\oplus D_5},x322/x2222/4/-6.175/{A_3\oplus D_5}} {
 \draw[vertedge] (\start) --node[right=3pt,font=\scriptsize]{$a=\degree$} (\finish);
 \node[font=\small] at (4.36,\yy) {$\roots$};
}
\end{tikzpicture}
\caption{Geometric transitions. Dashed arrows keep $s=\nt+1$ fixed,
lower $\kappa$ by one and carry the number of ordinary nodes. Solid
arrows raise $s$ by one and $\kappa$ by the indicated degree $a$.
The last column gives the roots that complete to the extra $E_8$
on each solid arrow. Shading identifies the four hypersurfaces.}
\label{fig:chain}
\end{figure}

Geometric transitions relate the field contents of the four strings. We write
$X_{d_1,\ldots,d_j}$ for a complete intersection of degrees $d_1,\ldots,d_j$,
with weights fixed by the models in appendix~\ref{app:transition-checks}.
The four hypersurfaces belong to the two kinds of chains shown in figure~\ref{fig:chain}.
Along a row, one chiral boson passes from the auxiliary $A_{\kappa-1}$ current
algebra to the string, and the completed central charges stay fixed.
Moving down a solid arrow adds an entire hypermultiplet and eight left-moving
bosons to the completed theory. These are statements about the fields and
the flux lattice. In both cases the protected multiplicities can change at
the singular limit.

\Needspace{11\baselineskip}
\subsection{A projection at fixed \texorpdfstring{$s$}{s}}
Each horizontal arrow has source $X_+$ and target $X_-$. We set $k=H_+^3$.
Both are obtained from a common smooth threefold $Z$ by a contraction followed
by a smoothing \cite{Kapustka,Davies}. As in \eqref{eq:quartic-route}, the
smooth threefolds sit at the ends of the dashed arrows.
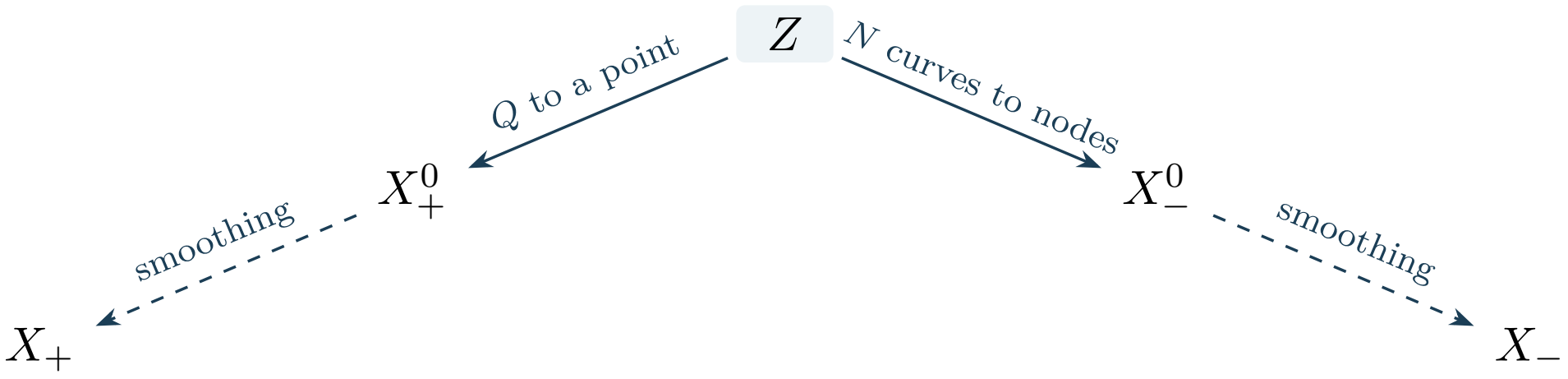
\begin{equation}
 \transitiondiagram{Z}{X_+^0}{X_-^0}{X_+}{X_-}
                   {$Q$ to a point}{$N$ curves to nodes}
 \label{eq:bitrans}
\end{equation}
On the source side, a node modulo simultaneous sign reversal is resolved
by a quadric surface $Q\simeq\mathbb P^1\times\mathbb P^1$. On the target
side, $N$ ordinary nodes are resolved by rational curves. Replacing a vanishing
three-sphere, or its free quotient, by the appropriate exceptional locus
gives
\begin{equation}
 e(Z)=e(X_+)+4=e(X_-)+2N .
 \label{eq:Eulerpair}
\end{equation}
The intermediate $Z$ has $Q|_Q=\mathcal O_Q(-2,-2)$. If $h$ is the pullback
of the target hyperplane, then $h|_Q=\mathcal O_Q(1,1)$, and $g=h+Q/2$ is
the rational pullback from the source. Consequently $g^3=h^3+1$ and $c_2(Z)g=c_2(Z)h-2$.
By \eqref{eq:budget}, $\kappa$ drops by one from the source to the target
while $s$ stays fixed.

\subsubsection{The sextic to the octic}
The special sextic and the branched double cover are
\begin{equation}
 A_2u^2+B_4u+C_6=0,\qquad w^2=B_4^2-4A_2C_6 ,
 \label{eq:sixtoeight}
\end{equation}
where subscripts are degrees in four homogeneous coordinates and $u$ has
weight two. The map $w=2A_2u+B_4$ resolves the choice of root. At $A_2=B_4=C_6=0$
a full projective line survives, and general forms give $2\cdot4\cdot6=48$
nodes. The Euler numbers satisfy $-204+4=-296+2\cdot48$.

On the wrapped surface a conic of square $-4$ is contracted. The rational
change of the primitive flux energy is the square of one abelian momentum,
as derived in \eqref{eq:squareline}, which recovers the theta kernel of \eqref{eq:restrict}.
Restricting the sextic trace gives $(-4,608)$ and $(-8,-30320)$
for the first two grades in the neutral and charged octic sectors.
The octic trace gives $(-4,888)$ and $(0,-59008)$, respectively.
For the five rows with only line fibers, combining the point incidence
\eqref{eq:three-simple} with the Euler identity \eqref{eq:Eulerpair} gives
\begin{equation}
 \Delta\og{1}{0}{1}
 =(-1)^{s-1}\big[(s-1)(4-2N)-s\big].
 \label{eq:node-test}
\end{equation}
Here $\Delta\Omega$ is the target minus the restricted source.
For $s=4$ and $N=48$, this simply reads $888-608=3(296-204)+4$.
The last $4$ comes from the oscillator in the restriction $612-4=608$.
The Euler numbers leave the charged correction $-28688$ undetermined.
Section~\ref{sec:interface68} describes the change of projection on states.

\subsection{The determinantal cover and the two sextics}
\label{sec:kummer}

The source $\widetilde Y_S$ in the first row of figure~\ref{fig:chain} is
the smooth double cover of a hypersurface in $\mathbb P^4_{1,1,2,2,2}$, defined
by the determinant of a symmetric four-by-four matrix of quadrics \cite[sec.~1]{MS}.
The cover resolves the two disjoint $A_1$ curves that come from the rank-two
locus and the ambient quotient. The Hodge numbers are $(h^{1,1},h^{2,1})=(1,23)$,
and $\chi(\widetilde Y_S)=-44$. With $\kappa=2$ and $c_2\cdot H=20$, Riemann--Roch
and Kodaira vanishing give $h^0(H)=2$, so the divisors form a one-parameter
family. If $s_0,s_1$ are independent sections, each divisor is the zero set
of $u s_0+v s_1$ for some $[u:v]\in\PP^1$.

The compact construction for this family uses only the inversion
$a$ of \eqref{eq:D8}. It acts trivially on the second torus and the
first $E_8$ factor. We remove both spectators before taking the
index. Retaining the spectator torus would give zero because its
fermionic zero modes are unsaturated. On the remaining torus and
two $E_8$ factors, the inversion has gauge shift and orthogonal root
\begin{equation}
 V=(e_1\,;\,(e_1+e_2)/2),\qquad \alpha=(e_3-e_4\,;\,0).
 \label{eq:kummer-shifts}
\end{equation}
The first shift is Weyl equivalent to $B_0$ in \eqref{eq:D8}. The second
is the pair of rotations in $C$. This compact Kummer model \cite{HT} has
central charges $(20,6)$, and $2(V^2-1/2)=2$ gives level matching. Branching
on $\alpha$ and restoring translations gives $(22,12)$. The vacuum trace
is $-2$. At charge one, the integral and spinor roots contribute $-2(24-32)=16$
in the untwisted sector, and the sixteen fixed points contribute $16\cdot2\cdot2=64$.
The polar pair $(-2,80)$ therefore fixes the vector in table~\ref{tab:msw}
\cite{MS}.

For the transition to $X_{6,6}$, restriction alone gives exactly the new
vector. At zero marked chemical potential the weight-ten numerator is $-2E_4E_6$,
and the result is \cite{AFKPS}
\begin{equation}
 h^{6,6}=\frac{J^+_{\YS}(\tau,0)}{\eta^3}
 =-\frac{2E_4E_6}{\eta^{23}}
 =q^{-23/24}(-2+482q+282410q^2+16775192q^3+\cdots).
 \label{eq:X66}
\end{equation}

The first excitation is $328+3(-2)+2(80)=482$. The odd sector of the original
geometry contributes to it, even though the resulting theory has just one
branch. The associated projection of a symmetric matrix produces 32 line
fibers and eight conics, as shown in appendix~\ref{sec:projection66}. This
accounts for all 40 nodes in the top row of figure~\ref{fig:chain}.

\subsection{Adding one hypermultiplet}
\label{sec:weighted-steps}
The vertical chain begins with
\begin{equation}
 X_{10}\longrightarrow X_6\longrightarrow X_5
       \longrightarrow X_{4,2}.
 \label{eq:weighted-steps}
\end{equation}
Each step passes through two singular limits with a common resolution. On
the later side, a del Pezzo surface $E$ of degree $a=K_E^2$ is contracted
to a point. The first two steps have $a=2$ and use different specializations
from the genus-one fibrations. For example, the first resolves the two descriptions
\begin{equation}
 w^2=B_5^2-4A_4C_6,\qquad A_4 y^2+B_5y+C_6=0
 \label{eq:weighted-main}
\end{equation}
over $\mathbb P(1,1,1,2)$. The first has 60 nodes, and the second contracts
a quartic double plane. The next step resolves a determinant with 20 nodes.
The ordinary complete intersections continue the chain \cite{Kapustka},
\begin{equation}
 X_5\longrightarrow X_{4,2}\longrightarrow
 X_{3,2,2}\longrightarrow X_{2,2,2,2},
 \qquad a=3,4,4 .
 \label{eq:qchain}
\end{equation}
The first target can also be presented as a weighted $X_{2,2,4}$ with one
coordinate of weight two and six of weight one. A general quadric eliminates
the weight-two coordinate, giving $X_{4,2}\subset\mathbb P^5$ with its polarization
unchanged.

The classes $h,g$ are the earlier and later hyperplanes on the resolution. They satisfy
$g=h+E$, $g|_E=0$ and $h|_E=-K_E$. Adjunction gives
\begin{equation}
 g^3-h^3=a,\quad c_2(Z)(g-h)=12-2a,\quad
 \Delta s=1,\quad \Delta c=12-a=e(E).
 \label{eq:deltadp}
\end{equation}

The new hypermultiplet increases the number of right-moving fermions by four.
In the left-moving sector, completing the enlarged mark contributes the remaining
$a$ bosons, so the completed change is $(12,6)$. The exceptional roots pair
with $A_{a-1}$ as indicated in figure~\ref{fig:chain}. We label the
completed lattice by $(\kappa,s)$ to specify its signature. For example,
$X_{10}$ and $X_{6,6}$ both have $\kappa=1$, with $s=3$ and $2$,
respectively. By \eqref{eq:plus},
\begin{equation}
 \widehat\Gamma_{(\kappa+a,s+1)}
 \simeq \widehat\Gamma_{(\kappa,s)}\oplus E_8\oplus U^2 .
 \label{eq:dpnarain}
\end{equation}
The two extra hyperbolic planes record the paired tensor modes of
the new hypermultiplet. Two real deformation coordinates complete
the multiplet. Its coupling to the compact fields matters for the
trace because a free torus has unsaturated fermionic zero modes.
Appendix~\ref{sec:addquad} derives the relative charge in the enlarged mark.

\subsection{Other variants and reconstruction from charged sectors}
\label{sec:variants}
The horizontal rows also connect $X_{4,4}$ to the sextic, $X_{4,3}$ to the
quintic and then to $X_{6,2}$, and $X_{3,3}$ to $X_{4,2}$. The changes in
their polar data are listed in table~\ref{tab:restrict}. In the $X_{6,4}\to X_{10}$
row the full difference is $-248E_4/\eta^{11}$. For these comparisons on
the four hypersurfaces the neutral function suffices, because it determines
the whole vector by \eqref{eq:one-column}.

The vertical chain illustrates the role of charged data. On
$X_{3,2,2}$, where $\kappa=12$, multiplication by five preserves
the discriminant form and exchanges labels 1 and 5 while fixing 0.
In the conjugation-even subspace,
their difference is spanned by $v=e_1+e_{11}-e_5-e_7$. The normalized Fourier
matrix fixes $v$, and the translation eigenvalue is $e^{2\pi i\,13/24}$.
Equation \eqref{eq:one-column} therefore leaves precisely
\begin{equation}
 \ker(P\mapsto P_0)=\eta^{13}M_{28}\,v .
 \label{eq:neutral-kernel}
\end{equation}
Indeed all other labels are resolved up to conjugation or the known neutral
component. Dividing by $\eta^{13}$ removes the remaining phase and leaves
a holomorphic scalar form of weight $69/2-13/2=28$. Conversely every such
form has zero neutral component after multiplication by $\eta^{13}v$. Since
$M_{28}$ has dimension three, the marked trace in \eqref{eq:glue}
retains three independent coefficients beyond the neutral trace.

\section{Worldsheet constraints at higher D4 charge}
\label{sec:higher}

For several D4-branes, the rank-one construction supplies two inputs.
It gives the internal index of each singly wrapped constituent and
fixes the normalization of the relative charge. For a split $r=a+b$, subtracting
the energy of the diagonal flux from the two individual energies leaves
\begin{equation}
 \frac{Q_a^2}{2\kappa a}+\frac{Q_b^2}{2\kappa b}
 -\frac{(Q_a+Q_b)^2}{2\kappa r}
 =\frac{(bQ_a-aQ_b)^2}{2\kappa abr},
 \label{eq:relative-cost}
\end{equation}
where $Q_a,Q_b$ are D2 charges. The relative level $\kappa abr$ also equals
$2g-2$ for the intersection curve of smooth transverse divisors of classes
$aH,bH$. The level constrains the energies at which joined states can occur.
The stability condition selects the bound states that contribute.

The full central charges of the bound state are $c_L(r)=\kappa r^3+c_2r$
and $c_R(r)=\kappa r^3+c_2r/2$ \cite{MSW,HMM,OSTY}. Their excess over
those of $r$ separated strings is
\begin{equation}
 c_{L,R}(r)-r\,c_{L,R}(1)=\kappa(r^3-r).
 \label{eq:cubicgap}
\end{equation}
In the index the continuum of separated strings produces a modular anomaly
\cite{AFKP,ABMP,ABmock,AMPan}. Lower charges control the modular
completion, while the polar coefficients encode bound-state
multiplicities. Repeated charges enter with the rational weight
$\overline\Omega(\gamma)=\sum_{d|\gamma}d^{-2}\Omega(\gamma/d)$,
with divisibility tested on the full charge lattice \cite{JS,MPS}. The D6
charge remains zero.

The companion paper \cite{WangD4} applies this grading to flux and point
excitations on a moving surface. At $r=4$ on the decantic, for example, the
surface equation has $(2r^3+34r)/12=22$ coefficients, and a point removes
one parameter. In the range where the companion's stability analysis excludes
competing families, the vacuum and one-point indices are $-22$ and $-21\,e(X_{10})=6048$.
The general bounds, local sign assumptions and higher-charge tables
are given in \cite{WangD4}.

\section{Anomalies and topological modular forms}
\label{sec:anomalies}
\label{sec:tmf}
Inflow constrains the fields. The TMF tests below ask which of their
characters admit integral lifts.
\subsection{Inflow and the relative charge sectors}
In our conventions a right-moving complex fermion contributes $+p_1(T\Sigma)/24$
to the gravitational anomaly, and $c_2(R)|_{\mathrm{Cartan}}=-z_R^2$. Here
$Q$ denotes the physical abelian charge background. For one wrapped brane
the worldsheet anomaly is \cite{HMM,OSTY}
\begin{equation}
 I_4=\frac{6s-c}{24}p_1(T\Sigma)+s\,c_2(R)
            -\frac{\kappa}{2}c_1(Q)^2.
 \label{eq:I4}
\end{equation}
Indeed, write $T=T\Sigma\oplus TP$, $N=N_3\oplus(K_P)_{\R}$.
In these chirality conventions the tensor contributes
$-\int_P[p_2(N)-p_2(T)+(p_1(T)-p_1(N))^2/4]/48$.
Using $p_1(N_3)=-4c_2(R)$, $\int_Pp_1(TP)=-\kappa-2c_2$ and
$\int_Pc_1(K_P)^2=\kappa$ gives the first two terms. The abelian
level is $h^2=\kappa$. Inflow permits a gravitational anomaly, while
gauging an internal symmetry requires trivializing its finite anomaly,
including the mixed terms in \eqref{eq:gram4}.

As in section~\ref{sec:two-targets}, the spatial flux labels and
temporal measurements are related by finite Fourier transform. The
auxiliary current cancels the opposite discriminant phases in
\eqref{eq:glue}. This finite pairing alone implies no continuous
$\SU(\kappa)$ symmetry of the relative MSW theory.

\subsection{A test for separating a chiral current}\label{sec:current-test}
With one real right-moving supercharge the completed observable has
degree $n$ and its normalized character has weight $n/2$,
\begin{equation}
 n=2(c_R^+-c_L^+)=-12s-4,\qquad
 \cW(\tau,\boldsymbol z)=\eta^n J^+
           =\frac{\cF(\tau,\boldsymbol z)}{\Delta^s}.
 \label{eq:W}
\end{equation}
Periodic TMF allows negative degrees and cusp poles. Membership in the
character image is an arithmetic question. Interpreting it as a necessary
condition on a compact $(0,1)$ theory assumes the proposed field-theory
orientation \cite{TYglobal}. In degrees divisible by four the scalar
image has basis \cite[Fact~3.24]{TYglobal}
\begin{equation}
 d_{ijl}E_4^iE_6^j\Delta^l,\quad i\ge0,\quad j=0,1,\quad l\in\Z,
 \qquad d_{ijl}=
 \begin{cases}
 24/\gcd(24,l),&i=j=0,\\
 2,&j=1,\\
 1,&\text{otherwise}.
 \end{cases}
 \label{eq:Hopkins}
\end{equation}

All four scalar specializations $\cW(\tau,0)$ pass. A spectator
$E_{8,1}$ contributes $E_4/\Delta$ in degree $-16$. Set
$f_X=\cW(\tau,0)\Delta/E_4$ and $j_{\rm mod}=E_4^3/\Delta$.
The least positive multiplier $m_X$ putting $f_X$ in the image
\eqref{eq:Hopkins} in degree $n+16$ is
\begin{equation}
\begin{array}{c|r|l|r}
 X&n&f_X&m_X\\ \hline
 X_{10}&-40&(3j_{\rm mod}-3560)/\Delta&3\\
 X_5&-64&(5j_{\rm mod}^2-9375j_{\rm mod}+2825950)/\Delta^2&6\\
 X_6&-52&(-4j_{\rm mod}+2592)E_6/\Delta^2&1\\
 X_8&-52&(-4j_{\rm mod}+2888)E_6/\Delta^2&1
\end{array}
 \label{eq:factor}
\end{equation}
For $X_{10}$ the trace is undecorated. Splitting off a spectator would
leave a compact theory of degree $-24$. Its $\Delta^{-1}$ coefficient
would have to be divisible by 24, whereas $-3560\equiv-8\bmod24$.
Under the orientation hypothesis this excludes a decoupled tensor factor.
The sextic and octic pass this necessary test.

For $X_5$ the quotient of the junction amplitude has degree $-48$ and
$2825950\equiv10\bmod12$, giving $m_{X_5}=6$. This excludes, for example,
a common spectator in all nine terms of \eqref{eq:induction5} with
absolute integral residual characters. Their signed sum would be integral.
A bulk factorization alone places no such condition on a torus with
intersecting defects. Neither test excludes an $E_8$ current subalgebra.

\subsection{Keeping the marked current}
The completed models have explicit level-one currents. On $X_5$ the
finite action leaves the left-moving $A_4$ of \eqref{eq:torusC} fixed,
and the junction weights depend only on holonomies. On $X_6,X_8$ the
shifts pair trivially with the marked roots. Their vertex operators and
Cartan currents commute with the right-moving supercharge, so the
completed trace can couple to an $\SU(\kappa)$ background. We test its
membership in the character image of $\pi_n R_\kappa$ in \eqref{eq:Rk}.
An equivariant orientation of the interacting string or of a defect
would be additional input.

For a root $\alpha$ set $w=2\pi iz$, $C=[w^2]\cF(\tau,z\alpha)$,
$P=\cF(\tau,0)$
and $G=12C-E_2P$. The inhomogeneous terms cancel, so $G$ is modular of weight
$6s$. With $\varphi=\varphi_{-2,1}$ and $E_{4,1}=(E_4\varphi_{0,1}-E_6\varphi)/12$,
\begin{align}
 \cW_\alpha&=\frac{P\varphi_{0,1}+G\varphi}{12\Delta^s}
 =A\,\frac{E_{4,1}}{\Delta}+B\,\varphi,\nonumber\\
 A&=\frac{P}{E_4\Delta^{s-1}},&
 B&=\frac{G+PE_6/E_4}{12\Delta^s}.
 \label{eq:root}
\end{align}
Indeed $\varphi=w^2+O(w^4)$ and $\varphi_{0,1}=12+E_2w^2+O(w^4)$, and an
index-one even form is determined by these two terms. The moment $C$ weights
each state by half its squared charge, so it has to be evaluated before the
chemical potential is set to zero.

In this normalization $A=f_X$. For the sextic and octic the
remaining coefficients are
\begin{equation}
 B_6=\frac{216E_4^3-276480\Delta}{\Delta^3},
 \qquad B_8=\frac{224E_4^3-327744\Delta}{\Delta^3}.
 \label{eq:root-68}
\end{equation}
The moments begin with $-24q-26784q^2$ and $-16q-54720q^2$.
Both $A,B$ pass \eqref{eq:Hopkins}, as do $A/2,B/2$ on the sextic.
Appendix~\ref{app:refinement} constructs the equivariant lifts.

\subsection{The quintic parity condition}\label{sec:neutral-parity-test}
On the quintic, retaining the full $A_4$ mark reveals a parity
condition on primitive polar data with the given multiplier and growth,
\begin{equation}
 \boxed{\quad\og{1}{0}{2}\equiv\og{1}{0}{1}\pmod2.\quad}
 \label{eq:qparity}
\end{equation}
This is the single obstruction to an integral expansion in the five
lattice characters and their $j_{\mathrm{mod}}$ multiples
(appendices~\ref{sec:transfer} and~\ref{sec:quintic-parity}).
Appendix~\ref{app:refinement} derives its necessity for \eqref{eq:Rk}
from the differential \eqref{eq:tominaga}. For the known vector it
tests one bit, the parity of $58500-(-800)$.

At zero background, opposite non-zero momenta in \eqref{eq:glue} cancel
modulo two, leaving $P_0=\eta^{55}h_{1,0}$. The integral basis
$E_4^7,E_4^4\Delta,E_4\Delta^2$ of weight 28 reduces to $1,\Delta,\Delta^2$.
Multiplying $5-800q+58500q^2+\cdots$ by $1-55q+1430q^2+\cdots$
gives the three coordinates $(1,1,0)$ modulo two. Thus at every grade
\begin{equation}
 P_0(\tau)\equiv 1+\Delta(\tau)
 \equiv 1+\sum_{j\ge0}q^{(2j+1)^2}\pmod2 .
 \label{eq:odd-squares}
\end{equation}
Here the Jacobi triple product gives triangular exponents in
$\prod_{l\ge1}(1-q^l)^3$. Taking its eighth power modulo two and multiplying
by $q$ gives the odd squares.

For $5\nmid j$ the geometric index satisfies $25\mid\og{1}{0}{j}$.
Choose
$q_1=5/2$ for a neutral stable sheaf $F$ on the Fermat quintic.
Riemann--Roch and \eqref{eq:charge}--\eqref{eq:h} give
$\chi(F)=q_0+50/24=5-j$. If $1\ne g\in A=\mathbb F_5^2$ fixes
$[F]$, an isomorphism $g^*F\simeq F$ has scalar fifth iterate by
simplicity. Rescaling it to make this iterate one gives cyclic descent
along the free degree-five cover of section~\ref{sec:free-five}.
Hence $5\mid\chi(F)$ by Riemann--Roch for the \'etale cover. For $5\nmid j$ the
action on the coarse moduli space is therefore free. The intrinsic
Behrend weight is invariant \cite{Behrend}, so its Euler integral
is divisible by 25, including at $j=2$. This argument requires no
simultaneous linearization of $A$ on vanishing cycles.

In the compact calculation the spatial terms in \eqref{eq:projrule5}
vanish modulo 125. Dilation equates the four non-zero phase multiplicities,
so $T$ reduces to the unshifted theta series modulo five. With the
prefactor five the four same-lattice differences in \eqref{eq:fourpairs}
vanish modulo 25. The remaining term $h[5,8]=R$ in \eqref{eq:vac5} gives
$H_0(q)\equiv5\sum_{n\ge0}a_nq^{5n}\pmod{25}$ directly.

Together with \eqref{eq:qparity} and the even input $\og{1}{0}{1}=-800$,
this gives $50\mid\og{1}{0}{2}$. The pairing at $(Q,j)=(15,2)$ is $-18$,
so
\begin{equation}
 \PT(15,-28)\equiv0\pmod{900},\qquad
 \GV^{(29)}_{15}\equiv500\pmod{900}.
 \label{eq:900}
\end{equation}
Indeed the two higher genera contribute $\binom{60}{2}(-100)+58(-9200)$.
These are congruences for the known values $-1053000$ and $-342400$.
Since $58500$ already enters \eqref{eq:fourpairs}, they give no
independent test of the junction.

\section{Conclusion and outlook}
\label{sec:outlook}
\begingroup
\setlength{\parindent}{0pt}
\setlength{\parskip}{.36\baselineskip plus 1pt minus 1pt}
We have constructed compact $(0,4)$ worldsheet models that reproduce the
primitive MSW vectors of the quintic, sextic, octic and decantic.
The harmonic modes of the tensor and the scalars on a moving M5 surface
form complete multiplets locally, and the integral fluxes determine how
their charge sectors are assembled. Completing the flux lattice with a
level-one current makes this assembly visible in a compact trace.
Branching the current and restoring the translational oscillators then
gives the primitive modular vector. We use finite quotients for the
decantic, sextic and octic. On the quintic we also insert a Wilson
junction. In each case the polar terms were used to choose
the compact model and the observable, and the higher grades follow from
modularity. Distinct junctions on the quintic and two different spectra
of untwisted currents on the sextic give the same respective indices.
In the range of section~\ref{sec:pt-application}, converting the
worldsheet coefficients to curve counts reproduces all 290
tabulated GV invariants in our comparison, through genus 111.

For the F-theory string on a line in the base of $X_{18}$, the half-period
sum recovers the decantic index, including the change of translational
factor. At enhanced symmetry the charge-two states fix the part of the
Jacobi numerator invisible at the four half-periods. Equation~\eqref{eq:charge-transfer}
then relates the individual charges before specialization. In the transition
from the sextic to the octic the interface identifies the shared states and
the change of projection determines the charged correction. The extra surface in the
genus-one degeneration accounts for the increase in the number of
hypermultiplets.

\subsection*{Limitations}
We use the polar coefficients to choose models. Once the weight and multiplier
are fixed, matching these coefficients forces agreement at every grade
(section~\ref{sec:neutral}). Agreement at higher grades alone cannot distinguish
the models that pass this test.

In section~\ref{sec:phase-lift} the $X_{18}$ index allows two values for the
decantic coefficient at grade one, $-575$ and $-567$. The odd-charge count
in the split geometry fixes $\sigma_b=+1$ and selects $-575$, leaving the
mixed sign on $a$ undetermined (appendix~\ref{app:sign-scan}).

The quintic trace includes a Wilson network (section~\ref{sec:quintic-network}).
Distinct junctions give the same index in every charge sector
(section~\ref{sec:junction-ambiguity}). Appendix~\ref{sec:junction-count}
counts 219 distinct weight assignments on the tested flat bundles
before identifying equivalent defects.

For the sextic and octic, appendix~\ref{app:lift-counts} varies only the
order-two lifts in sections~\ref{sec:cyclic} and~\ref{sec:cyclic8}.
The counts of signs, junctions and lifts hold the parent theories fixed.
They give no success rate for a search over such theories. The two sextic models
have 296 and 216 untwisted gauge currents (section~\ref{sec:sextic-roots}).
Twisted sectors and holomorphic torus momenta can enlarge their
weight-one algebras.

Proposition~\ref{prop:cyclicpath} in section~\ref{sec:quintic-compact}
compares flux theories on a fixed smooth surface. A deformation of the
interacting MSW string to the free-field point remains to be established.
Such a derivation must explain how the $2\nt$ compact coordinates of section~\ref{sec:integral-mark}
represent motion in $|H|\simeq\PP^{\nt}$, how the periods and polarization
extend across singular divisors (section~\ref{sec:fluxcomplex}), and which
finite actions and Wilson junction the interacting M5-brane selects.

The sheaf interpretation in section~\ref{sec:neutral} uses a geometric
input distinct from the modular bootstrap of \cite{Cyclops}.
The \href{https://github.com/cyclops-collab/cyclops-public/blob/main/RESULTS.md}{CYCLOPS project}
lists the proofs of \cite{FeyzRankOne} as undergoing verification.

The TMF tests in sections~\ref{sec:current-test}--\ref{sec:neutral-parity-test}
concern character lifts and are insensitive to torsion. Applying them to the
interacting string assumes a field-theoretic orientation.

\subsection{Outlook}

\subsubsection{Higher D4 invariants}
For two constituents of given charges, \eqref{eq:relative-cost}
fixes the energy of their relative flux. The next step is to count
the bound states at that energy. Two results of CYCLOPS
\cite[sections~5 and~6]{Cyclops} give precise tests for such a count.
On the quintic, wall-crossing determines all 36 polar coefficients at
D4 charge two. Some receive contributions from more than two centers.
The coefficients satisfy the single constraint imposed by mock
modularity and fix a unique series of depth one. Four non-polar
coefficients were checked independently by wall-crossing. On the
decantic, a wall-crossing formula allowing D4 constituents of arbitrary
charge, together with GV data through genus 95, gives all eleven
independent polar coefficients at charge three. Six are neutral and
five belong to the two charge-conjugate sectors, which share one
series. These data and the lower-charge series fix a mock modular
form of depth two.

The first neutral excitation on the decantic illustrates what a direct
count adds to this result. In the companion calculation
\cite[eq.~(6.9)]{WangD4}, every surface in $|3H|$ passes through the
base point. Placing a point there imposes one fewer condition on the
surface and adds one to the index. A family of open-string matrices
passes the stability test but leaves a D6 and
an anti-D6 mode unpaired in the bulk. Excluding it subtracts one.
With the local sign assumption of \cite{WangD4}, the rational invariant is
\[
 \bOm_{3,0}[1]
 =\bigl(12e(X_{10})+1\bigr)+\bigl(55/3-1\bigr)
 =-10313/3,
 \qquad \og{3}{0}{1}=-3438 ,
\]
in agreement with \cite[eqs.~(6.4) and~(6.5)]{Cyclops}. The repeated-charge term of
section~\ref{sec:higher} accounts for the difference between the indices,
$\og{1}{0}{0}/3^2=3/9$. The two unit corrections
cancel for different physical reasons. A worldsheet calculation of
the light modes where families of bound states meet could determine
their relative signs in cases where the corrections survive.

\subsubsection{Dynamics of the wrapped brane}
A local model for the coupling between currents and gauge fields
comes from BPS strings in six-dimensional M-string orbifold theories
on $T^2\times\C^2/G$, with
$G$ a finite subgroup of $\SU(2)$ \cite[sections~4 and~5]{CL}.
Three-dimensional Kronheimer--Nakajima quiver theories on adjacent
intervals meet at two-dimensional interfaces carrying level-one
affine ADE currents. Coupling these currents to the neighboring gauge
fields cancels the abelian gauge anomalies. The monodromy of the
six-dimensional two-form fields at infinity selects the representations
of the current algebra. Each choice defines a sector of the resulting
relative $(0,4)$ theory.

For the wrapped brane we propose to replace the boundary condition
at infinity by gluing to the rest of the surface. For example, an
ordinary double point has local model $\C^2/\Z_2$. The exceptional
curve in the resolution has self-intersection $-2$, and the two
discriminant classes of its $A_1$ lattice label the two possible fluxes
in $H^2(S^3/\Z_2,\Z)$. A concrete test is to match them to the spin
$0$ and $1/2$ representations of the level-one $A_1$ current algebra.
The compact trace would then sum over both fluxes, pairing the local
contribution with the fields on the complement in the same boundary
sector. Cancellation of the gauge anomaly in each sector could
constrain the coupling of localized modes to the compact fields.
Ongoing work \cite{WangM5} aims to derive this coupling from the
interacting theory of wrapped M5-branes.

\subsubsection{Counting microstates}
A black hole and a black ring can contribute to the same
five-dimensional BPS index because it sums over the spacetime
$\SU(2)_R$ spin at fixed $m=2J_L^3$. At fixed M2-brane degree $Q$,
the plot of $\log|\Omega_{\rm 5D}(Q,m)|$ against $|m|$ develops a kink. The
numerical study of \cite{HLring} interpreted the change of slope
as a transition from rotating black holes at low spin to black rings
at high spin. The four-dimensional description explains the role of
the MSW string. A D6 center bound to a D4--D2--D0 center with one
unit of D4 charge lifts in five dimensions to a ring with one unit
of M5 dipole charge \cite[section~5.2]{HLring}. The larger set of GV data
in \cite{AKPring} confirms the kink, traces it to a corresponding
feature in the genus distribution and gives evidence that rings
of unit dipole charge dominate the high-spin index.

The PT/MSW correspondence makes the comparison quantitative.
In the notation of section~\ref{sec:PT}, the contribution of
$(e,l)=(0,0)$ to \eqref{eq:wall} is a single coefficient of our trace
times the signed electromagnetic pairing,
\[
 \PT_1(Q,n)=(-1)^{n+Q-s}(n+Q-s)\,
             \og{1}{\mu}{n+L},\qquad \mu=Q\bmod\kappa .
\]
Under the hypotheses of section~\ref{sec:pt-application} this is the
full PT invariant \cite{AFKPS}. The numerical tests of
\cite[section~4.2]{AKPring}, including degree 26 on $X_5$ and
degree 31 on $X_{4,2}$, show that $\PT_1/\PT$ stays close to one
from the Castelnuovo bound to the vicinity of the kink, far beyond
the range of the exact formula. For negative spin projection $m$, the
high-spin estimate of \cite[eq.~(3.29)]{AKPring} relates the two
indices with the shift $n=m+2$,
\[
 \Omega_{\rm 5D}(Q,m)\simeq\PT_1(Q,m+2),
 \qquad m<-m_{\rm kink}(Q),
\]
where $m_{\rm kink}(Q)>0$ is the location of the change of slope
in $|m|$.

The decantic illustrates the precision needed to detect a second
contribution. At $Q=5$ and $n=-12$, \eqref{eq:firstwall} gives
$\PT_1=-2\,064\,064\,100$ and $\PT-\PT_1=-72$. The relative
correction is only $3.5\times10^{-8}$. Estimating the remaining terms in \eqref{eq:wall} within
its range of validity, and the higher-charge contributions beyond
it, would help explain the accuracy of the single-string estimate.

A separate microscopic test concerns cancellations in the MSW trace.
In the decantic orbifold, after removing the universal multiplet,
one can resolve right-moving Ramond ground states by their worldsheet
$\SU(2)_R$ spin at each left-moving grade. Two singlets and a doublet
give four states and a net index $1+1-2=0$. Following these states
away from the orbifold point would distinguish those that recombine
into long multiplets from those that remain BPS.

\subsubsection{Other Calabi--Yau threefolds}
The transitions in section~\ref{sec:family} suggest extending the construction
from hypersurfaces to the complete intersections $X_{4,2}$, $X_{3,2,2}$ and
$X_{2,2,2,2}$. A first test is to identify a compact model and a current
embedding that reproduce the polar terms in each D2 sector. On $X_{3,2,2}$
the sectors exchanged by multiplication by five give a particularly
sensitive test. By \eqref{eq:neutral-kernel}, their difference probes
three independent coefficients beyond those fixed by the neutral
trace. A direct computation of these coefficients would test the
current embedding.

\subsubsection*{Data availability}
\begin{samepage}
The project repository provides MSW Fourier coefficients, PT and GV
tables, the comparison with the CYCLOPS data, higher-rank D4--D2--D0
indices, Python calculations and a partial formalization in Lean.
The \href{https://github.com/HaibaraOperator/MSW-worldsheet-for-higher-rank-invariants/tree/main/data/GV\%26PT/worldsheet}{comparison tables}
record the degree, residue, grade and polar status of each entry.
The \href{https://github.com/cyclops-collab/cyclops-public/tree/ca6be4bfc01dac2c7a9b9cce2e2148d45732616a/data/one-parameter}{reference dataset}
is identified by the published revision used in the comparison.
The source archive accompanying this revision of \arx{2612.41418}
includes the programs and data for the trace and curve comparisons,
the toric periods, the junction and shift counts, and the lattice
and congruence tests. The file \texttt{README.md} describes how to
run them.
\par\nobreak\smallskip\noindent
{\small\url{https://github.com/HaibaraOperator/MSW-worldsheet-for-higher-rank-invariants}}\par

\end{samepage}
\endgroup
\pdfbookmark[2]{Acknowledgements}{acknowledgements}
\section*{Acknowledgements}
The author thanks Kimyeong Lee, Ying-Hsuan Lin, Guglielmo Lockhart, Jan Manschot
and Xin Wang for helpful discussions. This project began during the author's
visit to the Institute for Advanced Study (IAS). The author is especially
grateful to Ying-Hsuan Lin for first pointing out that the worldsheet construction
of the MSW CFT and its decomposition into sectors could clarify the structure
of the elliptic genus. The author also thanks Guglielmo Lockhart and Xin
Wang for their hospitality in Bonn and at the University of Science and Technology
of China (USTC), respectively.
AI tools assisted with symbolic checks, the finite enumerations and
the editing of the text. They also assisted with the derivation in
section~\ref{sec:pt-application}, the proof of proposition~\ref{prop:cyclicpath}
and the additional proofs in the appendices.
The author takes full responsibility for the scientific content of this manuscript.
\clearpage
\appendix
\contentsgroup{Appendices}
\begingroup
\linespread{1}\small
\setlength{\abovedisplayskip}{5pt plus 2pt minus 2pt}
\setlength{\belowdisplayskip}{5pt plus 2pt minus 2pt}
\setlength{\abovedisplayshortskip}{2pt plus 2pt}
\setlength{\belowdisplayshortskip}{4pt plus 2pt minus 2pt}
\setlength{\textfloatsep}{13pt plus 3pt minus 3pt}
\setlength{\intextsep}{12pt plus 3pt minus 3pt}

\section{Zero modes and the primitive polar test}
\label{app:unary}

\subsection{Period cycles and oscillator modes}
\label{sec:periods}
Over the smooth locus of $B=|H|$, $\Omega_X$ identifies $T_B$ with the
holomorphic two-forms on the fibers. For the following period calculation
assume a proper generically finite $a:\widetilde B\to B$ of degree $m$
with smooth source, an extended period map to a neat arithmetic quotient
and an extension $\mathscr H\simeq a^*T_B$ of the Hodge bundle
\cite{FeyzRankOne}. On the space labelling fluxes of residue $\mu$
and $v^2/2=t$, the period pairing $s_v$ extends $\mathrm dW_v$ of
\eqref{eq:fluxW} as a section of $\mathscr H^\vee$. Its Koszul complex is
\begin{equation}
 \mathcal C_v=\left(\bigwedge\nolimits^\bullet\mathscr H,
                        \iota_{s_v}\right),\qquad
 \mathcal Q_v=\bar\partial+\sqrt{\lambda}\,\iota_{s_v},
 \qquad \lambda>0.
 \label{eq:super}
\end{equation}
Exterior generators have degree $-1$. Holomorphy gives
$\mathcal Q_v^2=0$ with potential $\lambda\|s_v\|^2$. We pull back the
section, without applying $\mathrm da$. Locally under $z=u^e$ a simple
zero in $z$ has length $e$ in $u$ and a unit stays a unit. At a zero,
$t$ fixes the Hodge norm, so compact charts meet only finitely many labels.

For $t>0$ let $Z_{\mu,t}$ be the localized top Chern cycle of these
sections, including both signs when distinct. It is the refined pullback
of the period locus, transverse upstairs since each isotropic basis vector
can vary towards $v$. This prescription includes excess intersections
over the discriminant. Define $\operatorname{NL}_\mu(t)=\deg Z_{\mu,t}/m$.
On a further cover $b:B'\to\widetilde B$ of degree $d$, proper pushforward of the localized
cycle gives $d Z_{\mu,t}$ by the projection formula applied to
$b_*[B']=d[\widetilde B]$ \cite[chaps.~14 and~18]{Fulton}. A common
refinement thus gives the same normalization for compatible extensions.
The localized Chern character starts in codimension $\nt=\dim B$,
so Riemann--Roch sees only the rank of any coupled bundle. For $t=0$
use $c_{\nt}(\mathscr H^\vee)$ from $v=0$. The rank-$c-3$ oscillator
bundle and the normalized trace are
\begin{align}
 \mathscr V&=(\mathscr H^\perp/\mathscr H)\oplus
 a^*(T_B\oplus\Omega^1_B),\label{eq:osc-bundle}\\
 J_\mu^{\rm per}&=\eta^{-(c-3)}
       \sum_{t\ge0}\operatorname{NL}_\mu(t)q^t .
 \label{eq:zero-period}
\end{align}
Symmetric powers of $\mathscr V$ at each frequency supply the eta
factor, cancelling the period weight $(c-3)/2$ \cite{Garcia,FeyzRankOne}.
Translations restore weight $-3/2$. A finite cover cannot remove
nontrivial unipotent monodromy. Where the extension fails, a boundary
prescription and comparison with singular-support sheaves are additional
inputs \cite{Shesh,FeyzRankOne}. The decantic fiber jump in
\eqref{eq:basepoint} is computed by incidence, independently of this
normalization.

On a smooth compact critical component $Z$ with nondegenerate normal Hessian,
symmetry gives excess bundle $T_Z^\vee$ and index $(-1)^{\dim Z}e(Z)$.
For a rational line or conic $C$ on a quintic with $H^0(N_{C/X})=0$,
also $H^1(N_{C/X})=0$. On a smooth support $P$ the normal sequence identifies
$H^0(\cO_C(H))\simeq H^1(N_{C/P})$. By semiregularity the period differential
factors through this map between restriction to $C$ and its dual. Surjectivity
pairs precisely the normals to the $\PP^2$ or $\PP^1$
of supports, giving $3$ or $-2$.

\subsection{The polar entries}
\label{sec:bridge}
\begin{table}[htbp]
\centering\small
\begin{tabular}{@{}lcrrrr@{}}
\toprule
$X$ & $\mu$ & $\og{1}{\mu}{0}$ & $\og{1}{\mu}{1}$ &
 $\og{1}{\mu}{2}$ & $\og{1}{\mu}{3}$\\
\midrule
$X_{10}$ &0&$\underline{3}$&$\underline{-575}$&271955&206406410\\
$X_5$&0&$\underline{5}$&$\underline{-800}$&$\underline{58500}$&5817125\\
&1&$\underline{0}$&$\underline{8625}$&$-1138500$&3777474000\\
&2&$\underline{0}$&$\underline{0}$&$-1218500$&441969250\\
$X_6$&0&$\underline{-4}$&$\underline{612}$&$-40392$&146464860\\
&1&$\underline{0}$&$\underline{-15768}$&7621020&10739279916\\
$X_8$&0&$\underline{-4}$&$\underline{888}$&$-86140$&132940136\\
&1&$\underline{0}$&$\underline{-59008}$&8615168&21430302976\\
$\YS$ &0&$\underline{-2}$&328&173306&8884920\\
&1&$\underline{80}$&53984&3630304&103073600\\
\bottomrule
\end{tabular}
\caption{MSW indices \eqref{eq:h} up to charge conjugation. Underlining
marks all polar entries, including zeros \cite{AFKPS,MS}. The determinantal
phase $\YS$ enters section~\ref{sec:transitions}.}
\label{tab:msw}
\end{table}

For $X_5,X_6,X_8$ a point moving in $X$ imposes one condition on
$|H|\simeq\PP^{s-1}$ and a fixed line imposes two. The smooth incidence spaces give \cite{Behrend}
\begin{equation}
 \og{1}{0}{0}=\sigma s,\qquad
 \og{1}{0}{1}=\sigma(s-1)e(X),\qquad
 \og{1}{1}{1}=\sigma(s-2)L_X,\qquad
 \sigma=(-1)^{s-1}.
 \label{eq:three-simple}
\end{equation}
On $X_5$ a length-two subscheme imposes two conditions. Coincident pairs
have directions in $\PP^2$, giving $3[\binom{e(X)}2+3e(X)]=58500$.
Section~\ref{sec:dihedral} treats the decantic base point.

Assume the projection by the weight-one coordinates is finite and everywhere defined.
Over a line, the other coordinates are binary forms of degrees $w_i>1$.
We compactify their coefficients with weights $w_i$ and one extra weight one.
Solutions at infinity would have all weight-one coordinates zero.
Pure weight-one monomials ensure transversality for general equations of
degrees $d_j$. Integrating the Euler class along the weighted fibers and then
over $\mathrm{Gr}(2,s)$ with dual tautological roots $x,y$ gives the line count
\begin{equation}
 L_X=[x^{s-1}y^{s-2}](x-y)
 \frac{\prod_j\prod_{a=0}^{d_j}(d_j+ ax+(d_j-a)y)}
      {\prod_i\prod_{a=0}^{w_i}(w_i+ ax+(w_i-a)y)} .
 \label{eq:lines}
\end{equation}
In order, the three counts are $2875$, $7884$ and $29504$.

\subsection{Reconstruction from poles}
We use the characteristic of \cite[sec.~3.2]{AGMP}. For $m\equiv2\mu+\kappa\bmod2\kappa$ we define
\begin{equation}
 \theta_\mu=\sum_m u_\kappa(m)q^{m^2/(8\kappa)},\qquad
 u_\kappa(m)=
 \begin{cases}
  (-1)^{m/2},&\kappa\ {\rm even},\\
  (m/2)(-1)^{(m-1)/2},&\kappa\ {\rm odd}.
 \end{cases}
 \label{eq:agtheta}
\end{equation}
For even $\kappa$ the weight is $t=1/2$. For odd $\kappa$ the first
elliptic derivative gives $t=3/2$ and $\theta_0=\eta^3$ at $\kappa=1$.
We iterate $D_w=q\partial_q-wE_2/12$ at $w=t,t+2,\ldots$ and
sum over $a,b\ge0$ with $4a+6b=(c+3\kappa-3)/2-t-2\ell$ to obtain
\begin{equation}
 h_{1,\mu}=\eta^{-(c+3\kappa)}
 \sum_{\ell=0}^{\lfloor\kappa/2\rfloor}
 \sum_{a,b} u_{\ell ab} E_4^aE_6^b D^\ell\theta_\mu .
 \label{eq:serre}
\end{equation}
The shift $m/(2\kappa)\in\mathbb Z+\mu/\kappa+1/2$ corrects
\cite[eq.~(5.2), v2]{AFKPS} for even $\kappa$, as their eq.~(5.4) starts
at $q^{\kappa/8}$ for $\mu=0$. Grades start at
$-\mu+\lfloor\mu^2/(2\kappa)+\mu/2\rfloor$. Removing negative grades
reduces $(2,9,5,5,3)$ unknowns to $(2,7,4,4,2)$ in table~\ref{tab:msw}.

For $m=\lfloor\kappa/2\rfloor$ set $D_{\mu\ell}=D^\ell\theta_\mu$,
$\alpha_\mu=(2\mu-\kappa)^2/(8\kappa)$, $d_\mu=[q^{\alpha_\mu}]\theta_\mu$
and $w_D=(m+1)(t+m)$. The scalar coefficients
$f_\ell=\sum_{a,b}u_{\ell ab}E_4^aE_6^b$ obey
\begin{equation}
 \det D=\eta^{2w_D}\prod_{\mu=0}^m d_\mu
 \prod_{\mu<\nu}(\alpha_\nu-\alpha_\mu),\qquad
 f_\ell=\frac{\det D[\ell\leftarrow\eta^{3\kappa}P]}{\det D}.
 \label{eq:wrons}
\end{equation}
Monic leading polynomials of consecutive degrees give the Vandermonde
factor. Since $\sum_\mu\alpha_\mu=w_D/12$, $\det D/\eta^{2w_D}$ is
holomorphic of weight zero with finite character, hence constant.
The replacement $\eta^{3\kappa}P=\eta^{c+3\kappa}h$ has the same multiplier and starts at
$\kappa/8+\delta_\mu\ge\alpha_\mu$ in each row, so $f_\ell$ is
holomorphic. The nine quintic equations give
\begin{equation}
 \begin{aligned}
 \eta^{70}h_{1,\mu}^{X_5}
   &=f_0\theta_\mu+f_1 D\theta_\mu+f_2 D^2\theta_\mu,\\
 f_0&=-\tfrac{E_4^2}{24}
      (E_4^6-1675E_4^3\Delta+354190\Delta^2),\\
 f_1&=\tfrac{25E_6}{36}
      (E_4^6-1275E_4^3\Delta+133790\Delta^2),\\
 f_2&=\tfrac{25E_4}{6}
      (E_4^6-1875E_4^3\Delta+565190\Delta^2).
 \end{aligned}
 \label{eq:five-op}
\end{equation}

\subsection{Recovering the marked charges}
For $F=\eta^{12s-4}J^+$ set $P=F(\tau,0)$,
$F_{\lambda,l}=[y^l]F(\tau,z\lambda)$ and
\begin{equation}
 \alpha=(1,-1,0,\ldots),\qquad v=(1,1,-1,-1,0)\in A_4 .
\end{equation}
For $\kappa=2,3$, $[q^0]P$ fixes the vacuum. Subtracting neutral roots
from $[q]F_{\alpha,1}$ gives the charged ground term with multiplicity one
or two, respectively. Then $[q]P$ and $[q^2]F_{\alpha,1}$ fix the next
neutral and charged terms. For $\kappa=5$ we use
\begin{equation}
 \bigl([q^0]P,[q]P,[q^2]P,\,
 [q]F_{\alpha,1},[q^2]F_{\alpha,1},\,
 [q]F_{v,2},[q^2]F_{v,2}\bigr).
 \label{eq:seven}
\end{equation}
After subtracting lower shells, $\mathbf5$, $\wedge^2\mathbf5$ and their
conjugates give the charge multiplicities
$\left(\begin{smallmatrix}2&6\\0&2\end{smallmatrix}\right)$ at each grade.
Thus \eqref{eq:seven} fixes all seven entries. A root alone yields at most
five parameters in $M_{28}\oplus M_{30}$ with one cusp constraint.

\section{Genus-one fibrations and their multisections}
\label{sec:vertical-family}\label{app:vertical-family}
We use the surface pairing of \cite[apps.~D,E]{PSfiber}. The multisection
degree $m$ counts points on a generic fiber, whereas $\kappa$ counts D2
residues. On $X_5$ these are $3$ and $5$.

\subsection{The bisection between \texorpdfstring{$X_{18}$ and $X_{10}$}{X18 and X10}}
\label{sec:line-lattice}
Completing the square in the decantic of weights $(1,1,1,2,5)$ gives
\begin{equation}
 w^2=t z^5+f_2 z^4+f_4 z^3+f_6 z^2+f_8 z+f_{10},
 \qquad f_j\in H^0(\PP^2,\cO(j)).
 \label{eq:dec-tuning}
\end{equation}
At $t=0$, $z=1$ gives a node modulo $(x_i,w)\mapsto(-x_i,-w)$.
Extracting the quadric yields
\begin{align}
 W^2&=f_2 V^4+f_4UV^3+f_6U^2V^2+f_8U^3 V+f_{10}U^4,
 \nonumber\\[-2pt]
 &\hspace{12mm}
 \begin{array}{c|rrrr}
    &U&V&W&x_i\\ \hline
    &1&1&2&0\\
    &-2&0&1&1
 \end{array}
 \qquad \pi:Y\longrightarrow\PP^2 .
 \label{eq:dec-quartic}
\end{align}
The chart $U=1$ recovers the complement of the center. The bisection
$E=\{U=0\}$ double covers the plane branched on $f_2=0$, hence is a quadric.
For $D$ the pullback of a line, $[V]=2D+E$ contracts $E$ and descends
to $2H$ since $H$ fails to be Cartier at the quotient point \cite[sec.~3.2.1]{Asp}.
The other branch of \eqref{eq:quartic-route} deforms the Jacobian of
\eqref{eq:dec-quartic}, $y^2=x^3-27Ix-27L$, freely in degrees $12,18$ to $X_{18}$. For
$(a,b,c,d,e')=(f_2,f_4,f_6,f_8,f_{10})$ we have
\[
 I=12ae'-3bd+c^2,\qquad L=72ace'+9bcd-27ad^2-27b^2e'-2c^3 .
\]

\subsubsection{Node count}
On the bundle of lines in $\cO(1)\oplus\cO(3)\oplus\cO(5)$, squaring
quadratics embeds $\cO(-2)$ in $\mathcal V=\bigoplus_{j=1}^5\cO(2j)$.
Global generation gives transverse zeros of the quotient section away from
fourth powers, which a general family avoids. For $t=c_1(\cO(1))$ and
base hyperplane $h$, pushing $t^2,t^3,t^4$ down gives $1,-9h,58h^2$,
hence $\int c_4(\mathcal V/\cO(-2))=16\cdot58-8\cdot30\cdot9+4\cdot340=128$.
Two double roots smooth independently, giving a Jacobian node $uv=st'$.
At a transverse triple root the cubic's constant term is a base coordinate,
so the total space is smooth \cite[eq.~(6.11)]{SchTors}. Thus
$e(Y)=-540+256=-284$. Replacing the quadric by the Milnor fiber of Euler
number zero gives $e(X_{10})=-288$.

\subsubsection{The half-period}
Over a general line $\ell$, $S$ double covers $\mathbb F_2$ branched along
a smooth $4s_0+10f_0$. The negative section and ruling pull back to $C,f$ with
\begin{equation}
 K_S=f,\qquad C^2=-4,\qquad C f=2,\qquad g(C)=0.
 \label{eq:line-curves}
\end{equation}
This plane is primitive. Rationality of the quotient forces invariant classes
to be of type $(1,1)$. Since $\operatorname{Pic}^0(S)=0$, their bundles
descend upon normalizing the deck action on the connected ramification curve.
Irreducible nodal singular fibers give the middle Leray quotient
\begin{equation}
 f^\perp/\Z f\simeq H^1(\ell,R^1\pi_*\Z)\simeq II_{4,28}.
 \label{eq:line-leray}
\end{equation}
Translations preserve $H^1$ and its invariant stalks. On the Jacobian
the section of square $-3$ and $f$ span a unimodular plane with even
complement of signature $(4,28)$ since $K_S=f$.
When $f_2|_\ell$ is a square and $f_4$ is non-zero at its root, $C$ splits
into two sections meeting once. Transporting one class $u$ back gives
\begin{equation}
 u^2=-3,\qquad uf=1,\qquad uC=-2,\qquad
 W_*=C-2u-4f\in L_*=\langle f,u\rangle^\perp,\qquad W_*^2=-8 .
 \label{eq:Wstar}
\end{equation}
Modulo two, $W_*$ in \eqref{eq:line-leray} is independent of $u$ and
non-zero by primitivity. Its left-moving norm gives index four.

Contracting $C$ produces $\frac14(1,1)$ \cite[example~3.1 and cor.~3.3]{FPRR}.
The free involution on the smoothed $A_1$ cover acts antipodally on the
vanishing sphere, so a rational homology ball replaces $C$. In $C^\perp\otimes\Q$,
\begin{equation}
 K_P=f+C/2,\qquad K_P^2=1,\qquad
 H^2(P,\Z)_{\rm free}=C^\perp+\Z K_P .
 \label{eq:rationalblowdown}
\end{equation}
The orthogonal projection $f+C/2$ of the canonical class completes
$C^\perp$ to a unimodular lattice since $C^\perp$ extends by zero and has
determinant four. For $L_0=\{x\in L_*:xW_*\in2\Z\}$,
$\iota(x)=x-\tfrac12(xW_*)f$, we have
$C^\perp=\iota(L_0)\oplus\Z(u+f)$ and $K_P=u+f+\iota(W_*/2)$, hence
\begin{equation}
 \boxed{\quad K_P^\perp=\iota\big(L_0+\Z W_*/2\big).\quad}
 \label{eq:line-isometry}
\end{equation}
This determines the relative embedding in \eqref{eq:line-neighbour}.
The two period maps can differ.

\subsection{The quintic trisection}
\label{app:tri5}
In the next three models the hyperplane pulls back to $A=D+E$, with
exceptional surface $E=\{U=0\}$ and transverse coordinates $Ux_i$.
Blowing up a double line gives
\begin{equation}
 \sum_{i=0}^3 U^i f_{2+i,3-i}(x;V,W)=0,\qquad
 [V]=[W]=A .
 \label{eq:vertical5}
\end{equation}
The bidegrees refer to $x$ and $(V,W)$. Multiplying by $U^2$ recovers
$X_5$. The $(2,3)$ trisection $E$ fibers in conics over the line with nine
singular fibers. A general hyperplane meets the line elsewhere in an $A_1$
point admitting simultaneous resolution after quadratic base change.
For $Ux_1+\epsilon V=0$ degenerating to $D\cup E$, the smoothing section
on the genus-two curve $C=D\cap E$ has two zeros. Resolving
$uv+\epsilon w=0$ on the $E$ side blows up both to give $T$.

\subsection{The sextic trisection}
\label{app:tri6}
At a triple point $(0,0,0,1,0)\in\PP(1,1,1,1,2)$, take final coordinates
$(V,UW)$ with $[V]=A$, $[W]=A+D$. Dividing by $U^3$ yields
\begin{equation}
 \sum_{i+j\leq3} U^{3-i-j}V^i W^j f_{6-i-2j}(x)=0 .
 \label{eq:vertical6}
\end{equation}
The $W^3$ term excludes $U=V=0$, so $E$ is a smooth cubic in $(x,W/V)$
contracted to the point. It meets each generic fiber three times. The double
curve is a plane cubic and the smoothing section never vanishes, so $T=E$.

\subsection{The octic bisection}
\label{app:bi8}
At a quadruple point of the branch surface in $\PP^3$, take covering
coordinate $U^2W$ with $[V]=A$, $[W]=2A+2D$. Then
\begin{equation}
 W^2=\sum_{i=0}^4 U^i V^{4-i} f_{4+i}(x).
 \label{eq:vertical8}
\end{equation}
Here $T=E$ double covers the plane branched on a quartic and the double
curve has genus one. For either point contraction a general hyperplane misses $E$.
The coordinate sums $3A+2D,3A+3D,4A+4D$ equal the respective equation
classes, proving crepancy. Relaxing multiplicities restores the hypersurfaces.
The Jacobians with fundamental bundle $-K_{\PP^2}$ deform to $X_{18}$.

\subsection{Gluing the fluxes}
\label{sec:missing-fields}\label{sec:neck-charge}
For $X_5,X_6,X_8$ write the hyperplane limit as $S\cup_C T$.
Put $S=D$, $m=ED^2$, $g_C=g(C)$,
$a=2g_C-2$ and $B=C_T+h_T$, where $h_T=A|_T$ is a ruling for $X_5$
and zero otherwise. Adjunction and opposite normal degrees give
\begin{align}
 K_S&=f,& f C_S&=m,& C_S^2&=a-m,\\
 K_T&=h_T-C_T,& C_T h_T&=a,& C_T^2&=m-a,\nonumber\\
 A|_S&=f+C_S,& h_T^2&=0,& B^2&=m+a=\kappa .
 \label{eq:component-data}
\end{align}
Thus $B$ is characteristic. Normalization gives $\chi(\cO_P)=3+g_C$,
and smoothing gives $e(P)=e(S)+e(T)-2e(C)$. Relative to the completed
F-theory string,
\begin{equation}
 (c_L^+,c_R^+)-(32,12)=g_C(12,6).
 \label{eq:neck-budget}
\end{equation}
Each unit supplies a four-torus, its right-moving partners and eight
left-moving chiral bosons. Set $L=f^\perp/\Z f=II_{4,28}$ as in
\eqref{eq:line-leray}, $N=B^\perp\subset H^2(T,\Z)$, $M=L\oplus N$.
If $f=df'$ for $d>1$, Riemann--Roch makes $f'$ or $f-f'$ effective
and vertical, impossible with irreducible reduced fibers. Thus $f$ is primitive.
\begin{prop}\label{prop:neck}
In surface signature the primitive lattice is
\begin{equation}
 K_P^\perp\simeq U^{2g_C}\oplus
 \left(\{p\in M:p\cdot V=0\bmod m\}+\Z V/m\right).
 \label{eq:neck-neighbour}
\end{equation}
We choose integral $u,z$ on $S,T$ with $uf=zB=1$ and
$uC_S+zC_T=0$. A level-matched shift is
\begin{equation}
 V=(W,v)=\big([C_S-mu],\,mz-C_T\big),\qquad
 V^2=m^2(u^2+z^2)\in 2m^2\Z .
 \label{eq:neck-vector}
\end{equation}
\end{prop}
\begin{proof}
The square excludes $C_S=mw+bf$ for $X_5,X_8$. For $X_6$, $w$ would
give a degree-one class on the generic fiber, hence a section $s$ up
to fibers. Then $s^2=-3$ and $C_S=3s+b'f$ give $b'=4$, $C_Ss=-5$,
impossible for distinct irreducible curves. Thus $f^\perp$ pairs with
$C_S$ onto $\Z/m$ since $m$ is prime. Primitivity of $f,B$ and
$fC_S=m$ allow the stated normalization. Both $u^2$ and $z^2$ are odd by
characteristicity.

Remove tubular neighborhoods of $C$ and denote the common circle
boundary by $Y$. On both sides $H_1=0$ before excision. The map
$H_2(S)\to H_0(C)$ is intersection with $C_S$, onto since $|C_S^2|$
is square-free, and likewise for $T$. The pair sequences thus kill the
meridians in the exteriors. A pair of classes of equal intersection
degree glues by matching the punctures. Changing matching paths adds
circle bundles over loops in $C$, the rim tori. Moving a copy of $C$
across the neck changes the pair by $(C_S,-C_T)$. The pairing is the
sum on the two sides, so modulo rim tori the glued classes give
\begin{equation}
 \mathcal L=
 \frac{\{(x,y)\in H^2(S,\Z)\oplus H^2(T,\Z):xC_S=yC_T\}}
 {\Z(C_S,-C_T)} .
 \label{eq:neck-middle}
\end{equation}
More explicitly, the Mayer--Vietoris boundary map onto $H_1(Y)$
is surjective since the exteriors have zero $H_1$. Lift a basis of
$H_1(C)$ to $Y$ and cap each lift in both exteriors. The resulting
cycles pair with the rim tori by the unimodular intersection matrix on
$C$. Thus the tori span a primitive isotropic lattice $R$ of rank $2g_C$.
The displayed quotient is unimodular, being the orthogonal quotient
by a primitive null vector. Its map to $R^\perp/R$ is isometric and
has full rank by the Euler count, hence is onto. Lift a basis including
the canonical pair $(f+C_S,h_T)$ to $R^\perp$, taking $K_P$ as its
lift. The orthogonal complement is even by characteristicity and has
rank $4g_C$. The tori and their duals therefore split off $U^{2g_C}$.

On the primitive part set $t=xf=-yB$. The map
\begin{equation}
 (x,y)\longmapsto
 \left([x-\tfrac{t}{m}C_S],\,y+\tfrac{t}{m}C_T\right)
 \in M\otimes\Q .
 \label{eq:neck-projection}
\end{equation}
is isometric by matching degrees and opposite normal squares.
For $m\mid t$ take $t=0$. Adjusting $x$ by $f$ matches degrees exactly
when the pairing with $V$ vanishes modulo $m$. The pair $(u,-z)$ maps
to $-V/m$, giving \eqref{eq:neck-vector} on squaring.
\end{proof}

\subsubsection{The complementary current}
For $X_6,X_8$, $B=-K_T$. Exceptional differences and the transform of a line through
three blow-up points generate $E_6(-1),E_7(-1)$ of determinant $\kappa$.
The mark completes $-N$ to $E_8$ with center phase on the glue
\begin{equation}
 \frac{v}{m}=z-\frac Bm,\qquad
 \left(z-\frac Bm\right)\left(z_d-\frac d m B\right)
       =-\frac d m\pmod1,\qquad z_d B=d .
 \label{eq:center-phase}
\end{equation}
For $X_5$, contracting one component per singular conic gives a ruled basis
with $s_0^2=-n$, eleven exceptional classes and
$B=2h_T-K_T=2s_0+(n+4)h_T-\sum e_i$.
The roots $e_i-e_j,h_T-e_i-e_j$ generate $D_{11}(-1)$, which together
with $p=5h_T-2B$ of square $-20$ has index four in $N$ since $\det N=5$.
The $A_4$ completion of $-N$ is $D_{16}^+$ since $E_8^2$ cannot contain
an irreducible $D_{11}$ root system \cite{DongMason}. As $v+p=3(z+h_T-C_T)\in3N$,
the shift acts in the abelian direction. Adding $U$ identifies both
rank-sixteen choices up to isometry \eqref{eq:marking}. See
table~\ref{tab:line-family}.
\begin{table}[htbp]
\centering
\begin{tabular}{@{}lcccll@{}}
\toprule
$X$ & $m$ & $g_C$ & $C_S^2$ & extra marked lattice
 & current used to branch\\
\midrule
$X_{10}$ &2&0&$-4$&none&none\\
$X_5$ &3&2&$-1$&$D_{16}^+$& $A_{4,1}$\\
$X_6$ &3&1&$-3$&$E_8$& $A_{2,1}$\\
$X_8$ &2&1&$-2$&$E_8$& $A_{1,1}$\\
\bottomrule
\end{tabular}
\caption{Markings from the rational blowdown~\eqref{eq:line-neighbour}
and the three double curves. Each curve supplies $U^{2g_C}$ and the indicated
positive-definite completion.}
\label{tab:line-family}
\end{table}
By oddness of $u^2$ the height $-C_S^2$ gives \cite[eq.~(5.16)]{DOS}
\begin{equation}
 \ell_{\rm line}=\tfrac12(3m^2+C_S^2)\bmod m
                =W^2/2\bmod m .
 \label{eq:height-anomaly}
\end{equation}
The vertical and complementary anomalies cancel for $X_5,X_8$ by
\eqref{eq:neck-vector} and vanish separately for $X_6$. Reversing signs
for chiral momenta, completing $M$ to $\mathcal M$ with the mark and suppressing unchanged
$U$ factors gives
\begin{equation}
 \Theta_{\rm new}=
 \frac1m\sum_{a,b\bmod m}\sum_{p\in\mathcal M}
 e^{2\pi i b(p,V)/m}
 q^{\frac12|(p+aV/m)_L|^2}
 \bar q^{\frac12|(p+aV/m)_R|^2}.
 \label{eq:neck-theta}
\end{equation}
The sum over $b$ projects onto invariants and $a$ labels shifted sectors.
Integrality of $V^2/(2m^2)$ removes the $ab$ phase. The shift preserves
the mark. The extra theta series raises the vertical weight from $16$ to
$16+4g_C$, still $2g_C$ short of $16+6g_C$. The oscillator projection is essential.

\section{The four traces of the F-theory string}\label{app:line}
\subsection{The finite anomaly and the centralizer phases}
\label{sec:dihedral-anomaly}

In \eqref{eq:D8}, $CD$ reverses six coordinates in the third factor.
Its square is $-1\in\Spin(16)$, acting by $+1$ on the $D_8$ vacuum
module and $-1$ on the spinor coset of $E_8=D_8^+$. Thus
$u^2=z=(B_0,B_0,-1)$ on the currents. For $B_0,C$ (or $D$), $CD$
and $-1$, take shifts $v$ with four, two or three entries $1/2$, or
one entry $1$, respectively. Minimizing $(p+v)^2/2$ over $E_8$ gives
$1/2,1/4,3/8,1/2$. The first minimum has eight integral and eight
half-integral momenta, the second two integral momenta. Exchanging two
copies adds $8(2-1/2)/24=1/2$ \cite{EMS,Bischoff}, and the $B_0$
insertion on the double cover for $u$ adds $1/4$. The left-moving weights are
\[
\begin{array}{c|cccc}
g & a & b & z & u\\ \hline
 h_{\rm cur} & 1/2+1/4 & 1/2+1/4 & 3/2 & 1/2+1/4+3/8\\
 h_{\rm geom} & 1/4 & 1/4 & 1/2 & 3/8
\end{array}
\]
Each complex boson contributes $\theta(1-\theta)/2$ at twist $\theta$.
The bosons are nonchiral. For $a,b,u$ of orders $m=2,2,4$, the current
residues $m^2h_{\rm cur}\bmod m$ are $1,1,2$. Half the sum of squared
right-moving fermion weights gives the same residues. Each reflection
has two complex sign directions, and $u$ has weights $(1,-1,1,-1)$.

The spin lifts through $\mathrm{Sp}(2)$ reduce anomaly matching to
$H^4(BD_8,\Z)$. In the extension spectral sequence for $C_4\rtimes C_2$,
inversion gives orders $2,2,4$ in bidegrees $(4,0),(2,2),(0,4)$, bounding
the total order by 16. The two sign characters dual to $a,b$ have
independent $c_1^2$ on the reflections and zero $c_1^2$ on $C_4$.
On $C_4$ the complexified plane has $c_2$ equal to minus the square of
a degree-two generator, of order four. The restrictions detect all 16 classes.

\subsection{Fixed surfaces and cusp data}
\label{sec:reflection-counts}
The untwisted zero-mode traces of $z,u,u^{-1}$ give $(16+4+4)/8=3$.
At grade one $z$ gives $-8$ on the torus oscillators and each adjoint,
by summing $B_0$ phases or taking $120-128$ for $-1$. The rotations
exchange the first two factors. On the third, $CD$ has vector trace
$10-6=4$, hence antisymmetric trace $(4^2-16)/2=0$ and zero spinor
trace. This leaves $(16/8)(-8-24)=-64$.

The reflection ground multiplicities are $d_a=16\cdot2=32$ and
$d_b=1\cdot2=2$, including the permutation vacuum. In the centralizer
$\{1,g,z,zg\}$ of $g=a,b$, the spatial generator acts by
$e^{2\pi i L_0}=1$ after removing the gravitational phase. The unit shift
pairs to $\pm1/2$ with the third current doublet, so $z$ acts negatively.
The $B_0$ minimum and permutation vacuum contribute positive phases.
On tangent forms $z$ contributes $(-1)^p$ in degree $p$.

In the central double cover a reflection inverts the order-eight lift
of $u$, so $\epsilon(g,z)=\epsilon(g,zg)=-1$. The eigenvalues
$(1,1,(-1)^p,(-1)^p)$ retain the two even forms among the Dolbeault
multiplicities $(1,2,1)$. The normal half-twists shift fermion number
by one, giving $-2d_g$ per surface. Pairing the $a$ surfaces and counting
the two diagonals $y=x,x+k$ in the quotient gives
\begin{equation}
 [q]\,q^{4/3}\mathcal J^{(D)}=-64-2(32N_a+2N_b),\qquad
 \begin{array}{c|cc|r}
    D&N_a&N_b&[q]\,q^{4/3}\mathcal J^{(D)}\\ \hline
 18&16&1&-1092\\
 10&8&2&-584
 \end{array}
 \label{eq:two-reflections}
\end{equation}
A temporal translation exchanges the $a$ surfaces and preserves the
diagonal $b$ surface, giving $-64-4=-68$. In the spatially shifted
trace the sole reflection class with fixed surfaces is $\mathsf t b$,
with one surface and $d_b=2$. Thus
\begin{align}
 q^{4/3}T_{01}&=3-68q+O(q^2),&
 q^{4/3}T_{10}&=-4q+O(q^{3/2}).
 \label{eq:tw-poles}
\end{align}
The forms $e^{8-2j}v_0^j$ for $0\le j\le4$ span
$M_{16}(\Gamma_0(2))$, where $e=2E_2(2\tau)-E_2(\tau)$,
$v_0=E_4(2\tau)$. Under $S$ the pair becomes
$(E_2(\tau/2)/2-E_2(\tau),E_4(\tau/2)/16)$ in the respective
weights. Matching orders $0,1$ at infinity and $0,1/2,1$ at zero
for $\eta^{32}T_{01}$ gives determinant $-59049/1048576$ and
\[
 \eta^{32}T_{01}
 =\frac{-11e^8+59e^6v_0+204e^4v_0^2-1648e^2v_0^3+2368v_0^4}{324}
 =\mathcal B_\tau(16v_0),
\]
using $5e^2=E_4+4v_0$. At grade two the four traces give
$(147696+240+2\cdot199712)/2=273680$ after projection.
The opposite half-integral terms of $T_{10}$ and $T_{11}$ cancel.

\subsubsection{Dependence on discrete torsion}\label{app:sign-scan}
Fix the action \eqref{eq:D8} and the non-zero translation. The two
dihedral signs $\epsilon=\epsilon(a,z)=\epsilon(b,z)$ can each be
combined with a character of $D_8$ giving mixed signs
$\alpha=\epsilon(a,\mathsf t)$ and $\beta=\epsilon(b,\mathsf t)=\sigma_b$.
Changing $\epsilon$ exchanges even and odd tangent forms and hence
reverses the reflection contribution. The $a$ surfaces occur in pairs
for either $\alpha$. On each of the $b$ and $\mathsf t b$ surfaces
the translation acts trivially on cohomology, giving a factor
$(1+\beta)/2$. Thus the two grade-one coefficients in
\eqref{eq:two-reflections} become
\[
 -64+1028\epsilon,\qquad -64+\epsilon\bigl[512+4(1+\beta)\bigr].
\]
Of the eight sign choices, four give the parent value $-1092$.
Restoring translations then gives $-575$ for two and $-567$ for two.

\subsection{Hecke and Jacobi normalizations}\label{app:hecke}
We expand $\mathcal B_\tau(v)=\sum_{j=0}^4p_jE_4^{4-j}v^j$. With
\[
 (\mathsf T_2^{[w]}f)(\tau)
 =2^{w-1}f(2\tau)+\tfrac12 f(\tfrac\tau2)
 +\tfrac12 f(\tfrac{\tau+1}2),\qquad
 (p_0,\ldots,p_4)=\frac{(-176,119,474,-601,184)}{3\,240\,000},
\]
the three nontrivial bundles in \eqref{eq:line-halves} contribute
the trace from $\Gamma_0(2)$ to the full group. Thus
\begin{equation}
 \eta^{35}h^{X_{10}}_{1,0}
 =\tfrac12 F(\tau,0)+
 \sum_{j=0}^4 p_j E_4^{4-j}\,\mathsf T_2^{[4j]}(E_4^j).
 \label{eq:classical-hecke}
\end{equation}
Only the quotient-curve factor is transformed. In particular
$\mathsf T_2^{[0]}1=3/2$ and $16^j=2^{4j}$. Before specializing
$m$ the gauge average equals twice the index-lowering operator
$F|U_2^*$ of \cite[eq.~(5.6)]{JacAdjoint}. The factor two changes
the average over four backgrounds into the gauge projector.

\subsubsection{Jacobi conventions}\label{app:line-jacobi}
We set $y=e^{2\pi im}$, $A=\varphi_{0,1}(\tau,m)$ and
$B=-\varphi_{-2,1}(\tau,m)=2-y-y^{-1}+O(q)$.
With $F(\tau,0)=3+O(q)$, \cite[eq.~(6.18)]{SchTors} gives
\begin{align}
 12^6 F={}&3E_4(31E_4^3+113E_6^2)A^4
 +12E_6(115E_4^3+29E_6^2)A^3B\nonumber\\
 &+6E_4^2(125E_4^3+307E_6^2)A^2B^2
 +108E_4E_6(11E_4^3+5E_6^2)AB^3\nonumber\\
 &+(37E_4^6+355E_4^3 E_6^2+40E_6^4)B^4 .
 \label{eq:line-poly}
\end{align}
For the spatial specialization set $d=(E_4-e^2)/192$. Then
$q^{1/2}(A,B)(2\tau,\tau)=(e,-1)/\sqrt d$, hence
$q^2 F(2\tau,\tau)=-d^2(44e^4+29e^2 E_4-37 E_4^2)/9$.

\subsection{The current at enhanced symmetry}\label{app:enhanced}
At an enhanced point the half-translation is the half-turn of a continuous
current. On each four-torus we take two self-dual directions with integral
antisymmetric field $B$ and generic remaining directions. In momentum and
winding $(M,N)$ with norm $2M\cdot N$, we choose $B$ so that $M=(1+B)N$ gives
the orthogonal left-moving roots
\begin{equation}
 \alpha_1=((1,-1),(1,0)),\qquad
 \alpha_2=((1,1),(0,1))
 \label{eq:line-roots}
\end{equation}
Their sum has even $M$ and $N=(1,1)$, so the half-turn acts by $(-1)^{M_1+M_2}$.
We rotate each $\mathrm{SU}(2)_1$ Cartan to the axis fixed by inversion,
a phased sum of opposite root currents. The central half-turn is unchanged.
Summing all four rotated currents gives exchange invariance and level eight.

Conjugating inversion to a shift $\alpha/4$ gives charges
$\Z+1/2$ on one circle. They pair to integral total charge.
On a permutation cycle the covering circle carries the product
twist. Thus the total charge is integral in every sector.
The flavor anomaly and modular covariance make the numerator
a weak Jacobi form of weight 16 and index four. A difference
vanishing through grade one is proportional to
$\Delta^2\varphi_{-2,1}^4$ by weight. It suffices to measure
$[q^2y^4]$ in addition.

With $Y_j=y^j+y^{-j}$, the four Cartans acquire two odd roots
each. The $z$ insertion weighs $16/8=2$ and the order-four
insertions exchange copies. In the $a$ twist the two inverted
axes replace 4 by $2+Y_1$. The $b$ vacua are neutral. Including
$\eta^{32}$ gives
\[
 [q]\Phi=-64+8(2-Y_2)-256(2+Y_1)-4-32\cdot3
     =-660-256Y_1-8Y_2 .
\]
At grade two the $z$ insertion gives $2\binom42=12$ at charge
four. Each order-four insertion preserves two pairs of exchanged
axes with negative sign, together giving $-2$. In the $b$ twist,
exciting both joined axes costs $1/2$ each and gives $-4$.
The costs $(Q^2-1/4)/4$ on an inverted axis and $Q^2/4$
on an untwisted one with even $Q$ halve on doubled cycles.
With the vacuum weights of appendix~\ref{sec:dihedral-anomaly}, $a,z,u$ thus carry
at most $3,2,3$ units. This gives $[q^2y^4]\Phi=6$. Together with
$[q^0]\Phi=3$ and the first grade it proves $\Phi=F$ directly from
\eqref{eq:line-poly}, independently of the half-period argument.

\subsubsection{The surviving current}
The projected vacuum is neutral. Together with the scalar specialization
and $[qy]$ this determines \eqref{eq:line-gauged} by \eqref{eq:root}.
In fact the ambiguity in \eqref{eq:half-kernel} would contribute
$2C\Delta E_6\varphi_{-2,1}(\tau,m)$ after projection.
For a separate check we take a difference root on two planes in
directions $8,\ldots,15$ of the third $\Spin(16)$. The reflections
are neutral there. In \eqref{eq:D8} the $z$ insertion distinguishes
24 integral from 32 spinorial roots of charge one. For the
order-four elements six opposite pairs cancel and the spinor
trace vanishes. Thus $[qy]F_{\rm g}=2(24-32)=-16$ and the
coefficient of $\Delta E_6\varphi_{-2,1}$ is $-16-3\cdot56=-184$.

\subsubsection{Genus-zero check}
In \eqref{eq:line-GV}, \cite[tables~4--7]{SchTors} gives
$[q](G_+,G_-)=(-568,-512)$ and $b_0=-4$. Each ruling of the exceptional
quadric is parametrized by $\PP^1$ and contributes $-2$. The compact
shift is $512-4=508$. Removing one oscillator gives $-568-4-3=-575$
and then $71690+199696+572-3=271955$ (see \texttt{data/line.csv}).

\subsubsection{A comparison before charge projection}
We also computed $n^{(0)}_{a,b,1}$ from the toric data of
\cite[eqs.~(6.1)--(6.3)]{SchTors} by the period method of
\cite[sec.~4]{HKTY}. Write $W(z,\rho)$ for the
Frobenius series with the factor $z^\rho$ and the degree-zero
gamma factors removed. Set $T_i=\partial_{\rho_i}\log W|_{\rho=0}$
and $B=\tfrac12\sum_{i,j}\kappa_{3ij}\partial_{\rho_i}\partial_{\rho_j}
\log W|_{\rho=0}$, with $\kappa_{3ij}$ the triple intersections.
Since the third flat coordinate is $z_3e^{T_3}$, the base derivative of
the instanton prepotential gives the triangular system
\[
 [z_3]B=\sum_{a,b\ge0} n^{(0)}_{a,b,1}\,z_1^az_2^b
       \left.\exp(aT_1+bT_2+T_3)\right|_{z_3=0}.
\]
Solving it uses neither a Jacobi ansatz nor the decantic series.
For $0\le a\le36$, $0\le b\le24$, all 925 entries, including 220
non-zero ones, agree with $N(a-b,3b-2a)$ in \eqref{eq:charge-transfer}.
This includes table~3 of \cite{SchTors} and gives, for example,
$n^{(0)}_{36,24,1}=50449867099160843695$.
The exact calculation is in \texttt{checks/mirror.py}.

For higher genera at base degree one, set $u_\lambda=2-v-v^{-1}$.
The common factor $-u_\lambda/\varphi_{-2,1}(\tau,\lambda)$ multiplies
each $G_\pm$ by $\prod_{k\ge1}(1+u_\lambda q^k/(1-q^k)^2)^{-2}$.
The coefficient of $u_\lambda^g$ counts genus $g$. At fiber degree
two this gives $71690+1118u_\lambda+9u_\lambda^2$ and
$71680+1024u_\lambda$, respectively, as in \cite[tables~8 and~9]{SchTors}.

\section{The quintic action and Wilson junction}
\label{app:quintic-index}
\subsection{The two lifts}\label{app:order-four}
For the action of section~\ref{sec:quintic-compact}, the five right-moving
coordinates have weights $(0,1,-1,2,-2)$ on both cyclic subgroups,
including the sign on the four-cycle. The $\mathrm{Sp}(4)$ spin lift
has plane weights $(1^4,2^4)$ on $C_5$ and $(0^2,1^4,2^2)$ on $C_4$.
Half the sums of squares give
\begin{equation}
\begin{array}{c|cc|c}
 &\SU(5)_{1,R}&16\ \text{real fermions}&\text{total}\\ \hline
 C_5&5&10&15\\
 C_4&5&6&11
\end{array}
\label{eq:right-anomaly5}
\end{equation}
For the reference permutation of $E_8^5$ the cycle weight
$(8/24)(m-1/m)$ \cite{EMS,Bischoff} gives zero after multiplication by
$m^2$ modulo $m=4,5$. The dilation shift $(2,1,1,0^5)/4$ conjugates
away on the four-cycle since its fourth power is trivial. Its fixed-factor
residue $6/2=3\bmod4$ matches $11\bmod4$. Transfer detects the anomaly
on $C_5,C_4$. We take trivial discrete torsion.

\subsubsection{Spinor glue}
A unit coordinate shift $z_i$ acts in $D_8^+$ by minus one on the spinor
and one on the vacuum module. Set $K=\{\prod z_i^{a_i}:\sum a_i=0\bmod2\}
\simeq C_2^4$. For a partition $\mathcal P$, $K_{\mathcal P}$ imposes
even parity in each part. Spatial twists add an even number of vector
cosets per part, and temporal projection equates its spinor bits. The
shifts have even norms and integral pairings, preserving the temporal
character. A part of size $m$ thus gives the integral or half-integral
vectors of even sum, namely $D_{8m}^+$.

\subsubsection{A common group}
We use one quartet of coordinates in the first factor and two in each remaining
factor. The cocharacters for the shifts by $w_i/5$ are, in order,
\begin{equation}
 w_{\rm a}=(1,-1,2,-2),\qquad
 w_{\rm b}=(1,-1,2,2).
 \label{eq:quartet5}
\end{equation}
Only $w_{\mathrm a}$ is used in the first factor. Each cocharacter has norm
ten. The element $\gamma$ acts by the geometric five-cycle with its right-moving action,
trivially on left-moving currents. The element $\rho_4$ dilates by two and
permutes the four complex fermions of a quartet so that $w_{\mathrm a}\mapsto2w_{\mathrm a}\bmod5$.
For $w_{\mathrm b}$ this action is conjugated by charge conjugation of the
last fermion. The plane weights $0,1,2,-1$ up to signs have even sum, giving
an order-four spin lift. Thus
\begin{equation}
 \mathcal G=K\times\left[
       \left(\langle\gamma\rangle\times C_5^9\right)
                    \rtimes\langle\rho_4\rangle\right],
 \qquad \rho_4 g\rho_4^{-1}=g^2\quad(g\in C_5^{10}).
 \label{eq:common-group}
\end{equation}
On $C_5^{10}$ the nine shifts are orthogonal with half-square five
and $\gamma$ acts separately. Diagonalizing $\rho_4$ on $K\times C_4$
fixes the central $z_i$ and gives $9(1+4+1)/2=27\equiv11\bmod4$.
Order-two cocharacters are twice integral coordinate vectors, with
even half-squares and mixed pairings. This proves cancellation by
transfer. The $K$ phase extends by direct product. Dilation scales
alternating forms on $C_5^{10}$ by four, leaving only zero invariant,
and coprime orders exclude a mixed phase.

For each row of \eqref{eq:fourpairs}, we partition the factors consecutively and activate the first $b$ available quartets in each part. We denote their union by $I$ and set $w=\sum_{i\in I}w_i$. The element $g_I$ is the product of $\gamma$ and the shifts. The subgroups are
\begin{equation}
 H_{\mathcal P,I}=K_{\mathcal P}\times
                    \langle g_I,\rho_4\rangle
            \ \simeq\ K_{\mathcal P}\times F .
 \label{eq:HPI}
\end{equation}
Representing each involution shift by $5e_1$ gives integral
pairings with $w/5$. No order-two character can change the
order-five lift.

\subsection{The junction projector and its constituent traces}
For $\Lambda=\bigoplus_i D_{8m_i}^+$ we define
\begin{equation}
 T=\sum_{p\in\Lambda}q^{p^2/2}\zeta^{(p,w)},\qquad
 S=\sum_{p\in\Lambda+w/5}q^{p^2/2}.
 \label{eq:pairtheta}
\end{equation}
Dilation relates the four nontrivial temporal translations.
Their total in the normalization of \eqref{eq:vac5} and its
modular transform are
\begin{equation}
 \one_{\mu=0}\frac{5T}{\eta^{40}\eta(5\tau)^3},
 \qquad \frac{25S}{\eta^{40}\eta(\tau/5)^3}.
 \label{eq:pairtrace}
\end{equation}
Poisson summation shifts the lattice, the eta factors give
$5^{3/2}$, and branching the vacuum gives $1/\sqrt5$.
Five temporal images project onto the allowed exponents.
With $A(q)=\prod_{l\ge1}(1-q^l)$ this yields
\begin{align}
 h[\mathbf m,\mathbf b]_\mu[j]
 &=5\,\one_{\mu=0}[q^j]\,
       \frac{T}{A(q)^{40}A(q^5)^3}\nonumber\\
 &\quad+125\,[q^{j+\delta_\mu}]
       \frac{q^{3/5}S}{A(q)^{40}A(q^{1/5})^3}.
 \label{eq:projrule5}
\end{align}
Here $3/5=55/24-40/24-3/120$. In each block $2p$ has entries of one parity and sum divisible by four. We count norms by $(p,w)\bmod5$, using $(10p+2w)^2/200$ in the shifted sum. For one $D_8^+$ block and $u=q^{1/5}$,
\begin{equation}
\begin{array}{c|rr|l}
 b &[q]T &[q^2]T&S\bmod u^8\\ \hline
 1&15&-65&u+u^2+12u^3+33u^4+45u^5+92u^6+136u^7\\
 2&-10&35&5u^2+10u^3+25u^4+50u^5+100u^6+130u^7
\end{array}
\label{eq:quartettest}
\end{equation}
Repeating $w_{\rm a}$ would change $-10$ to $15$. For
$(m,b)=(5,8)$, $T=1-40q+740q^2+\cdots$ and $S=u^8+O(u^9)$.
Only the vacuum pole remains. Table~\ref{tab:fourpairs} gives
the complete signed calculation.
\begin{table}[t]
\centering\small
\begin{tabular}{@{}crrrrr@{}}
\toprule
Row&$\og{1}{0}{1}$&$\og{1}{0}{2}$&
 $\og{1}{1}{1}$&$\og{1}{2}{1}$&$\og{1}{2}{2}$\\ \midrule
$1+$&3900&660450&3875&125&5399875\\
$1-$&6125&1665125&13125&2250&10959500\\
$2+$&575&40675&125&0&590750\\
$2-$&75&$-325$&0&0&78125\\
$3+$&2400&509750&3375&125&3738375\\
$3-$&2725&741325&7125&1250&4766500\\
$4+$&4995&2013495&27625&4000&10413250\\
$4-$&3745&759745&6125&750&5588000\\ \midrule
$\mathcal R$&0&0&0&0&31375\\
Sum& $-800$&58500&8625&0&$-1218500$\\
\bottomrule
\end{tabular}
\caption{Five-cycle calculation for the quintic. Rows $1$--$4$ follow the four differences in \eqref{eq:fourpairs}, and $\mathcal R$ denotes $h[5,8]$. Every term has $\og{1}{0}{0}=5$ and
$\og{1}{1}{0}=\og{1}{2}{0}=0$. The last column is non-polar
and is omitted from the modular matching.}
\label{tab:fourpairs}
\end{table}

\subsubsection{The sign at the crossing}\label{sec:sign-projector}
For the negative terms of \eqref{eq:cosetw} use an auxiliary copy of
the following $F$ representation on each loop.
On $e_a^s$, $a\in\mathbb F_5^\times$, $s=0,1$, a translation $j$
acts by $e^{2\pi i asj/5}$ and a dilation $d$ sends $a$ to $a/d$.
Project onto the sixteen pairs with $s=s'=1$ and the eight mixed
pairs with equal $a$. This commutes with diagonal $F$. Each nontrivial
character of the translation pair occurs once, giving trace
$25\,\mathbf 1_{(j,k)=(0,0)}-1$.
Dilations have no fixed label, and only nontrivial translation pairs survive
the right-moving zero modes. Tensor this projector with the common-coset
projector in each negative summand, and retain the positive summands
unchanged. Projection onto matching summands on the two lines then gives
one Hermitian idempotent with the required protected trace.

The auxiliary rank 24 is minimal for a projector giving $-1$ on each
non-zero translation pair. Indeed, averaging the trace of a rank-$r$
orthogonal projector $P$ against both translations gives
$(r-24)/25=\operatorname{Tr}(P\Pi)\ge0$, where $\Pi$ projects onto
the invariant vectors for the two translations. This argument concerns a
Wilson insertion. It assigns no negative multiplicities to Hilbert spaces.

\subsubsection{Counting signed combinations}
\label{sec:junction-count}
For each ordered composition $\mathbf m=(m_1,\ldots,m_d)$ of five,
activate the first $b_i$ quartets of block $i$, with
$0\le b_i\le 2m_i-\one_{i=1}$ and $\mathbf b\ne0$. This gives
$\sum_{\mathbf m}\bigl[2m_1\prod_{i>1}(2m_i+1)-1\bigr]=942$.
The polar vector $(h_0[0],h_0[1],h_0[2]\,;\,h_1[0],h_1[1]\,;\,h_2[0],h_2[1])$
in \eqref{eq:projrule5} needs $T$ through $q^2$ and $S$ through
$u^7$. For each block enumerate $x_i=2p_i$ of common parity with
$\sum x_i\equiv0\bmod4$. Truncate $\sum x_i^2$ at 16 for $T$,
retaining $(x,w)\bmod10$, and $\sum(5x_i+2w_i)^2$ at 280 for $S$.
Beyond the poles, $A$ and $B$ agree in all three branches through grade
15, including $A_2[2]=B_2[2]=-734375$.

Identifying equal polar vectors gives 181 choices. With the reference
$h[5,8]$ fixed, we denote the set of the other polar vectors by $V$.
The required correction is
$D=(0,-800,58500\,;\,0,8625\,;\,0,0)$. For $r$ terms of each sign
we define
\[
 n_r(x)=\#\{S\subset V: |S|=r,\ \sum_{v\in S} v=x\},\qquad
 N_r=\sum_x n_r(x)n_r(x+D).
\]
Counting unordered subsets gives $(N_1,N_2,N_3,N_4)=(0,0,0,219)$,
with $\binom{180}{4}=42\,296\,805$ subsets per sign at $r=4$.
Cancellation would imply a shorter solution. Fixing differences two and
three in \eqref{eq:fourpairs} gives the two solutions in \eqref{eq:alternative}.

Choose the lexicographically first digit strings $(\mathbf m,\mathbf b)$
per vector. On $(g_I,1)$ the coset count is $2^{d-1}5^9$ for active set
$I$ and zero otherwise, since $\langle g_I\rangle$ is normal and
$|K_{\mathcal P}|=2^{5-d}$. These probes distinguish all 219 signed
functions before quotienting by parent automorphisms. All give the same
projected trace in three sectors through grade 15
(\texttt{checks/junctions\_and\_currents.py}).

Write $(a,b,c,d)$ for the correction to the neutral grades one and two
and to grade one in residues one and two. Allowing arbitrary integer
linear combinations of differences of elements of $V$ gives exactly
\begin{equation}
 5\mid a,\qquad b\equiv a\pmod{50},\qquad 125\mid c,\quad 125\mid d .
 \label{eq:polar-lattice}
\end{equation}
Matching ordered block sizes in each difference strengthens $5\mid a$
to $25\mid a$. For $t=5,25$, respectively, the rows
$(a/t,(b-a)/50,c/125,d/125)$ from \eqref{eq:projrule5} are integral
with non-zero Hermite rows forming the identity (\texttt{checks/controls.py}).
These lattices allow repetitions. Of the 219 subset solutions, 24 admit
matching block sizes when all representatives are allowed. At
$(a,b,d)=(-800,58500,0)$ disjoint subsets realize 428 values of $c$,
251 with matching blocks, including 44 positive multiples of three
(section~\ref{sec:junction-ambiguity}). Each constituent has vacuum
coefficient five and neutral grade one at least $-25$, excluding
$-800$ for a positive sum with the same vacuum.

\subsection{Divisibility from the Fermat quintic}
\label{sec:five-orbits}
Independently of modularity,
\begin{equation}
 \mu\ne0\ \Longrightarrow\ 125\mid\og{1}{\mu}{j},
 \qquad 5\nmid Q\ \Longrightarrow\ 125\mid\PT(Q,n).
 \label{eq:125charges}
\end{equation}
We deform to the Fermat member. The order-625 group
$\mathcal S=D\rtimes\langle\rho\rangle$ uses the shift of
\eqref{eq:heis5} and
$D=\{a\in\mathbb F_5^5:\sum a_i=0\}/\langle\one\rangle$
acting by fifth roots. Elements outside $D$ act freely by the
eigenpoint test. Within $D$ all-distinct weights give six free
lines. At least $6\cdot6-\binom62=21$ of the 31 planes contain
a free line. The remaining ten are $B_{ij}=\{a_i=a_j\}$.
Choose diagonal lifts with $a_i=a_j=0$. The only repeated character
is on the $(i,j)$ plane, and the other coordinate points lie off the
quintic. Thus the common fixed locus consists of five points on the
coordinate line. A general invariant hyperplane $x_i+\lambda x_j=0$
misses them all. Every stabilizer there is proper, so every orbit has
length five or 25.

A cycle invariant under a free cyclic subgroup has degree divisible by
five by descent of the hyperplane bundle. For $B_{ij}$ remove multiples
of the plane quintic base curve and intersect the residual cycle with
a general member of the family. Multiplicities are constant on each
orbit. Thus a stable pair with $5\nmid Q$ has stabilizer of order at
most five. Each orbit contributes a multiple of 125 to the invariant
weighted Euler integral \cite{Behrend,PTpairs}.

A pure sheaf $F$ of class $H$ has integral support and is stable by
primitivity and Picard rank one. By \eqref{eq:charge} and \eqref{eq:mu},
$P_F(k)-P_F(k-1)\equiv-\mu\bmod5$. For $\mu\ne0$ choose $k$ large
with $5\nmid P_F(k)$. A free cyclic stabilizer would give descent of
$F(k)$ after rescaling the generator, contradicting this choice.

Suppose $B_{ij}$ fixes $[F]$. Its diagonal lifts linearize $\cO(1)$.
Simplicity makes the cocycle of chosen isomorphisms $g^*F\simeq F$
scalar. Taking determinants on $H^0(F(k))$ makes its $P_F(k)$-th
power a coboundary. Since $H^2(B_{ij},\C^\times)\simeq\Z/5$, the
class vanishes and $F$ linearizes.

By purity the general hyperplane above cuts out an equivariant sheaf
of Euler characteristic $P_F(k)-P_F(k-1)$. Filter by the nilradical
and normalize the reduced components. Point corrections and moving
components occur in orbits divisible by five. On an invariant normalization
the effective group has order five or 25, with every orbit of size
divisible by five. Riemann--Hurwitz therefore gives $5\mid 2g-2$,
including the ramification sum. A linearized determinant has a rational
eigensection by character projection, so its divisor also has degree
divisible by five. Riemann--Roch contradicts the first difference.
The same orbit count proves \eqref{eq:125charges}.

\subsection{The lattice of marked characters}
\label{sec:transfer}
We take $m$ even and $\ell$ a vector of 32 odd entries satisfying
\begin{equation}
 \ell_1=\cdots=\ell_5=1,\qquad
 \sum_i\ell_i=0\bmod4,\qquad N=\ell^2/m^2\in2\Z .
 \label{eq:code}
\end{equation}
We define the lattice and its theta function by
\begin{align}
 \Lambda_\ell&=\{u\in\Z^{32}:u\cdot\ell=0\bmod m\}
                  +\Z\,\ell/m,\nonumber\\
 T_\ell&=\sum_{x\in\Lambda_\ell} q^{x^2/2}
        \exp\left(2\pi i\sum_{i=1}^{5}z_ix_i\right),\qquad \sum_i z_i=0 .
 \label{eq:neighbor}
\end{align}
The kernel in \eqref{eq:neighbor} is even of index $m$. Adjoining $\ell/m$ gives an even integral extension of order $m$, hence a
unimodular lattice. Differences of the first five coordinate vectors
give the marked $A_4$. The theta series has weight 16. With
the five rows and coefficients of table~\ref{tab:transfers} we obtain
\begin{equation}
 \cW_{X_5}=\sum_{i=1}^5(u_i j_{\rm mod}+v_i)\,T_{\ell_i}/\Delta^4.
 \label{eq:transfer}
\end{equation}
\begin{table}[!htbp]
\centering\small
\begin{tabular}{@{}crrrrrrrrr@{}}
\toprule
$m$ & $(a,b,c)$ & $N$ & $u_i$ & $v_i$ & $P_1$ & $T_1$ & $T_2$ & $V_1$ & $V_2$\\
\midrule
2 & $(32,0,0)$ &8&0&830&1984&120&64960&6&9080\\
8 & $(22,9,1)$ &2&$-28$&$-1147$&574&40&27600&4&3100\\
8 & $(16,10,6)$&4&88&$-1406$&480&28&28576&4&3992\\
8 & $(14,13,5)$&4&$-54$&$-1093$&490&24&31216&4&4868\\
8 & $(10,19,3)$&4&$-1$&$-893$&574&18&39040&4&7148\\
\bottomrule
\end{tabular}
\caption{The vector $\ell$ has $a$ entries 1, $b$ entries 3 and $c$ entries
$-5$. For the unmultiplied theta function $P_1$ counts roots and $T_d,V_d$
count norm-$2d$ vectors of charges one along $\alpha$ and two along $v$,
respectively. The scalar counts at $d=2$ are $575424,270864,250560,252720,270864$
in table order.}
\label{tab:transfers}
\end{table}

To verify this identity we multiply by $\Delta^5$. The seven coefficients
\eqref{eq:seven} of $\sum_i(u_iE_4^3+v_i\Delta)T_{\ell_i}$ then read $(5,-975,174550,30,10830,20,-4300)$,
exactly those of the quintic. Uniqueness in appendix~\ref{app:unary} proves
the identity.

\subsection{The index at two}
\label{sec:quintic-parity}
We consider the ten columns of measurements obtained from $E_4^3T_{\ell_i}$
and $\Delta T_{\ell_i}$. The last five rows are even, and the gcd of the
maximal minors is $32=2^5$. Thus the image is precisely $\mathbb Z^2\oplus(2\mathbb Z)^5$.
To see which polar vectors occur, we order their entries as $(\Omega_{1,0}[0],\allowbreak\Omega_{1,0}[1],\allowbreak\Omega_{1,0}[2],\allowbreak\Omega_{1,1}[0],\allowbreak\Omega_{1,1}[1],\allowbreak\Omega_{1,2}[0],\allowbreak\Omega_{1,2}[1])$.
 The first two shells of \eqref{eq:glue} take these to $(p_0,p_1,p_2,T_1,T_2,V_1,V_2)$ by the matrix
\begin{equation}
 \begin{pmatrix}
 1&0&0&0&0&0&0\\
 -35&1&0&10&0&20&0\\
 360&-35&1&-490&10&-1050&20\\
 6&0&0&2&0&6&0\\
 -324&6&0&-92&2&-322&6\\
 4&0&0&0&0&2&0\\
 -220&4&0&10&0&-102&2
 \end{pmatrix}.
 \label{eq:qpolar}
\end{equation}
It has determinant of absolute value 16. The last four rows
are even. In the third row only the second and third entries
are odd, which gives \eqref{eq:qparity}. The index is the gcd of
the absolute values of the $120=\binom{10}{7}$ maximal minors of the
ten columns obtained from the shell counts in table~\ref{tab:transfers}.
The program \texttt{checks/marked.py} computes these minors and their gcd.

\section{Finite projections and the interface trace}
\label{app:cyclic}\label{app:comparisons}

\subsection{Sign and permutation sectors}
For sections~\ref{sec:X6} and~\ref{sec:X8}, set $A=\prod_{n\ge1}(1-q^n)$,
$z_0=e_1e_2e_3$ and let $\alpha$ be the first simple root of the mark. We use
\begin{align}
 B_{ab}&=\sum_{p\in\Lambda}q^{(p+a\lambda/6)^2/2}
             e^{2\pi i b(p,\lambda)/6}y^{(\alpha,p)},\label{eq:Bshift}\\
 U&=4A^4\prod_{n\ge1}(1+q^n)^{-4},\qquad
 T_\pm=-16q^{1/4}A^4\prod_{n\ge1}(1\mp q^{n-1/2})^{-4}.
 \label{eq:TG}
\end{align}
For $a,b\in\mathbb F_2^3$, the local sign pairs $00,01,10,11$ contribute
$0,U,T_+,T_-$. Multiply the three factors by
$B_{3|a|,3|b|}(-1)^{a^tDb}$, using Hamming weights and cyclic indices.
The $\omega$-invariant choice
\begin{equation}
 D_{ii}=(\lambda^2+2)/4,\qquad
 D_{i,i+1}=0,\qquad D_{i+1,i}=1\pmod2
 \label{eq:DG}
\end{equation}
reproduces the $T$ phase $i^{|a|}e^{\pi i|a|^2\lambda^2/4}=(-1)^{a^tDa}$
and the $S$ phase $(-1)^{a\cdot b+|a||b|}=(-1)^{a^t(D+D^t)b}$.
Let $\Pi$ retain integral powers and $f=(-1)^{(\lambda^2+2)/4}$.
Three equal local pairs give $E$ and exactly two equal give $M$ in
\eqref{eq:cyc3},
\begin{align}
 E &=\Pi\left(U^3 B_{03}+2T_+^3 B_{30}\right),\nonumber\\
 M &= -6\Pi\left(T_+U^2 B_{30}
             +T_+^2 U B_{03}+f T_+^2T_- B_{33}\right).
 \label{eq:EMcyc}
\end{align}
The three $M$ terms represent $(e_1,e_2e_3),(e_2e_3,e_1),(z_0,e_1)$,
each with three cyclic images and two temporal choices. All-distinct
pairs have integral shifts but half-integral $UT_+T_-$. A non-zero
translation pair must match every inversion pair for a common fixed point,
leaving $E$ intact and halving $M$ after averaging.

\subsubsection{Cyclic centralizers}
Outside $H$ the four centralizers are conjugate to
$\langle z_0\omega\rangle\simeq C_6$, with angles $\theta=(1,-1,3)/6$,
shift $\lambda/6$ and $\prod_i(4\sin^2\pi\theta_i)^2=16$ fixed points.
Order-three pairs have right-moving zero modes and order-two pairs occur above.
The generating pairs of spatial orders $1,6,3,2$ give
\begin{equation}
 C=\Pi\big(2I_{01}+12I_{10}+6I_{23}+4I_{32}\big).
 \label{eq:Ccyclic}
\end{equation}
The multiplicities include inversion, so we average a fundamental weight
with its negative. For $\zeta=e^{2\pi i/3}$ set
$P(t)=\prod_{n\ge1}(1+q^{nt})^{-4}$ and
$R(t)=\prod_{n\ge1}(1-q^{(2n-1)t})^{-4}$. Then
\begin{equation}
\begin{aligned}
 I_{01}&=4A^{12} B_{01}P(3),&
 I_{10}&=-16q^{19/36}A^{12}B_{10}R(1/6),\\
 I_{23}&=4q^{4/9}A^{12}B_{23}P(1/3),&
 I_{32}&=-16\zeta^2q^{3/4}A^{12}B_{32}R(3/2).
\end{aligned}
\label{eq:fourc}
\end{equation}
Indeed, for $\varphi=\varphi_{-2,1}$ the transformed fixed-point expression is
\begin{equation}
 16 B_{ab}\exp\left(2\pi i\,ab\,\frac{\lambda^2}{72}\right)
 \prod_{i=1}^{3}
 \frac{-q^{-a^2\theta_i^2}\exp(-2\pi i ab\theta_i^2)}
      {\varphi(\tau,(a\tau+b)\theta_i)} .
 \label{eq:geomC}
\end{equation}
Completing the square leaves index $(\lambda^2-22)/72\in\frac16\Z$.
At $(3,2)$ all spatial arguments reduce to $\tau/2$, with temporal phases
$1,\zeta,\zeta^{-1}$, giving $-\zeta^2$ on unshifted momentum.

\subsection{Branching the two projections}
For \eqref{eq:NIE} the $E,M,4C$ rows include multiplicities before
translation and division by 24. The first two columns use $y=1$.
\begin{equation}
\begin{array}{c|rrrr}
 & [1] & [q]& [qy]& [q^2y]\\ \hline
 U^3B_{03} &64&2560&0&-24576\\
 2T_+^3B_{30}&0&0&0&-131072\\ \hline
 -6T_+U^2B_{30}&0&0&0&2359296\\
 -6T_+^2UB_{03}&0&-49152&0&0\\
 -6fT_+^2T_-B_{33}&0&0&0&-393216\\ \hline
 8 I_{01}&32&3584&192&-4224\\
 48 I_{10}&0&0&0&-102912\\
 24 I_{23}&0&0&0&-1920\\
 16 I_{32}&0&0&0&512\\ \hline
 F_{\rm cyc}&4&-768&8&29952
\end{array}
\label{eq:6table}
\end{equation}
In each $D$ block set $t_i=2\lambda_i$, $2p_i=2m_i+\epsilon_i$
and check parity against the eight glue words. Each coordinate contributes $(12m_i+6\epsilon_i+at_i)^2/288$
to the exponent and $b(2m_i+\epsilon_i)t_i$ to the power of $e^{2\pi i/24}$.
Charge one requires $m_1-m_2=1$. In \eqref{eq:D812} the four $I$ entries
in the last column become $22656,-121344,-7296,-2560$ with unchanged sum.
Write $(a,p,x,y')$ for the final row after the Arf sign. In the
neutral $A_2$ sector two roots carry charge one and no vector has norm
four. Thus
\begin{align}
 \og{1}{0}{0}&=a=-4,&
 2\og{1}{1}{0}&=x-2a=0,\nonumber\\
 \og{1}{0}{1}&=p+39a=612,&
 2\og{1}{1}{1}&=y'-2(\og{1}{0}{1}-45a)=-31536 .
 \label{eq:6solve}
\end{align}
For the octic the corresponding rows are
\begin{equation}
\begin{array}{c|rrrr}
 & [1] & [q]& [qy]& [q^2y]\\ \hline
 (D(\lambda)+M(\lambda))/24&4&-2040&-48&120512\\
 D(\lambda')/24&4&-88&48&-2496\\ \hline
 F_8^{\rm cyc}&4&-1064&0&59008
\end{array}
\label{eq:8table}
\end{equation}
The opposite charge-one terms cancel. The Arf sign and $A_1$ branching give
\begin{equation}
 \og{1}{0}{0}=-4,\quad\og{1}{0}{1}=1064-4(46-2)=888,\quad
 \og{1}{1}{0}=0,\quad\og{1}{1}{1}=-59008 .
 \label{eq:8solve}
\end{equation}

\subsection{Simultaneous lifts and the interface}
\label{app:common}\label{app:interface-count}
On $\Lambda_{\rm II}$ the normal four-group of $K$ acts trivially
and $\omega$ shifts by $-\lambda/3$ from \eqref{eq:shift8}.
Gauging $K$ gives $\mathcal B$ with the first three $D_8$ coordinates marked.
For glue words $(v,0,s)$ and zero, respectively, take
\begin{align}
 2\rho&=(0^3,-2,0^2,(-2)^2\,;\,0^{12}\,;\,
 1^6,(-1)^3,(-3)^2,3),\nonumber\\
 \sigma&=(1^3,0^2,(-1)^3\,;\,0^{12}\,;\,
 0^6,(-1)^5,1).
\end{align}
The half-shifts in \eqref{eq:fourinvol} are independent. The geometric
actions distinguish $Z,T$, and mixed parities or half-integrality
exclude $\rho,\sigma-\rho-\delta$ and their sum from $2\Lambda_{\rm II}$.
\begin{equation}
 \operatorname{Gram}(\lambda,\delta,\rho,\sigma)=
 \begin{pmatrix}
 94&-20&-20&-22\\
 -20&12&4&4\\
 -20&4&12&8\\
 -22&4&8&12
 \end{pmatrix}.
 \label{eq:gram4}
\end{equation}
Hence the additional half-norms and all mixed pairings are even.
The order-three character is unchanged, so \eqref{eq:G3} applies simultaneously.

Changing the diagonal of $D$ multiplies the even-sign phase by $(-1)^{a\cdot b}$.
The invariant alternating form $(-1)^{|a||b|+a\cdot b}$ on $H$ compensates
this change. It affects only the vanishing all-distinct case and is trivial
on cyclic subgroups. With zero mixed torsion the common $K$ quotient gives
the sextic result
\begin{equation}
 \tfrac12\big[(4,-1664,32,77312)+(4,128,-16,-17408)\big]
       =(4,-768,8,29952).
 \label{eq:shared6}
\end{equation}

\subsubsection{The shared subspace}
We average spatial holonomies in $K$ and the sixteen temporal insertions
$H_6\times H_8=\langle ZR,TW\rangle\times\langle Z,T\rangle$.
For exponents $(a,d,r,w)$ of $(Z,T,R,W)$ set
\begin{equation}
 \lambda_{drw}=\lambda+3\big((d-w)\delta+(r-w)\rho+w\sigma\big).
 \label{eq:interface-word}
\end{equation}
Only $a=1$ survives. Even signs on both cycles require three distinct
pairs to avoid zero modes and hence vanish under $\Pi$. The order-three
subgroup of a cyclic centralizer fixes a torus. Thus for $a=1$ we obtain
\begin{align}
  F_{drw}=\Pi\left[
       U^3B_{03}-6(1-d)T_+^2 U B_{03}
       +8I_{01}+24I_{23}\right]_{\lambda_{drw}} .
 \label{eq:interface-temporal}
\end{align}
Translation removes double inversions. Only spatial orders one and three
of $C_6$ lie in $K$, where \eqref{eq:interface-word} gives an integral
shift with phase unchanged by \eqref{eq:gram4}. Before the Arf sign,
\begin{align}
 F_\cap&=\frac1{192}\sum_{d,r,w=0}^1 F_{drw},&
 F_{6,\rm untw}&=\frac{F_{010}+F_{111}}{48},&
 F_{8,\rm untw}&=\frac{F_{000}+F_{100}}{48}.
 \label{eq:interface-part}
\end{align}
Branching with the sign and oscillators gives grades $0,1,2$,
\begin{equation}
\setlength{\arraycolsep}{6pt}
\begin{array}{c|l|r|r}
 &\text{sector}&\mu=0&\mu=1\\ \hline
 X_6&\mathcal H_\cap&(-4,844,56504)&(-4,1180,139396)\\
    &\text{other untwisted}&(0,-232,44928)&(4,2764,319512)\\
    &\text{twisted}&(0,0,-141824)&(0,-19712,7162112)\\
    &\text{sum}&(-4,612,-40392)&(0,-15768,7621020)\\ \hline
 X_8&\mathcal H_\cap&(-4,832,59684)&(-16,4032,395808)\\
    &\text{other untwisted}&(0,56,-20128)&(16,-18880,-584224)\\
    &\text{twisted}&(0,0,-125696)&(0,-44160,8803584)\\
    &\text{sum}&(-4,888,-86140)&(0,-59008,8615168)
\end{array}
\label{eq:interface-numbers}
\end{equation}
The other sextic residue is conjugate. The $\ell=\pm1,\pm3$ terms in
\eqref{eq:restrict} give the common charged octic ground term as twice
the sum of the two sextic ground terms.

\subsection{Dependence on the order-two lift}\label{app:lift-counts}
With fixed tori, mark, permutation and torsion, count $r\in\Lambda/2\Lambda$
before lattice automorphisms, imposing $(r,\alpha)\in2\Z$ for every
marked root. In the sextic take $\lambda_0$ from \eqref{eq:NIE}
or \eqref{eq:D812} and $\lambda=\lambda_0+3r$, preserving $-\lambda/3$
modulo $\Lambda$. Anomaly cancellation requires $\lambda^2\equiv10\pmod{12}$.
In the octic fix $\lambda$ in \eqref{eq:shift8} and vary $\delta=r$ with
$4\mid r^2$ and $2\mid(\lambda,r)$. Successive columns impose
$\og{1}{1}{0}=0$, then $\og{1}{0}{1}$ and $\og{1}{1}{1}$ from
\eqref{eq:6solve} and \eqref{eq:8solve}.
\begin{center}
\begin{tabular}{@{}lrrrr@{}}
\toprule
 & Admissible & Charged vacuum & Neutral grade one & Charged grade one\\
\midrule
$X_6$ I  & $536\,887\,296$ & $107\,482\,240$ & $192\,000$ & $96\,000$\\
$X_6$ II & $536\,887\,296$ & $127\,406\,592$ & $163\,968$ & $20\,160$\\
$X_8$    & $536\,870\,912$ & $20\,977\,664$  & $168\,000$ & $168\,000$\\
\bottomrule
\end{tabular}
\end{center}
At fixed neutral grade one, $X_6$ I also gives $-17304$ for $96\,000$
shifts, $X_6$ II admits five charged values and $X_8$ forces $-59008$.

For the sum $R$ of the three root lattices, enumerate each glue word modulo $2R$. Within a
block take $r_i=e_i+h/2$ with $e_i,h\in\{0,1\}$, prescribed parity
of $\sum e_i$ and identical marked bits. Adding two to the last entry
gives the other class. Binomial weights count unmarked choices at
equal initial $2\lambda_i\bmod12$. Evaluate \eqref{eq:6table} or
\eqref{eq:8table} per representative and divide by $[\Lambda:R]=8$,
as in \texttt{checks/selection.py}.

\section{Equations and flux lattices of the transitions}
\label{app:transition-checks}

\subsection{Projections at fixed \texorpdfstring{$s$}{s}}
For each dashed arrow in figure~\ref{fig:chain} we blow up a node
on the source index cover. The sign on the normal coordinate
changes the normal bundle of the exceptional quadric $Q$ from
$\cO_Q(-1,-1)$ to $\cO_Q(-2,-2)$. Table~\ref{tab:nodes} compares
the fibers and polar corrections.
\begin{table}[!htbp]
\centering\small
\setlength{\tabcolsep}{3pt}
\begin{tabular}{@{}cclcrlll@{}}
\toprule
$s,k$ & $X_+\to X_-$ & $(\chi_+,\chi_-)$ & $(N_1,N_2)$ & $N$ & $\nu=0$ & $\nu=1$ & $\nu=2$\\
\midrule
$2,2$&$\YS\to X_{6,6}$&$(-44,-120)$&$(32,8)$&40&$(0)$& &\\
$3,2$&$X_{6,4}\to X_{10}$&$(-156,-288)$&$(64,4)$&68&$(0,-248)$& &\\
$4,4$&$X_{4,4}\to X_6$&$(-144,-204)$&$(32,0)$&32&$(0,184)$&$(4,-5956)$&\\
$4,3$&$X_6\to X_8$&$(-204,-296)$&$(48,0)$&48&$(0,280)$&$(8,-28688)$&\\
$5,6$&$X_{4,3}\to X_5$&$(-156,-200)$&$(24,0)$&24&$(0,-181,12035)$&$(-5,3331)$&$(0,-81)$\\
$5,5$&$X_5\to X_{6,2}$&$(-200,-256)$&$(30,0)$&30&$(0,-229,21430)$&$(-5,7146)$&$(6,-1536)$\\
$6,9$&$X_{3,3}\to X_{4,2}$&$(-144,-176)$&$(18,0)$&18&$(0,166,-12444)$&$(6,-1622,104682)$&$(0,0,112440)$\\
\bottomrule
\end{tabular}
\caption{Node counts $N=N_1+N_2$ in \eqref{eq:bitrans}. Lines and
conics meet $Q$ once and twice, respectively. The $\nu$ columns give
polar terms of $h^{\rm target}-\mathcal R_k h^{\rm source}$ in
increasing grades. For $X_{6,6}$ the first non-polar correction also
vanishes. The last row continues with $(0,0,-2526)$ and $(0,12,-2112)$.
Euler numbers and comparison data follow \cite{MS,AFKPS}.
The first two projections are derived in appendices~\ref{sec:projection66} and~\ref{sec:projection64}, respectively.
For the sextic and octic see section~\ref{sec:shared}.}
\label{tab:nodes}\label{tab:restrict}
\end{table}

\subsubsection{Line fibers}
Take $u$ of weight two and $Q_2$ a smooth quadric. Subscripts are
degrees. For $uA+B=uC+D=0$ we list the degrees of $A,B,C,D$ in order.
\begin{equation}
\begin{array}{c|c|l|l}
 X_+&\text{base}&X_+^0& X_-^0\\ \hline
 X_{4,4}&\PP^4_{1,1,1,1,2}&
 (2,4,2,4)&AD-BC=0\\
 X_{4,3}&\PP^4&(2,4,1,3)&AD-BC=0\\
 X_6&\PP^3&A_2u^2+B_4u+C_6=0&
 w^2=B_4^2-4A_2C_6\\
 X_5&Q_2\subset\PP^4&L_1u^2+2B_3u-D_5=0&
 w^2=B_3^2+L_1D_5\\
 X_{3,3}&Q_2\subset\PP^5&
 u L_1=F_3,\ u M_1=G_3&L_1G_3-M_1F_3=0
\end{array}
\label{eq:projections}
\end{equation}
Smooth the source by restoring the highest power of $u$ in the
first three rows or replacing $Q_2=0$ by $Q_2=\epsilon u$ and
eliminating $u$ in the last two. In the chart $u=1$, eliminating
linear variables leaves a nondegenerate quadratic in four sign
coordinates. Homogenizing in $[u:t]$ cuts out $Q$ at $t=0$.
The incidence resolves the determinant or separates the two roots.
A whole line survives at each transverse common zero of the coefficients
away from the weighted vertices. The local node equations are
$AD-BC=0$ or $w^2=B^2-4AC$. Weighted B\'ezout gives
$32,24,48,30,18$ nodes in order.

\subsubsection{The decantic}\label{sec:projection64}
On $X_{6,4}$ with coordinates $(x,v,u,z)$ of weights $(1^3,2^2,3)$,
pass through the $u$ vertex and complete the square,
\begin{equation}
 L_1z+A_2u+B_4=0,\qquad z^2=C_2u^2+D_4u+E_6 .
 \label{eq:64proj}
\end{equation}
Homogenize in $[z:u:t]$ over $\PP^3_{1,1,1,2}$ with coordinates $(x,v)$.
At $t=0$ we have $u\ne0$ and eliminating $v$ leaves $Q$. Dropping
subscripts, $w=-Az-L(Cu+D/2)$ gives
\begin{equation}
 w^2=A^2E-ABD+B^2 C+L^2(D^2/4-CE).
 \label{eq:dec-double}
\end{equation}
At $L=A=B=0$ there are four conics with nondegenerate branch
quadratic. For $L\ne0$ a line requires $A^2-L^2C=2AB-L^2D=B^2-L^2E=0$.
Each conic point accounts for eight of the $4\cdot6\cdot8/2=96$
intersections since the initial quadrics have no common projective
zero for $D^2\ne4CE$. The remaining 64 are simple. At $L=0$,
$(A,B)\ne0$, the restricted quadratic is non-zero. Varying $C,D,E$
makes the branch smooth elsewhere.

\subsection{From the determinantal cover to two sextics}
\label{sec:projection66}
In the dual $\SO(3)$ description \cite[sec.~4.1]{HK} the Gram matrix
$S$ of four vectors and signed minors $m$ obey
\begin{equation}
 S m=0,\qquad m m^t=\operatorname{adj}S .
 \label{eq:adj}
\end{equation}
Rank three gives two orientations. At rank two the symmetric Schur
complement is an outer product of two local coordinates in a fixed
basis. Choose a rank-two coefficient for $u$ and translate by a quadric,
\begin{equation}
 S=\begin{pmatrix}
 A&u&p^t\\
 u&B&q^t\\
 p&q&C
 \end{pmatrix},\qquad
 D=\det C,\qquad C^\#=\operatorname{adj}C .
 \label{eq:Smatrix}
\end{equation}
Here $A,B,p,q,C$ are quadratic on $W=\PP^3_{1,1,2,2}$ and $C$ is
symmetric of size two. At $u=1$ the lower complement eliminates the
other two weight-two variables. The remaining equation has nondegenerate
binary quadratics in the two weight-one variables and the last two
minors, all odd under the sign. Perturbing the coefficient of $u$
smooths the quotient node. Retaining $m_1,m_2$ gives two sextics
in $\PP^5_{1,1,2,2,3,3}$,
\begin{equation}
 m_1^2=BD-q^t C^\#q,\qquad
 m_2^2=AD-p^t C^\#p .
 \label{eq:two-sextics}
\end{equation}
For $D\ne0$, $m_1m_2=p^tC^\#q-uD$ and $Sm=0$ invert the map.
On the blown-up index cover the retained coordinates vanish to orders
at least $1,2,3$ by weight, using the first two rows of $Sm=0$.
The leading forms have no common projective zero, since vanishing
of the first four forces both local minors to vanish by the outer
product. The map therefore extends and descends through the sign.

Each branch is a symmetric $3\times3$ determinant whose rank-one locus
pulls back the Veronese surface to $4\cdot2^3/4=8$ points. Two branches
and two choices of the other square root give 32 nodes. Tangencies
satisfy $Cv=0$, $p^tv=q^tv=0$ on $W\times\PP^1$. The four $(2,1)$
equations give eight transverse points. Reducing $C$ by a non-zero
entry leaves $t$, with $m_1^2=B't-q'^2$, $m_2^2=A't-p'^2$.
At a tangency $A'B'\ne0$, so eliminating $t$ gives a node.
At $C=0$ independence of $p,q$ gives independent branch gradients.
For $D\ne0$ vary $A,B$ independently. The branch cubics have no
common zero on the weight-two line.

At $t=0$ the determinant fixes $u$ linearly for $p'q'\ne0$.
If only $p'$ vanishes, a finite solution requires $A'=0$ and $u$
parametrizes a line. The case $q'=0$ is symmetric. If both vanish,
the last minor squares to $A'B'-u^2$ up to a unit, giving a conic.
On $Q$ the outer product fixes the minor pair up to sign, excluding
further curves.

\subsection{The restriction kernel and integral shift}
\label{sec:neighbor}
On the resolution $Z$, the target polarization satisfies
$h|_Q=\cO_Q(1,1)$ and the source pullback $g=h+Q/2$ vanishes on $Q$.
Adjunction gives
\begin{align}
 h^3&=k-1,& h^2Q&=2,& hQ^2&=-4,& Q^3&=8,\nonumber\\
 g^3&=k,&g^2Q&=gQ^2=0,&c_2(Z)Q&=-4 .
 \label{eq:quadric}
\end{align}
Thus $c_2(Z)g=c_2(Z)h-2$. A general $D\in|h|$ avoids the exceptional
curves and meets $Q$ in a conic $C$ with $C^2=-4$. The source $P_+$
smooths its $\tfrac14(1,1)$ contraction by a rational homology ball
\cite{Hacking}. Over the common exterior we have
\begin{equation}
 j_+=K_D+C/2,\qquad j_+^2=k,\qquad j_+\cdot C=0.
 \label{eq:rationalblow}
\end{equation}
For $e=-C/2$, $M=H^2(D,\Z)_{\rm free}$ and
$M'=H^2(P_+,\Z)_{\rm free}\oplus\Z e$,
\begin{equation}
 M\cap M'=\{x\in M:x\cdot C=0\bmod2\}.
 \label{eq:neighbors}
\end{equation}
Indeed, the disk bundle of $C$ has boundary with $H_1=\Z/4$.
A class perpendicular to $C$ restricts trivially on the tube and
comes from relative cohomology, so extends by zero over the rational
ball. If $xC=2r$, apply this to $x-rK_D$ since $K_DC=2$, and use
$K_D=j_++e\in M'$. Conversely $xe=-xC/2$ must be integral in $M'$.
A flux $x+ne$ in $M'$ of old degree $m=xj_+$ has new degree $m-n$.
The reversed primitive half-square changes by
\begin{equation}
 \frac{n^2}{2}+\frac{(m-n)^2}{2(k-1)}-\frac{m^2}{2k}
 =\frac{(m-kn)^2}{2k(k-1)} .
 \label{eq:squareline}
\end{equation}
Thus $\ell=m-kn$ gives both residues in \eqref{eq:restrict}. One
oscillator supplies $\eta^{-1}$ as in \cite{Toda}. Surgery and
moving supports can change multiplicities.

\begin{lemma}\label{lem:Cprimitive}
In all seven rows $C$ is primitive and independent of $K_D$ modulo two.
\end{lemma}
\begin{proof}
Write $h=K_D$. The section avoids nodes and deforms with the target,
so $h$ is ample and primitive by weak Lefschetz with finite coefficients.
Since $C^2=-4$, divisibility requires $C=2v$. The $(1,1)$ class $v$
has $vC=-2$, $hv=1$ and cannot be effective. Riemann--Roch and duality
give $h^0(h-v)\ge s-1$. For $k=2$, $h(h-v)=0$ and $(h-v)^2=-2$
contradict ampleness. Otherwise $-v$ has negative degree, so sections
of $h-v$ restrict injectively to a smooth member of $|h|$. Its genus
is $k$ and the restricted degree is $k-2$. Clifford's bound $k/2$
contradicts $s-1>k/2$. If $C\equiv h\bmod2$, characteristic squares
agree modulo eight, forcing $k=5$. On the quadric double cover in
\eqref{eq:projections} the sheets $w=\pm B_3$ over $L_1=0$ give
$C$ and $h-C$. The same argument makes the conjugate conic primitive.
\end{proof}

For characteristic $h$ with $d=h^2=k-1$, the quotient by the primitive
characteristic null vector is even unimodular,
\begin{equation}
 \mathscr L(M,h)=
 \frac{\{(x,\boldsymbol n)\in M\oplus\Z^d:
                  x\cdot h=\sum n_i\}}
      {\Z(h,\mathbf1_d)},\qquad
 \|(x,\boldsymbol n)\|^2=-x^2+\sum n_i^2 .
 \label{eq:completion}
\end{equation}
The last coordinates contain $A_{d-1}$ with complement $h^\perp_M$
of reversed sign.
\begin{prop}\label{prop:neighbor}
The completed lattices share an index-two sublattice. The change
is a half-period in a frame preserving the $A_{k-2}$ currents.
\end{prop}
\begin{proof}
Since $h=j_++e$, moving the coefficient of $e$ into the last coordinate
identifies $\mathscr L(M',h)$ with
$\mathscr L(H^2(P_+,\Z)_{\rm free},j_+)$. Even intersection with $C$
descends since $hC=2$, giving the common lattice by \eqref{eq:neighbors}.
By lemma~\ref{lem:Cprimitive}, adjusting in $h^\perp$ modulo two gives
$x\in M\cap M'$ with $xh=1$. Then $\lambda=2x-C\in h^\perp$ and
$\lambda/2=x+e\in M'\setminus M$. The common lattice is the kernel
of $(-1)^{(p,\lambda)}$. The second extension adds $\lambda/2$,
of even norm since $h$ is characteristic \cite{Shift}.

The indefinite complement splits off $U=\langle u,v\rangle$ by rank
and cyclic discriminant \cite{Nikulin}. Write $\lambda=au+bv+w$,
$w\perp U$. For $t\perp U$ the isometry
$(a,b,w)\mapsto(a-(w,t)-bt^2/2,b,w+bt)$ fixes the discriminant and
extends fixing the mark. If $a,b$ are even, the lemma permits $(w,t)$
odd. Exchanging $u,v$ if necessary makes $b$ odd. Taking $t=w$ makes
the last entry even. Since $\lambda^2\in8\Z$, the first is then even,
leaving the shift $v/2$ modulo the lattice.
\end{proof}

\subsubsection{Polar correction}
At weight $-3/2$ the poles in table~\ref{tab:restrict} fix the full
correction. For the octic it takes $(-4,608),(-8,-30320)$ to
$(-4,888),(0,-59008)$. At $s=3$ the unique weight-four numerator
gives $h^{10}-\mathcal R_2 h^{6,4}=-248E_4/\eta^{11}$. At $s=2$,
$h^{6,6}=\mathcal R_2 h^{\YS}$.

\subsection{Two weighted steps}
Homogenizing \eqref{eq:weighted-main} in $[y:t]$ gives the two charts
\begin{equation}
 w=2A_4y/t+B_5=-B_5-2C_6t/y .
 \label{eq:step106}
\end{equation}
Only $A_4=B_5=C_6=0$ contracts a line. At infinity $t=A_4=0$
contracts a quartic double plane to the sextic vertex. The next
incidence over $\PP(1,1,1,1,2)$ is
\begin{equation}
 LC_5-A_2B_4=0,\qquad
 Ly=A_2,\qquad B_4 y=C_5 .
 \label{eq:step65}
\end{equation}
Eliminating the weight-two coordinate in $A_2$ gives a quintic.
The incidence resolves the determinant and contracts $L=B_4=0$
at infinity, with leading quartic $B_4|_{L=0}$. For general
coefficients the transverse rank drops avoid the ambient singularity.
Both ends smooth independently.

The node counts are $4\cdot5\cdot6/2=60$ and $1\cdot2\cdot4\cdot5/2=20$.
The quartics of weights $(1,1,1,2)$ have Milnor number
$3^3(4/2-1)=27$. Replacing the Milnor fiber by the exceptional
surface adds $10-(1-27)=36$ to the Euler number, giving
$-288+120=-204+36$ and $-204+40=-200+36$ on the resolutions.
Each step increases $c_2\cdot H$ by eight and $\kappa$ by two.
The relative norms in \eqref{eq:relative} are $-6,-30$.

\subsection{Ordinary complete intersections and relative charge}
\label{sec:addquad}
For $d=5,4,3$ let $W$ be the fourfold of $5-d$ quadrics in
$\PP^{9-d}$. With $L$ linear, specialize the last equation and
replace it by two on the cone with coordinate $y$,
\begin{equation}
 L F_{d-1}-B_2G_{d-2}=0
 \quad\longleftarrow\quad
 yL+B_2=yG_{d-2}+F_{d-1}=0.
 \label{eq:qdet}
\end{equation}
Projection $[ux:y]\mapsto x\in W$ gives
$yL+uB_2=yG_{d-2}+uF_{d-1}=0$ in a $\PP^1$ bundle. The kernel
is a point except for lines at $2^{5-d}\,2(d-1)(d-2)$ transverse
common zeros. This incidence $Z$ resolves the nodes and blows up the
vertex. Both ends smooth by perturbation. The exceptional surface
$E=(u=0)$, cut out by $L=G_{d-2}=0$, is a cubic or an
intersection of two quadrics. Its normal bundle is $K_E=\cO_E(-1)$, with
$g=h+E$, $g|_E=0$, $h|_E=-K_E$. Setting $a=K_E^2$ in
\eqref{eq:deltadp} and using $\chi(Z)=\chi(X_{\rm earlier})+2N$ gives
\begin{equation}
 \begin{array}{c|rrrrrr}
 \kappa\to\kappa+a &N&a&\chi(Z)&
   \Delta(c_L^{\rm int},c_R^{\rm int})&(-K_E)^\perp(-1)&
   \Delta(c_L^+,c_R^+)\\ \hline
 5\to8&24&3&-152&(9,6)&E_6&(12,6)\\
 8\to12&24&4&-128&(8,6)&D_5&(12,6)\\
 12\to16&16&4&-112&(8,6)&D_5&(12,6)
 \end{array}
 \label{eq:dptab}
\end{equation}
The roots are perpendicular to $-K_E$ in the plane blown up at
$9-a$ points.

\subsubsection{Relative charge}
For the earlier and later surface lattices with canonical polarizations
choose the marking
\begin{equation}
 (M_+,j_+)\simeq
 (M_-\oplus H^2(E,\Z)\oplus U,\ j_-\oplus(-K_E)\oplus0).
 \label{eq:dpsum}
\end{equation}
Both sides are odd indefinite unimodular of equal signature by
\eqref{eq:budget} and \eqref{eq:deltadp}. Weak Lefschetz gives
primitive characteristic vectors of equal norm, so transitivity
\cite{Wall} applies. Degrees $m,n$ combine to $m+n$, changing the
reversed primitive half-square by
\begin{equation}
 \frac{(m+n)^2}{2(\kappa+a)}-\frac{m^2}{2\kappa}-\frac{n^2}{2a}
 =-\frac{(a m-\kappa n)^2}{2\kappa a(\kappa+a)} .
 \label{eq:relative}
\end{equation}
For $b_0=\gcd(\kappa,a)$ the relative primitive norm is
$-\kappa a(\kappa+a)/b_0^2$. The old primitive lattice, exceptional
roots, this line and $U$ have index $\kappa a/b_0$ by determinants.
Taking $n=-m$ before projection gives the discriminant glue.

Splitting $A_{\kappa+a-1}$ into blocks of sizes $\kappa,a$ cancels
\eqref{eq:relative}. The exceptional roots complete $A_{a-1}$ to
$E_8$ via $A_1\oplus E_7$, $A_2\oplus E_6$ or $A_3\oplus D_5$.
For the larger mark in \eqref{eq:dpnarain}, lift the end fundamental
weights with signs pairing $-1$ at the ends to be joined, omitting
an empty chain. If their sum has square $2t$, add $e+(1-t)f$ from
the new hyperbolic plane with $ef=1$. This norm-two root joins the
chains. Its unit $e$ coordinate and primitivity of the original
sublattices ensure a primitive mark. A negative plane orthogonal to
the mark gives a chiral level-one current.

\section{Equivariant refinements of the character tests}
\label{app:refinement}
We construct integral lifts for the marked characters of
section~\ref{sec:tmf}. The transfers lift the five lattice generators of
appendix~\ref{sec:transfer}. The index in appendix~\ref{sec:quintic-parity}
leaves one coset to test at two.

\subsection{The level-one target and restriction to a root}
For $E=\TMF$ we use the level-one target \cite{LY,TY}
\begin{equation}
 \pi_n R_k,\qquad R_k=E[\overline V_{\SU(k)}]^{\SU(k)},\qquad R_1=E .
 \label{eq:Rk}
\end{equation}
The twist $\overline V$ is the underlying real defining
representation minus its dimension. 
For the root character \eqref{eq:root} the relevant Euler sequence is
\begin{equation}
 \Sigma^{-4}E\longrightarrow R_2\longrightarrow E
                    \xrightarrow{\nu}\Sigma^{-3}E ,
 \label{eq:Cnu}
\end{equation}
where $\nu$ is the stable Hopf class. The first map
multiplies characters by $\varphi$ up to the choice of sign.
A transfer of sixteen real fermions gives a class of
character $E_{4,1}/\Delta$ \cite{TY}. Applying
\eqref{eq:Hopkins} to $A$ and $B$ thus constructs the
two root characters. For the sextic both $A/2$ and $B/2$
are allowed. The obstruction to extending the root lift to
$\SU(3)$ is killed by two, by level-rank duality and the
last attaching map of the cells in dimensions $0,4,6$
\cite{LY,Tominaga}. The even lift consequently extends.
The two level-one $A_2$ characters up to conjugation are
already distinguished on a root by the vacuum and first
charged weight.

\subsection{Realizing the five theta series by transfer}
We claim that $T_{\ell_i}/\Delta^4$ in table~\ref{tab:transfers}
is the character of a class in $\pi_{-64}R_5$ for every $i$.
We first implement the finite gauging as an operation on spectra.
On $\SU(5)\times U(1)$ we write $L$ for the defining line of the circle
and put
\begin{equation}
 V=(\mathbf5\otimes L)\oplus\bigoplus_{i=6}^{32}L^{\ell_i},
 \qquad V'=\mathbf5\oplus N L^m\oplus\C^{27-N}.
\end{equation}
The real virtual bundle $V-V'$ has rank zero and is spin. Its
$\lambda=p_1/2$ vanishes integrally, since both $\lambda$ classes
equal $-c_2(\mathbf5)+\ell^2c_1(L)^2/2$. There is no mixed term,
$H^4$ of the classifying space is torsion-free, and $H^3=0$.
The equivariant string orientation for this connected product
\cite{LY} regrades the Euler class of $V$ to $V'$. We restrict
to $\SU(5)\times C_m$ and transfer along the projection to $\SU(5)$.
The lines $L^m$ have become trivial. The two adjoint shifts cancel
and the output lies in
$\pi_0 E[64+\overline V_{\SU(5)}]^{\SU(5)}=\pi_{-64}R_5$.
Using the orientation before restricting is important. It avoids
a hypothesis about string orientations on general disconnected
groups.

To compute the character we set $z_i=0$ for $i>5$. We use the odd
theta convention $\theta_{11}=q^{1/8}(y^{1/2}-y^{-1/2})+\cdots$.
The transfer over the finite kernel sums the flat holonomies with
weight $1/m$ \cite{TY}. In the trivialization of the surviving
$\SU(5)$ line the result is
\begin{equation}
 \frac1{m\Delta^4}\sum_{a,b\bmod m}q^{Na^2/2}
 \prod_{i=1}^{32}\theta_{11}\left(\tau,z_i+
                        \ell_i\frac{a\tau+b}{m}\right).
 \label{eq:finite-sum}
\end{equation}
Indeed on the connected maximal torus the two Euler lines have
the same factors of automorphy. Their isomorphism is fixed by
rigidification at zero, since an invertible holomorphic function
on each compact torus is constant. To trivialize $L^m$ we translate
the argument $a\tau+b$ back to zero in each of the $N$ lines.
The inverse theta multiplier is $(-1)^{a+b}q^{a^2/2}$ per line,
giving precisely the displayed factor. This is a line identification
also at a zero of a theta section.

For a second computation we expand the product at momenta
$p_i\in\Z+1/2$. The temporal sum projects to $p\cdot\ell=0\bmod m$.
With $u=p+\ell/2$ this is $u\cdot\ell=0\bmod m$, since
$\ell^2/2$ is a multiple of $m$. The theta sign is
$(-1)^{\sum_i(p_i-1/2)}=1$ by~\eqref{eq:code} and the projection.
The exponent including the multiplier is
$(p+a\ell/m)^2/2$. As $a$ varies these momenta run over the cosets
in~\eqref{eq:neighbor} exactly once. The common shift of the first
five entries drops out against $\sum z_i=0$. This proves the claimed
character without assuming a general assignment of lattice VOAs to
equivariant TMF.

Since $j_{\rm mod}$ is a scalar character by \eqref{eq:Hopkins},
this gives the claimed equivariant refinement of \eqref{eq:transfer}.

\subsection{The obstruction to the remaining lift}
By appendix~\ref{sec:quintic-parity} there is only one more coset
to consider.
To change $p_2$ by one
without changing any other measurement, we add the numerator
$\Delta^2\Theta_{E_8}(\boldsymbol z)$, where the mark is the
first $A_4$ of~\eqref{eq:marking}. The extra character is
\begin{equation}
 \mathcal U_*=\frac{1}{\Delta^3}\sum_{\mu\bmod5}
       \Theta_\mu(\boldsymbol z)\Theta_{2\mu}(0).
 \label{eq:qexception}
\end{equation}
This is an integral lattice Jacobi character. Two copies already
lie in the image. We prove that a single copy cannot lift.

\subsubsection{An integral transform}
Here $\TJF_5$ denotes the spectrum of topological Jacobi forms at this
level. We write $a(u)=\theta_{11}(\tau,u)/\eta^3$ and $e(u)=\exp(2\pi i u)$.
The identity $1^2+2^2=5$ supplies two complex chiral fermions
for two circles. Their charges are $(1,2)$ and $(2,-1)$.
For defining lines $L,M$ we set
\[
 V=LM^2\oplus L^2M^{-1},\qquad V'=5L\oplus5M .
\]
The real bundle $V+16-V'$ has rank zero. Its first Chern class
before realification is $-2c_1(L)-4c_1(M)$ and the two
Pontryagin classes $p_1$ agree, as both quadratic forms are
$5u^2+5v^2$. Thus the difference is spin with vanishing
$\lambda$, and the string trivialization is unique up to
homotopy. Regrading the Euler class of $V$ gives
\begin{equation}
 \mathcal K\in\pi_{16}(\TJF_5\otimes_E\TJF_5),\qquad
 \ch(\mathcal K)=a(u+2v)a(2u-v) .
 \label{eq:qkernel}
\end{equation}
The shift by sixteen is the real rank difference. We contract
the first factor using the level-rank duality
$D_E\TJF_5\simeq R_5$ of \cite[thm.~6.19]{LY}. This gives an
integral map
\begin{equation}
 \mathcal L:\pi_n R_5\longrightarrow\pi_{n+16}\TJF_5 .
 \label{eq:qtransform}
\end{equation}
Only this direction of the map is needed.

We describe the action on the charge vector in terms of the
five half-integral theta functions
\begin{equation}
 b_\mu(u)=\sum_{m\equiv\mu\ (5)}(-1)^m
 q^{(m+5/2)^2/10}e\big((m+5/2)u\big).
\end{equation}
With $\sum z_i=0$, the coevaluation of \cite{LY} and the
two-line kernel have expansions
\begin{align}
 \prod_{i=1}^5 a(u+z_i)&=\eta^{-15}
       \sum_{\mu}b_\mu(u)\Theta_\mu(\boldsymbol z),\nonumber\\
 a(u+2v)a(2u-v)&=-\eta^{-6}\sum_\mu b_\mu(u)b_{2\mu}(v).
 \label{eq:qtheta}
\end{align}
For the first line split the five half-integer momenta into
their total and their projection to the traceless lattice.
For the second, momenta $i+1/2,j+1/2$ give
$m=i+2j-1$ and $l=2i-j-2$. Their image has $l-2m=-5j$
and fills that sublattice once. The sign $(-1)^{i+j}$ equals
$-(-1)^{m+l}$. Thus the index of the sublattice introduces
no extra normalization. Reading off the dual bases in~\eqref{eq:qtheta} gives
\begin{equation}
 \ch\mathcal L\left(\sum_\mu f_\mu\Theta_\mu\right)
       =-\eta^9\sum_\mu f_\mu b_{2\mu}.
 \label{eq:qaction}
\end{equation}
Here and below the argument denotes the character of a putative
lift. For the physical index the right side is
$-\eta^{-56}\sum_\mu h_{1,\mu} b_{2\mu}$. Moreover
$(2\pi i)^{-1}b_\mu'(0)=\theta_\mu$ of~\eqref{eq:agtheta}.
Thus the same two fermions convert the neutral and charged
measurements of the compact trace into the unary theta basis
of \cite{AGMP,AFKPS}, with the residue permutation dictated by
the $E_8$ glue.

\subsubsection{The obstructed class}
Setting all $z_i=0$ in the first identity of~\eqref{eq:qtheta}
now gives
\begin{equation}
 \ch\mathcal L(\mathcal U_*)=-\eta^9\Delta^{-3}
 \sum_\mu b_{2\mu}(v)\Theta_{2\mu}(0)
 =-\Delta^{-2}a(v)^5.
 \label{eq:qd23}
\end{equation}
The degree $-48$ character has weight $-29$. Dividing by $a^5$
identifies its edge section with $-\Delta^{-2}\cdot1$ in
$\cO(5[0])\otimes\omega^{-24}$ \cite[eqs.~(A.46)--(A.48)]{LY}.
On the two-local $\Gamma_1(3)$ cover the Weierstrass functions
$1,x,y,x^2,xy$ of pole orders $0,2,3,4,5$ form a basis over
$\Z_{(2)}[a_1,a_3,\Delta^{-1}]$. The descent equalizer embeds in
this free module. Thus complexification detects filtration zero, where
the constant section is the bottom generator $x_0$ \cite[sec.~4]{Tominaga}.

An integral lift multiplied by the two-local period $\Delta^8$ would
make $-\Delta^6x_0$ permanent. In filtration and internal degree,
\cite[lemma~10.9 and figure~26]{Tominaga} gives
\begin{equation}
 0\ne d_{23}[\Delta^6x_0]\in E_{23}^{23,166}(\TJF_5).
 \label{eq:tominaga}
\end{equation}
We use the arrow from stem and filtration $(144,0)$ to $(143,23)$
in the figure. The target monomial printed in the lemma has stem
$5\cdot20+3\cdot3+10=119$, so we specify the target by degree.
This excludes $\mathcal U_*$ and proves necessity. The transfers
prove sufficiency integrally.
\par\endgroup
\phantomsection\label{sec:references}
\addcontentsline{toc}{section}{\protect\numberline{}References}

\end{document}